\documentclass[11pt]{article}
\pdfoutput=1
\usepackage[utf8]{inputenc}
\usepackage[T1]{fontenc}
\usepackage{lmodern}
\input{glyphtounicode}
\usepackage[a4paper,margin=2.5cm]{geometry}
\usepackage{amsmath,amssymb,amsfonts,bm,mathtools,array}
\usepackage{graphicx}
\usepackage{slashed}
\usepackage{enumitem}
\usepackage{xcolor}
\usepackage[numbers,sort&compress]{natbib}
\usepackage[colorlinks=true,linkcolor=blue,citecolor=blue,urlcolor=blue,breaklinks]{hyperref}
\newcommand{\ket}[1]{| #1 \rangle}
\newcommand{\bra}[1]{\langle #1 |}

\renewcommand{\theta}{\vartheta}

\renewcommand{\vec}[1]{\ensuremath{\boldsymbol{#1}}}

\newcommand{\ee}{\mathrm{e}}	

\def\d{\text{d}}

\def\ba{\begin{eqnarray}}
\def\ea{\end{eqnarray}}
\def\be{\begin{equation}}
\def\ee{\end{equation}}

\def\d{\partial}
\def\L{\mathcal{L}}

\renewcommand{\thesection}{\Roman{section}}

\begin{document}

\begin{center}
{\LARGE\bf Naturalness and the hierarchy problems}\\[1cm]
{\large Gia Dvali}$^{a,b}$ and {\large Mikhail Shaposhnikov}$^{c}$\\[0.6cm]
{\small\it $^a$Arnold Sommerfeld Center, Ludwig-Maximilians-Universit\"at, Theresienstra{\ss}e 37, 80333 M\"unchen, Germany}\\[0.1cm]
{\small\it $^b$Max-Planck-Institut f\"ur Physik, Boltzmannstrasse 8, 85748 Garching, Germany}\\[0.1cm]
{\small\it $^c$Institute of Physics, \'Ecole Polytechnique F\'ed\'erale de Lausanne (EPFL), CH-1015 Lausanne, Switzerland}\\[0.4cm]
{\small \texttt{gdvali@mpp.mpg.de}, \texttt{mikhail.shaposhnikov@epfl.ch}}
\end{center}

\vspace{0.5cm}
\begin{abstract}
Nature contains several seemingly independent mass scales that are fixed via different types of experiments and interactions. The smallest of them is associated with the accelerated expansion of the Universe, which can be explained by the vacuum energy $(\epsilon_V)^{1/4}\sim 2.26\times 10^{-3}$~eV. The next one is the QCD confinement scale, which establishes the typical size of hadrons, $\Lambda_{QCD} \sim 100$~MeV. The Fermi scale is related to the mass of the weak intermediate vector bosons, $M_W \sim 100$~GeV. The largest scale is associated with the strength of the gravitational interactions given by the Planck mass $M_P\sim 10^{19}$~GeV. Is it ``natural'' to have so many hierarchical mass scales? This review is written by two researchers with drastically different views on naturalness. The review presents both of their views and discusses their implications for fundamental physics and observations while stressing the importance of gravity for the hierarchy problems. The review discusses whether the multitude of these scales, scattered by many orders of magnitude, implies the existence of new particles and forces yet to be discovered. Also described are the attempts to find a connection between the Fermi and Planck mass scales.
\end{abstract}

\vfill
{\centering\footnotesize
  \textcopyright~2026 American Physical Society.\\[2pt]
  Published in Rev.\ Mod.\ Phys.\ \textbf{98}, 045005 (2026).
  \href{https://doi.org/10.1103/h7xp-2h5l}{DOI: 10.1103/h7xp-2h5l}.\par}

\newpage
\makeatletter
\renewcommand*\l@section[2]{\@dottedtocline{1}{0em}{2.6em}{\bfseries #1}{\bfseries #2}}
\renewcommand*\l@subsection{\@dottedtocline{2}{2.6em}{3.4em}}
\renewcommand*\l@subsubsection{\@dottedtocline{3}{6.0em}{4.4em}}
\makeatother
\tableofcontents
\newpage

\section{Introduction}
\label{intro}

Fundamental physics is about understanding nature at various length scales.  This understanding is formulated in what is called an effective field theory (EFT) approach. Each effective theory has its domain of applicability, beyond which it has to be completed using a more powerful description.  When moving from large to short distances, we call this process ultraviolet (UV) completion.  Throughout the history of science, this process represented the main path for advancement.  

This path brought us to the current state of particle physics, which is unprecedented in two aspects. On the one hand, the range of our understanding of fundamental laws of nature has never been so wide. On the other hand, experimental advance to the next energy frontier has never been so difficult. 

The standard model (SM) of strong, weak, and electromagnetic interactions accounts for almost (the word \textit{almost} is important; we discuss the shortcomings of the SM later) all known nongravitational phenomena at all distances accessible to current observations.  This is the distance range starting at $10^{-17}$cm probed by the Large Hadron Collider (LHC)  all the way to the size of the observable Hubble patch of our Universe,  $10^{28}$ cm.  No analogue of any other scientific theory exists with such an extraordinary range of validity. 

Yet, we know that the standard model is incomplete, and there must be new physics beyond it. From the observational side, the SM fails to describe neutrino masses and oscillations, dark matter, and baryon asymmetry of the Universe. In other words, the SM should be replaced by some more fundamental theory, addressing, in particular, these problems, and perhaps many others, concerning the structure of the SM itself\footnote{The standard list includes the following questions: Why is the gauge group  $\mathrm{SU}(3)\times \mathrm{SU}(2)\times \mathrm{U}(1)$? Why do we have three generations of fermions? Why is the top quark so much heavier than the electron?  Why is the strong $CP$-violating $\theta$ angle so small?}.

One of the crucial questions is: What is the energy scale at which this happens?  To be even more precise: What are the masses of new particles? Are there new interactions, and what should their energy scale be? The particle physics phenomena that we have studied in detail are associated with the Fermi scale $M_F=1/\sqrt{G_F} \approx 293$ GeV, which is related to weak interactions and the electroweak symmetry breaking, i.e., to the masses of the Higgs and intermediate vector bosons. We call the energy scale $\Lambda$ at which the SM is replaced by the more fundamental theory the \textit{cutoff}. This cutoff may be somewhere between the Fermi scale and yet another fundamental scale of nature---  that of gravitational interactions. It is given by the Planck mass $M_P = 1/\sqrt{G_N}=1.2\times10^{19}$ GeV, where $G_N$ is the Newton constant of gravity. We use the natural system of units in this review, picking the giga-electron-volt as the unit of energy.

Keeping these two fundamental scales of nature in mind, we can roughly divide the possible answers to these questions into several categories. Perhaps, the most radical possibilities are as follows.
\begin{enumerate}[label=(\arabic*)]
\item There is a ``desert'' between the Fermi and Planck scales. All the SM observational problems are solved at the Planck scale.
\item There is a desert between the Fermi and Planck scales. All the SM observational problems are solved below the Fermi scale.
\end{enumerate}
The following are less extreme options.
\begin{enumerate}[label=(\arabic*),resume]
\item The desert between the Fermi and Planck scales is populated, and the physics above the Fermi scale solves all the SM observational problems.
\item There are new particles (and perhaps interactions) all over, both below and above the Fermi scale.
\end{enumerate}

If option (1) is realized, experimental particle physics may come to an end: we will not be able to find any new particles or interactions. Possibilities (2)--(4) leave room for discoveries if the cutoff $\Lambda$ is well below the Planck scale.  

Are there any hints regarding the choice among different options from current observations signaling that the SM is not complete? No. The observational failures of the SM can be explained in many different ways by extending it via different particles, with masses ranging from a fraction of an electron volt to the grand unified scale and thus cannot be used to distinguish different possibilities. For instance, a minimal extension of the SM using three right-handed neutrinos with Majorana masses varying from below the Fermi scale to $\sim 10^{10}$ GeV may solve all the SM experimental problems, providing a source for neutrino masses and a dark matter candidate and explaining the baryon asymmetry of the Universe at the same time. From the experimental point of view, new physics may be hidden from us in two ways:  very high energies (particles with masses above the Fermi scale) and very weak coupling (particles with masses below it). Given the absence of strong indications about the scale of new physics, it is therefore evident that we need experimental advancement on two frontiers:  high energy on the one hand, and high precision and high intensity on the other.  

Nevertheless, to distinguish between different options, other inputs can be the most helpful. Theoretically, in particle physics we are most puzzled by the hierarchy problem. It can be formulated as the following question:\\
{\it Why is the weak  force  (i.e., the force responsible for the decay of muon and other particles),  $\sim 10^{33}$ times stronger than gravity? } \\
This number is obtained as a ratio between Fermi and Newton constants,  $G_F/G_N$. Again, by the span of scales, the puzzle is almost unprecedented in science.  For instance, translated in terms of biological systems, an analogue puzzle would result from an observation of a single-cell organism that is the size of the entire Universe.  If the cutoff $\Lambda$ is well below the Planck scale, one can ask similar questions about the ratios $\Lambda^2/M_F^2 \gg 1$ and $M_P^2/\Lambda^2\gg 1$. 

The previously formulated hierarchy problem is not the only problem in particle physics. Even more striking is the cosmological constant problem associated with the observed value of the dark energy density $(\epsilon_V)^{\frac {1}{4}}\sim 2.26\times 10^{-3}$ eV, which leads to the ratio $\epsilon_V/M_P^4 \simeq  1.26\times 10^{-123}$. The comparison of the vacuum energy scale to the Fermi one  $\epsilon_V G_F^2 \simeq  3.2\times 10^{-57}$ leaves uncomfortable feelings as well.  Looking at these small numbers, we find it equally puzzling that the quantum chromodynamics (QCD) confinement scale $\Lambda_{QCD} \sim 100$ MeV is not much different from the Fermi scale. 

Why did we decide to compare the Fermi scale to the Planck scale in the formulation of the hierarchy problem? As we both strongly believe, gravity plays the most essential role here.  In the end the Planck mass is the high-energy scale above the Fermi scale that we know exists,  as it sets the strength of gravity as measured at low energies.   As discussed in this review, there are excellent arguments indicating that $M_P$ represents an ultimate upper bound on the scale at which gravity becomes strong.  While there are clear indications that, owing to the presence of additional particle species, the actual fundamental scale of gravity is lower than $M_P$, it is still parametrically tied to the Planck mass; see Secs.~\ref{GD}--\ref{gdconcl}.  In addition, intermediate scales of a nongravitational nature can exist.  Many other mass scales in high-energy physics, such as the scale of grand unification, the Peccei-Quinn symmetry breaking scale and the like, are only hypothetical and may appear to live only in our imaginations. Even if we are fortunate and the particles solving all experimental drawbacks of the SM are light and discovered in the future [the aforementioned option 2], the hierarchy puzzle will remain. 

There is another physics reason for the importance of gravity. Indeed, gravity provides a universal nonperturbative upper bound on the mass of any elementary particle.  This is again the Planck scale. The most elementary object with a mass exceeding the  Planck mass is a black hole.  Therefore, any theory that in the deep infrared spectrum flows to Einstein's gravity is bound to have this universal upper bound on the masses of particles.  In this light it is puzzling why the Higgs mass parameter should be kept $33$ orders of magnitude below this scale.  

At first glance the question about the hierarchy between the Fermi and Planck scales appears to be purely academic. Indeed, as stated, the SM experimental problems can be solved by physics below the Fermi scale.  Moreover, we will never be able to construct an accelerator approaching the Planck mass and make a detailed experimental study of physics at energies $\sim 10^{19}$ GeV.  However, many researchers have argued that the requirement of a ``naturalness'' applied to this hierarchy tells us that the new physics beyond the SM should be constructed in a way that the quadratic sensitivity of the Higgs mass term toward the cutoff is removed.  This in turn leads to the requirement of the absence of fine-tunings and to the belief that new particles should exist right above the Fermi scale, meaning options 3 and 4 with the cutoff $\Lambda$ of the order of the Fermi scale. 

The aforementioned statements may appear cryptic to a nonparticle physicist. What exactly is naturalness? What is the quadratic sensitivity of the Higgs mass and why should it be removed?  What is fine-tuning? How solid are the arguments for the existence of a natural new physics? Even within the particle physics community, the answers to these questions differ considerably.  What makes the discussion of the issue most urgent is the controversy about it.  Given the fundamental importance of the question and its role as a guideline for searches for a new physics, it is timely to come up with a review that discusses and confronts existing points of view. There are already many reviews about naturalness; see \cite{Susskind:1982mw,Haber:1984rc,Martin:1997ns,Murayama:2000dw,Chung:2003fi,Luty:2005sn,Giudice:2008bi,Giudice:2013yca,Feng:2013pwa,Dine:2015xga,Gia,GiaRelax,Cohen:2019wxr,Nath:2020xiz,Hebecker:2021egx,Craig:2022eqo,Hook:2023yzd,McCullough:2024evr}. One may ask why we need yet another review on the topic.  

 The main answer to this question is that this is far from a standard review.  For one, this review is written by researchers with drastically different views of the hierarchy problem, and naturalness in general. The key differences originate from one's understanding of the influence of heavy new gravitational physics on the low-energy domain of the theory and from the answers to questions regarding what gravity is and its subsequent role in naturalness. \\ We sketch the logic of naturalness concern shortly, leaving a more detailed presentation of our views on it to Secs.~\ref{critics}--\ref{concl}. 

The issue of  naturalness is usually presented in the following way. Take the Standard Model and general relativity in order to put the discussion in the context of this review. There are several parameters that characterize our theory. One such parameter is the mass of the Higgs boson, $m_H=2\times10^{-25}$ kg;  another is the Newton constant of gravity, $G_N=6.7\times 10^{-11}~ m^3/(kg \times s^2)$; and a third one is the cosmological constant, $\Lambda_{cc}=1.1\times 10^{-52}/m^2$. These parameters have distinct units and thus cannot be compared with each other. Recall that true physics is quantum and relativistic, bringing us two fundamental constants of nature, the reduced Planck constant $\hbar\simeq 1.055\times 10^{-34}\,\mathrm{J\,s}$ and the speed of light $c\simeq 3\times 10^8\,\mathrm{m/s}$. With the use of $c$ and $\hbar$, we can now formally compare the Higgs mass, Newton's constant, and the cosmological constant, organizing the dimensionless ratios as previously discussed.   As mentioned, the three energy scales associated with these parameters span about 31 orders of magnitude. We are surprised by such diversity of different scales (the previously described hierarchy problems), but perhaps we are comparing apples to oranges. Indeed,  $m_H$ is the mass of the particle, $G_N$ is the strength of the gravitational interaction, and the cosmological constant is related to the vacuum energy density, representing parameters of different natures. 

Naturalness now comes into play.  Quantum corrections associated with the vacuum fluctuations of the different fields lead to modifications of the parameters of the theory. These modifications are usually accounted for by computations of loop Feynman diagrams. For the Higgs boson mass, these diagrams are shown in Fig. \ref{selfenergy}, and they are shown for the cosmological constant in Sec. \ref{cc}. The Feynman integrals associated with these graphs are divergent (for the Higgs mass, as a second power of the maximal energy scale allowed to run inside the loop, and for the vacuum energy as the fourth power), indicating that quantum corrections are formally infinite.  

If the effective field theory language is used, it is argued that the loop diagrams should be cut at the energy scale $\Lambda$ where the low-energy description provided by the standard model is not complete ($\Lambda$ is the scale of quantum gravity $M_P$ in our case). This seemingly leads to the high-energy contribution to the Higgs mass $\delta_{high} m_H^2$ of the order of $M_P^2$, and $\propto M_P^4$ to the vacuum energy, relating our three quantities, which are unconnected if the quantum loop effects are ignored.  Since the experimentally measured Higgs mass and the vacuum energy are far below the Planck scale, it is puzzling why the low-energy radiative corrections $\delta_{low} m_H^2$ nearly cancel the high-energy contributions to these quantities. For the Higgs mass, the cancellation should happen at the level
\be
\epsilon_H=\frac{\delta_{low} m_H^2 -\delta_{high} m_H^2}{\Lambda^2}\sim\left( \frac{m_H}{\Lambda}\right)^2\,.
\label{epsH}
\ee
If $\Lambda \sim M_P$,  $\epsilon_H\sim 10^{-32}$.

For the cosmological constant, a similar relation is even more striking,
\be
\epsilon_{\mbox{cc}}=\frac{\delta_{low} \epsilon_V -\delta_{high} \epsilon_V}{\Lambda^4}\sim \left( \frac{10^{-3}~{\mbox{eV}}}{\Lambda}\right)^4\,,
\label{epsvac}
\ee
which gives $\epsilon_{\mbox{cc}} \sim 10^{-123}$ for $\Lambda \sim M_P$. Other dimensionless parameters such as the fine-structure constant receive only logarithmically divergent corrections and thus are not dangerous.

If the renormalization program is used to remove the infinities [for a textbook, see \cite{Collins:1984xc}], the specially designed counterterms are added to the classical action of the theory. A related question is why they are tuned in such a way that the Higgs mass and the cosmological constant remain small in the presence of a very large energy scale such as $M_P$.  In Collins words, ``The presence of ultra-violet divergences, even though they are cancelled by renormalisation counter-terms, means that in any process there are contributions from quantum fluctuations on every distance scale.''

The required fine-tuning between the low-energy and high-energy contributions is referred to as unnatural. The natural theories are then those in which the parameters of the low-energy standard model do not have quadratic (for the Higgs mass) and quartic (for the cosmological constant) sensitivity to the cutoff $\Lambda$, i.e., in which  $\epsilon_H\sim 1$ and $\epsilon_{\mbox{cc}}\sim 1$. No phenomenologically acceptable  natural theories for the cosmological constant have been constructed thus far; they would require new physics at energies of the order of a fraction of an electron volt.  For the Higgs mass, several ideas were put forward and explored in detail. We merely outline here the main ideas (sometimes returning to them with a different perspective in the following sections) and refer the interested reader to the numerous excellent reviews of this topic \cite{McCullough:2024evr,Hook:2023yzd,Craig:2022eqo,Hebecker:2021egx,Nath:2020xiz,Cohen:2019wxr,Dine:2015xga,Giudice:2013yca,Feng:2013pwa,Giudice:2008bi,Luty:2005sn,Chung:2003fi,Murayama:2000dw,Martin:1997ns,Haber:1984rc}.

Under the assumption that the Planck scale $M_P \sim 10^{18}$ GeV is fundamental\footnote{This is not the case if we have large \cite{Arkani-Hamed:1998jmv,Antoniadis:1998ig} or noncompact extra dimensions \cite{RS,Randall:1999vf}, while our world is a four-dimensional brane embedded in multidimensional space-time \cite{Rubakov:1983bb}.},  the idea is to replace the standard model at the energies of the order of the Fermi scale with another theory in which the quantum corrections to the Higgs mass diverge at most logarithmically with the cutoff. The standard model cutoff $\Lambda$ in Eq. (\ref{epsH}) is then required to be a few tera-electron-volts, so the value of the Higgs mass would be natural. Indeed, the low-energy quadratic contribution to it exists only below $\Lambda$, while the high-energy contribution to it is simply logarithmic, implying the absence of the necessity of fine-tuning. Theories realizing this scenario say that new physics is ``around the corner,''  i.e., right above the Fermi scale.

There are several classes of theories where this idea can be realized. The first class is associated with low-energy supersymmetry (SUSY)  ; for a review, see \cite{Feng:2013pwa}. Here the Higgs boson mass receives contributions from the fermionic and bosonic loops that cancel each other out in the limit of exact SUSY. As follows from observations, SUSY cannot be an exact symmetry (we have not yet seen any superpartner of the known elementary particle) and thus must be broken. Above the SUSY breaking scale, the cancellation of divergences persists, meaning that the resulting theory, which embraces the standard model, is natural, provided that the SUSY breaking scale is not far from the Fermi scale.  

The second class of the theories is based on the idea of the composite Higgs boson; for a review, see \cite{Bellazzini:2014yua}. Theories without elementary scalar fields, such as QCD, have only logarithmic divergences. Therefore, they are natural.  If the Higgs boson is a composite state of a QCD-like confining theory, similar to, say, a pion in QCD, then the SM will be natural as well if the confinement scale of new strong interactions is right above the Fermi scale. 

The third class of theories [called ``little Higgs''; for a review, see \cite{Schmaltz:2005ky}] is based on the observation that the theory contains massless scalar particles --- Goldstone bosons if there is a spontaneously broken global symmetry. The mass of a true Goldstone boson is zero in all orders of perturbation theory and thus is protected by the symmetry. If the Higgs particle is a pseudo Goldstone  boson  (\textit{pseudo} means that it is in fact massive because the global symmetry is only approximate), then its mass may remain immune to the quadratic divergences above the energy associated with the explicit breaking of the requisite global symmetry. As previously, the breaking of this hypothetical symmetry should occur at around the Fermi scale to make the resulting theory natural.

Upon finishing with the traditional viewpoint on naturalness and on the theories that may come beyond the standard model, we offer a short account of our views. The analysis of M. S. was guided by the assertion that the goal of any physical theory is to provide a mapping of several numbers characterizing a theory that were extracted from a few experiments (say, the fine-structure constant and the electron mass in quantum electrodynamics) to a potentially infinite number of predictions. Since both ends of this mapping represent well-defined finite quantities, a mathematical way of making predictions in physical theories can be organized in such a way that only well-defined expressions without mathematical infinities appear at any step of the computation. This obvious and innocent statement has profound implications for the hierarchy problem, which was initially formulated without gravity in quantum field theories (QFTs) containing far different mass scales (say, the Fermi scale $\sim 100$ GeV and that of grand unified theories $\sim 10^{15}$ GeV).  Indeed, the standard way to compute radiative corrections to different quantities consists of estimating the different divergent Feynman diagrams (quadratically sensitive to the cutoff scale for the Higgs boson mass).  As discussed, this provides the impression that the mass of the Higgs boson should naturally be very large and of the order of the scale of new physics--- whatever it is (going up to the Planck scale if gravity is included).  In other words, having $G_F/G_N\gg 1$ looks to be unnatural. M. S. will argue that the devil is in the details, meaning that this impression is formalism dependent and  the radiative corrections are ill defined, whereas one can construct different formalisms of QFT computations without intermediate infinities, thus removing the quadratic sensitivity of the Higgs mass to the cutoff.  These conclusions may seem to be based on the need to renormalize the QFTs, but they are equally valid for an effective theory approach to the standard model. This eliminates concerns about the \textit{quantum stability} of the hierarchy of the Higgs mass, but the question as to why   $G_F/G_N\gg 1$ remains. 

M. S. is captivated by an old observation that the symmetry of the classical standard model is enhanced to the full conformal group if the mass of the Higgs boson in it is set at zero. Therefore, what this symmetry can add to the discussion of the hierarchy problem is reviewed and explored.  \\

The analysis of  G. D. was based on the definition of quantum gravity as a causal unitary theory of a massless spin-2 field.  We later show that this conservative input  allows certain powerful conclusions to be drawn about the nature of gravity and its UV completion.  
 
 The analyticity and causality properties of the Källén-Lehmann spectral representation of the spin-2 correlators exclude the possibility of an asymptotically safe or weak gravity. 
 It is impossible to bypass the control of UV gravity 
 by black holes.   For this reason, in general, any type of Wilsonian UV completion of gravity is excluded.
  Instead,  the high-energy gravity is dominated by black holes, with a possible intermediate regime controlled by string excitations and/or other species.  
  
  This supports the view that the $S$-matrix formulation of quantum gravity, which presently is the only existing 
  formulation, is not due to a limitation of our current knowledge 
 but rather is  fundamental.  In particular,  this explains why 
 the $S$-matrix  formulation  is organic in string theory. 
 Although in some discussions the string-theoretic knowledge is used as an useful reference framework that makes certain phenomena 
 explicit, the discussion is kept maximally 
 general.  
 
  The aforementioned features determine the view of  naturalness 
  presented by G. D.   Namely, the two crucial concepts, 
  black holes  and the $S$ matrix, shape the picture. 
 
   Since both entities are directly sensitive to the vacuum, 
   they severely restrict its structure.   
     In particular,  they exclude the cosmological constant as a possible contributor to the energy budget of our Universe.   As a by-product, this nullifies the cosmological constant puzzle
 and demands that dark energy come from a time-dependent field. 
 
    The restriction of the vacuum directly influences the 
    strong-$CP$ problem, promoting it to a universal  consistency issue extending beyond the vacuum of QCD. 
    All the sectors of the theory with nontrivial topological structure of the vacuum,  including gravity itself, are subject 
 to the new constraint. 
  The existence of axions or chiral fermions with anomalous symmetry  becomes mandatory  for each sector. 
  
   At the same time, gravity sharpens the hierarchy problem
   from two sides.  The black holes impose an absolute
   non-perturbative cutoff on particle masses 
   and simultaneously necessitates the existence of new
   massive degrees of freedom in the form of 
   quantum micro black holes around the Planck mass. 
   
  G. D. argued that the $S$-matrix formulation of gravity strongly impacts a much different concept of naturalness: the naturalness of \textit{plentitude}. This concept is realized by theories that provide a plentitude of vacuum states that scan the value of a parameter such as the Higgs mass. 
  If the theory possesses  a mechanism that actualizes  these values as well as the mechanism that selects the right one, the  hierarchy can be explained without any low-energy physics protecting the Higgs mass against UV-sensitive quantum corrections. 
   
   An example of such a selection mechanism can be the application of  the anthropic 
principle \cite{Carr:1979sg,Vilenkin:1994ua} to the Higgs mass \cite{Agrawal:1997gf}.  
 An alternative proposal is the entropic selection \cite{attractor,att1}.  In that scenario the Universe is cosmologically driven to a vacuum with a hierarchically small Higgs mass owing to its maximal degeneracy (vacuum entropy). 
 
  G. D. argues that the existing proposals based on the naturalness of plentitude are in tension with the $S$-matrix formulation of quantum gravity 
  since the plentitude is actualized via the eternal inflation \cite{eternalV,eternalL}.   This is incompatible with the $S$ matrix. 
  Thus, by excluding the possibility of an eternally inflating de Sitter landscape, gravity eliminates the options of the anthropic  selection as well as the entropic cosmological relaxation of the Higgs mass.  
    This strengthens the case for new physics not far above the weak scale.  \\

In the first part of our review (Secs.  \ref{critics}--\ref{msconcl}), M. S. argues against naturalness and the assertions drawn from it. His main emphasis is on the discussion of the crucial assertion of the naturalness considerations, that new heavy physics ``contributes'' to the Higgs boson mass. M. S. also overviews the role of conformal symmetry in the hierarchy problem and discusses attempts to relate the Planck and Fermi scales to one another.  The importance of gravity in the discussion of the hierarchy problem is further stressed by G. D. in Secs.~\ref{GD}--\ref{gdconcl}, Appendixes~\ref{app} and \ref{appB}.  As for one of the main questions posed in this review---namely, whether the hierarchy problem implies new physics around the Fermi scale--- we were not able to reach a consensus. We leave it to our readers to draw their own conclusions. 

\section{What is Naturalness? M.~S.'s View}
\label{critics}
\subsection{Vision of history of naturalness in the standard model}
\label{history}

 Since M. S. disputes several naturalness points in the following, he decided to quote the assertions from the original articles rather than invent his own. Misinterpretations of other researchers' statements, if there are any, are his responsibility. He finds it important to look at the primary sources since the discussion of naturalness later in the review basically builds on these initial points.

Although the two scales --- the Fermi and the Planck --- were known well before 1970s,  the concept of naturalness in its present form was conceived only at that time. In all likelihood the reason was that particle physics and gravity were considered two unrelated branches of physics. The first branch addresses elementary particles and their interactions described by QFT, whereas the second branch deals with the geometry of space-time described via Einstein's theory of gravity and the movement of astronomical bodies. Moreover, the strength of gravitational interactions between elementary particles is so small that it can be neglected at all available energies.  

The 1970s brought the invention of grand unified theories (GUTs) of strong, weak, and electromagnetic interactions \cite{Pati:1974yy,Georgi:1974sy,Georgi:1974yf} and conjecturing that there could be new interactions and new scales in particle physics, highly exceeding the Fermi scale. The GUT energy scale, where all three interactions of the standard model have the same strength, was estimated to be $M_{GUT}\sim 10^{14}$ GeV --- very large, but smaller than the Planck scale.  It gives the order of magnitude of the mass of new particles --- leptoquarks--- transmitting the reactions with baryon and lepton number non-conservation. The conceptual principles of GUT construction are the same as those for the standard model: they employ gauge symmetries and fermionic multiplets while using the scalar fields for spontaneous symmetry breaking. Therefore, the challenge of how to live with two highly distinct energy scales ( GUT and Fermi)  entirely within QFT has appeared. This is typically referred to as the gauge hierarchy problem. The Planck scale is always present, but the absence of the renormalizable theory of gravity did not (and still does not) allow robust conclusions of how to handle the Planck-Fermi hierarchy to be drawn.

Soon after the GUTs were invented, Gildener \cite{Gildener:1976ai} stated, ``[O]ne cannot artificially establish a gauge hierarchy of any desired magnitude by arbitrarily adjusting the scalar-field parameters in the Lagrangian and using the tree approximation to the potential;  radiative corrections will set an upper bound on such a hierarchy.''   His argument was as follows. GUTs usually contain two scalar multiplets. One is used to break the unifying group down to the standard model one $\mathrm{SU}(3)\times \mathrm{SU}(2)\times \mathrm{U}(1)$. It must have a large vacuum expectation value of the order of the GUT scale. Another multiplet is used to break the SM group down to U(1). It must have a small vacuum expectation value of the order of the Fermi scale. These scalar multiplets interact with each other, meaning that to get a required hierarchy of scales, the tree masses of these multiplets must be large and adjusted (or fine-tuned) to each other with high accuracy of the order of $M_F^2/M_{GUT}^2\sim 10^{-24}$. Fine-tuning means in general that a specific combination of two large numbers [say, mass parameters of  $\underline{5}$ - and  $\underline{24}$ - plets of SU(5)] should be adjusted in such a way that it is extremely small. An equivalent reformulation of this problem is known as the doublet-triplet splitting problem; for a review, see \cite{Mohapatra:1997sp}, and for a recent reanalysis, see \cite{Boer:2019qkn}.  The SU(5) GUT symmetry breaking splits a fundamental 5-plet  into a light doublet (the Higgs field) and a scalar leptoquark - SU(3) triplet whose masses remain of the order of the GUT breaking scale. To maintain this hierarchy, the same type of fine-tuning is needed. Gildener argued that even if this fine-tuning is done, the radiative corrections set up an upper bound on a ratio of the vector boson masses of the order of ${\cal O}(1/\sqrt{\alpha})$, where $\alpha$ is the fine-structure constant, making GUTs impossible.

It was soon realized that this was not the case, and there is no limit to gauge hierarchies coming from perturbation theory \cite{Buras:1977yy,Weinberg:1978ym}. Nevertheless, it was reasoned that the hierarchy is not natural, as getting it would require fine-tunings between the different orders of perturbation theory:  one should adjust the loop contributions up to a high order $N$ of perturbation theory, $N\sim 2\log(M_{GUT}/M_F)/\log(1/\alpha)\sim 10$. Note that the gauge hierarchy (or doublet-triplet splitting) problem in GUTs has two layers. First, one needs an initial choice of parameters at the tree level to establish the hierarchy between the electroweak scale and the GUT scale. Second, one needs additional fine-tunings to keep this dramatic doublet-triplet splitting stable against loop corrections. 

To our knowledge, the first formulation of the naturalness criterion in the context of the standard model was done by Susskind \cite{Susskind:1978ms}, though the researcher attributed it to Wilson in a footnote\footnote{ ``The particular concept of naturalness and the objections to scalar fields described in this paper are due to K. Wilson, private communication.''   The only remark Wilson made in his well-known paper \cite{Wilson:1970ag} that may be related to naturalness is, ``It is interesting to note that there are no weakly coupled scalar particles in nature; scalar particles are the only kind of free particles whose mass term does not break either an internal or a gauge symmetry.''}.

Here is the quotation from Ref.~\cite{Susskind:1978ms} (italics, which identify the points that we later discuss, are ours), ``The need for fundamental scalar fields in the theory of weak and electromagnetic forces is a \textit{serious flaw}. Aside from the subjective aesthetic argument, there exists a real difficulty connected with the \textit{quadratic mass divergences} which always accompany scalar fields.  \textit{These divergences} violate a concept of naturalness which requires the observable properties of a theory to be stable against minute variations of the \textit{fundamental parameters}.''

The complete theory was assumed to have a fundamental length scale $\Lambda^{-1}$ that serves as a real cutoff and can be as large as the Planck scale. To illustrate the unnatural adjustment, Ref.~\cite{Susskind:1978ms}  proposed to ``consider a particle which \textit{receives a self-energy which is quadratic in} $\Lambda$.''  The physical mass $m$ is then
\be
m^2=m_0^2+g_0^2\Lambda^2\,,
\label{quad}
\ee
where $m_0$ and $g_0$ are the bare mass and coupling and the second term is the self-energy contribution. Assuming that the physical mass of the scalar is $\sim 100$ GeV, $g_0 \sim 1$, and $\Lambda \sim M_P$, one finds that the bare mass $m_0$ must be fine-tuned to the self-energy with extraordinary accuracy, one part in $10^{34}$,
\be
\label{fine}
m_0^2=-g_0^2\Lambda^2\left(1-\frac{m^2}{g_0^2\Lambda^2}\right)\,.
\ee

Susskind concluded, ``Such adjustments are unnatural and will be assumed absent in the correct theory. Unfortunately, all present theories contain such unnatural adjustments because of the \textit{quadratic divergences in the scalar-particle masses}.'' Veltman~\cite{Veltman:1980mj} offered a similar definition of naturalness, ``Nevertheless it is possible to say something by introducing the criterium of naturalness. This criterium is that radiative corrections are supposed to be of the same order (or much smaller) than the actually observed values.'' 

The next step in the discussion of naturalness was likely made by 't Hooft \cite{tHooft:1979rat}, who introduced what is now called technical naturalness without any reference to gravity or grand unification. He wrote, ``[I]t is unlikely that the microscopic equations contain various free parameters that are carefully adjusted by Nature to give cancelling effects such that the macroscopic systems have some special properties. This is a philosophy which we would like to apply to the unified gauge theories: the effective interactions at a large length scale, corresponding to a low energy scale $\mu_1$, should follow from the properties at a much smaller length scale, or higher energy scale $\mu_2$, without the requirement that various different parameters at the energy scale $\mu_2$ match with an accuracy of the order of $\mu_1/\mu_2$. That would be unnatural. On the other hand, if at the energy scale $\mu_2$ some parameters would be very small, say $\alpha(\mu_2)={\cal O}(\mu_1/\mu_2)$, then this may still be natural, provided that this property would not be spoilt \textit{by any higher order effects}. We now conjecture that the following dogma should be followed: at any energy scale $\mu$, a physical parameter or set of physical parameters $\alpha_i(\mu)$ is allowed to be very small only if the replacement $\alpha_i(\mu)=0$ would increase the symmetry of the system.  In what follows, this is what we mean by naturalness\ldots{}. As we will see, naturalness will put the severest restriction on the occurrence of scalar particles in renormalizable theories. In fact, we conjecture that this is the reason why light, weakly interacting scalar particles are not seen.''

While discussing the simplest interacting scalar theory, which is given by the Lagrangian
\be
\label{phi4}
L=\frac{1}{2}(\partial_\mu\phi)^2 -\frac{1}{2} m^2\phi^2-\frac{\lambda}{4}\phi^4
\ee
't Hooft concluded that naturalness  breaks down at the scale $m/\sqrt{\lambda}$, essentially coinciding with the cutoff $\Lambda$ at which the fine-tuning appearing in Eq. (\ref{fine}) is absent. The limit of the theory when $m \to 0$ leads to an enhancement of the symmetry from Poincaré to conformal group symmetry (which includes, in particular, scale transformations forbidding the mass term) and would make the small mass  natural according to his definition. This is, however, rejected, since according to a footnote in this work, ``Conformal symmetry is violated at the quantum level.'' When this criterion is applied to the standard model, Ref.~\cite{tHooft:1979rat} concluded that the SM is unnatural at scales larger than $174$ GeV.

To summarize, the works in the 1970s concluded that the theories with light fundamental scalar fields (in particular, the standard model) are unnatural unless there is a cutoff (new physics) at energies of the order of the Fermi scale. This comes about because the radiative corrections to the scalar mass are quadratically divergent, meaning that they are proportional to the square of the cutoff. This leads to the necessity to tune the bare scalar mass to these radiative corrections, which does not sound natural.  For example, if the cutoff is as large as the Planck scale, the level of fine-tuning is $10^{-34}$. In addition, the mass term of the scalar particles does not break ``either an internal or a gauge symmetry,'' whereas the conformal symmetry that would forbid it is broken ``at the quantum level.'' We emphasize once more that the previously discussed cutoff indicates a physical quantity, fixing the energy scale of the onset of new physics not included in the standard model. This should not be confused with the artificial technical ``running'' mass scale (also called the cutoff) introduced to regulate the divergent Feynman diagrams  (for example, the mass of Pauli-Villars auxiliary fields and the maximum momentum in cutoff regularization). The technical cutoff is eventually sent to infinity, and no physical results depend on it. Nevertheless, the presence of quadratic divergences associated with the computation of loop corrections is in one-to-one correspondence with the naturalness criterion introduced in these works.  In other words, all theories without quadratic divergences are called natural, and all theories that are called natural do not have quadratic divergences or have a physical cutoff right above the Fermi scale.

An identical picture arises with the use of the Wilsonian approach to QFT, which is based on integrating out of physical degrees of freedom above a certain energy scale $\Lambda$.  Again, one should distinguish between the running unphysical cutoff entering the functional renormalization group equations \cite{Wilson:1973jj,Polchinski:1983gv,Wetterich:1992yh} and the physical cutoff identified with the region of validity of the low-energy EFT. It has been argued that to get the low-energy effective theory described using the standard model, one should take all sorts of $\mathrm{SU}(3)\times \mathrm{SU}(2)\times \mathrm{U}(1)$ gauge-invariant operators ${\cal O}_n$ of mass dimension $n$ constructed from the SM fields and then write the effective action as 
\be
\label{effact}
\sum_{n=0}^\infty {\cal O}_n \Lambda^{4-n}\,.
\ee 
The operators of dimension 4 or fewer constitute the Lagrangian of the SM. In contrast, higher-dimensional operators that are suppressed by several powers of the cutoff scale $\Lambda$ lead to different effects, such as neutrino masses or proton decay \cite{Weinberg:1979sa,Wilczek:1979hc}. There are operators with a mass dimension smaller than 4, namely, the unit operator and $H^\dagger H$, where $H$ is the Higgs field.  The first operator corresponds to the vacuum energy (the cosmological constant, which is discussed in Sec. \ref{cc} from the naturalness point of view), while the second one corresponds to the Higgs boson mass.  The vacuum energy diagrams are divergent as the fourth power of the cutoff, while the Higgs self-energy diagrams are divergent as the second power. The fine-tuning puzzle is why the low-energy radiative corrections nearly cancel the high-energy contributions to these quantities.

Blaming the scalar fields for unnatural behavior hints at how to construct natural models that are free from the aforementioned drawbacks. Note that the following strategies do not make the cosmological constant  natural.

One of the directions taken was to get rid of fundamental scalar fields altogether (i.e. , remove the source of quadratic divergences) and replace them with bound states of new fermions that are kept together by confining sources of new QCD-like gauge interactions \cite{Weinberg:1975gm,Susskind:1978ms}. These theories were initially known as technicolor and extended technicolor and later known as theories with dynamical electroweak symmetry breaking or with the composite Higgs boson; for a recent review, see \cite{Cacciapaglia:2020kgq}.  This leads to a natural theory if the scale of new strong interactions is of the order of the Fermi scale.

Another direction is related to the desire to have enhanced symmetry when the scalar-particle mass is set at zero. This happens in SUSY models, where the scalar masses are the same as those of their supersymmetric partners: fermions. The symmetry is enhanced to a chiral one when the fermion mass is set at zero. The soft explicit or spontaneous SUSY  breaking  (required by the phenomenology; no SUSY partners were seen in any experiment) can be organized in such a way that no quadratic divergences appear in the theory \cite{Girardello:1981wz}, leading to a natural theory, if the cutoff (the scale of SUSY breaking in this case) is of the order of the Fermi scale; see \cite{Chung:2003fi} for a review.

A more drastic idea is to say that the very large (in comparison with the Fermi scale) Planck mass is not as fundamental, and the mass scale associated with the true gravity interactions is in fact of the order of the Fermi scale, making the SM Higgs boson mass natural. This scenario requires the presence of large spatial extra dimensions \cite{Arkani-Hamed:1998jmv,Antoniadis:1998ig} or that we live on a four-dimensional brane embedded in higher-dimensional space-time \cite{RS,Randall:1999vf}; for an earlier work, see \cite{Rubakov:1983bb}.

The concept of naturalness (called \textit{old naturalness} in the following) has evolved since the 1970s. For example, contrary to what 't Hooft was advocating for, the supporters of this way of thinking said  \cite{Craig:2022eqo}, ``The Standard Model in isolation does not suffer from a Hierarchy Problem.'' According to the common lore \cite{Cohen:2019wxr,Craig:2022eqo}, it appears only if the SM is embedded in some hypothetical theory taking over the SM at energies above $\Lambda$, which is in full accordance with the initial concern of Ref.~\cite{Susskind:1978ms}. Moreover, it is sometimes added that the hierarchy problem appears only in theories where the Higgs mass is calculable  in terms of the fundamental parameters of whatever the UV completion of the standard model is. M. S. does not know if this aspect of the hierarchy problem is shared by everybody working on naturalness; for instance, it was not mentioned in the most recent reviews \cite{Hook:2023yzd,Craig:2022eqo} or in \cite{Branchina:2022jqc}. This is called \textit{new naturalness} in the following.

From the theoretical side, in M. S.'s opinion none of the ideas toward naturalness have yet led to the construction of a theory that supersedes the standard model in terms of its beauty, simplicity, calculability, number of parameters,  and transparency of principles. The Higgs boson, according to all of the latest measurements, behaves like a weakly coupled fundamental scalar field, contrary to expectations for naturalness.  Experimentally, the searches for new physics beyond the SM produced strong constraints on different particles predicted by natural theories. The concept of naturalness has been strongly challenged by moving the cutoff $\Lambda$ well above the Fermi scale, as follows from both direct (ATLAS and CMS) and indirect (LHCb, and NA62) experiments.  This means that fine-tuning of the parameters is needed even in the previously described natural theories, making them unnatural.

Given these circumstances, M. S. strongly believes that the time has come to reanalyze the same starting points that led to the concept of naturalness  and to the conclusion that there must be new physics near the Fermi scale. The proponents of naturalness also accept that the formulation of the concept is not precise and not guaranteed to work. A couple of examples characterizing this are a ``somewhat nebulous definition of naturalness''\cite{Craig:2022eqo} and, from Ref.~\cite{Giudice:2013yca}, ``The naturalness principle is certainly not a necessary condition, indispensable for the internal consistency of the theory.''  Thus, Sec.~\ref{oldnat} is devoted to arguing against the naturalness concept. \subsection{Old naturalness}
\label{oldnat}

 The naturalness criterion is about quantum physics and radiative corrections. If physics were classical, the difference between the different scales in nature (as, again, the Fermi and the Planck scales) would be surprising and would call for explanation, but it would not lead to the previously discussed fine-tunings or to a conclusion about the necessity of new physics between these two scales. Moreover, the naturalness  is about quantum corrections to the mass of a scalar particle that are quadratically divergent and thus depend on the cutoff as $\Lambda^2$. To develop our arguments, we start with the stand-alone standard model (meaning that it is first considered a fundamental rather than an effective field theory), add to it heavy particles, and then discuss GUTs and gravity.  We then discuss naturalness in a finite formulation of quantum field theory. We finally move to a more refined formulation of naturalness associated with the requirement of computability of the Higgs mass in Sec. \ref{new}.
 
\begin{figure}[tb]
\centerline{\includegraphics[width=0.5\textwidth, angle = 0]{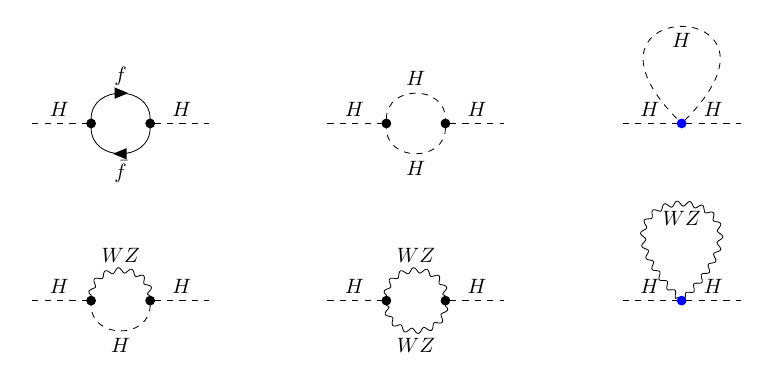}}
\caption{One-loop self-energy diagrams in the unitary gauge contributing  to the Higgs mass.} 
 \label{selfenergy}
\end{figure}

 The computation of the radiative correction to the Higgs mass in the SM is associated with the diagrams shown in Fig. \ref{selfenergy} and gives in the cutoff regularisation (see, e.g. \cite{Giudice:2013yca}),
\ba
\label{masscorr}
m_H^2&=&m_0^2+\delta m_h^2\,,\\
\delta m_h^2 &=& \frac{3 G_F}{4\sqrt{2}\pi^2}\left( 4m_t^2-2m_W^2-m_Z^2 - m_H^2 \right)\Lambda^2\,,
\nonumber
\ea
where $m_i$ are the particle masses in obvious notations. Since the SM is considered here a stand-alone theory, the cutoff $\Lambda$ is not a scale of new physics (it is absent by definition), but rather a parameter that cuts the loop momentum integrals.  If $\Lambda$ is large, to get a small physical Higgs mass, one should fine-tune the tree (or bare) value $m_0$  to the radiative correction $\delta m_h^2$; this is unnatural. Following the previously quoted Veltman criterion (radiative corrections should be smaller than the observable mass of the Higgs boson), one may conclude that the cutoff $\Lambda$ should be below about 500 GeV and that new physics should come around this energy to evade the fine-tuning. 

This argument appears to be sound, but there is a caveat. The parameter $m_0$ and the radiative correction $\delta m_h^2$ cannot be independently measured. All observables in the SM, including particle masses and cross sections, depend only on the physical Higgs mass (that is, on the combination $m_0^2+\delta m_h^2$). In other words, fine-tuning is required between unphysical quantities, which are the instruments of our internal ``kitchen''  to cook up the physical results.  Therefore, the stand-alone standard model is a theory where no fine-tuning between any physical parameters is required. This statement is presumably shared by many and is associated with the fact that the SM contains just one energy scale: that of Fermi\footnote{The Landau poles in the Higgs self-coupling and hypercharge gauge couplings at nonperturbatively high energies may signal the inconsistency of the theory in the UV \cite{Landau:1954cxv} or may simply indicate that the SM is entering the strongly coupled regime \cite{Bogolyubov:1959vck,Romatschke:2023sce}. In any event, physicswise, this is irrelevant, as these poles are above the Planck scale.\label{landau}}. 

We now make the situation somewhat more complicated by considering a realistic extension of the standard model by three Majorana fermions, or heavy neutral leptons (HNLs) $N_I$, to use the terminology of the Particle Data Group.  As mentioned, this theory can solve all the experimental drawbacks of the standard model in a wide range of Majorana masses; see \cite{Boyarsky:2009ix} for a review. The Lagrangian is that of the type I seesaw model 
\be
\mathcal{L} = \mathcal{L}_{\rm SM} + i\, \bar{N}_{I} \gamma^\mu \partial_\mu N_{I} - F_{\alpha I} \bar{L}_\alpha N_{I} \tilde{H} - \frac{M_{I J}}{2} \bar{N}_I^c N_J + h.c.\,,
\label{lagr}
\ee
where  $\mathcal{L}_{\rm SM}$  is the Lagrangian of the SM, $F_{\alpha I}$ are Yukawa couplings, $H$ is the Higgs field, and  $N_I$ are the new states. Contrary to the quarks and charged leptons, which get their masses from a Yukawa interaction with the Higgs field, the masses of HNLs [which are $\mathrm{SU}(3)\times \mathrm{SU}(2)\times \mathrm{U}(1)$ singlets] depend on an additional parameter: the Majorana mass $M_{I J}$. The value of the Majorana mass (and therefore the value of the physical mass of an HNL) is not related to the Higgs vacuum expectation value. This value cannot be found in neutrino oscillation experiments. The seesaw ideology \cite{Minkowski:1977sc,Yanagida:1979as,Gell-Mann:1979vob,Glashow:1979nm,Mohapatra:1979ia}, which assumes  that the values of the new Yukawa couplings are of the order of 1, places the values of Majorana masses of HNLs to a large value that far exceeds the Fermi scale, say,  $M_I\sim M \sim 10^{10}$ GeV.  This theory now differs from the stand-alone standard model, as it contains two well-separated mass scales. To construct a low-energy effective field theory that is valid well below $M$ (this is our standard model), the heavy HNLs must be integrated out. Now, the cutoff $\Lambda$ in Eq. (\ref{masscorr}) seems to acquire the physical sense, $\Lambda\simeq M$, and it looks as though the fine-tuning issue is coming back. To put it more precisely, are there any fine-tunings in this theory making it unnatural? 

As in the discussion of the SM, one can compute the radiative corrections to the Higgs mass getting
\be
\delta m_h^2 = A\Lambda^2+ B M^2 \log (M^2/\Lambda^2)+...\,,
\label{masscorr1}
\ee
where $A$ and $B$ are some combinations of the Yukawa couplings, in particular, $B\propto F_{\alpha I}^2$, and dots denote the higher-order contributions.  In the modified minimal subtraction ($\overline{\rm MS}$) renormalization scheme based on dimensional regularization (DimReg), the quadratic divergences are absent, so only the second term in $\delta m_h^2$ is present, with $\log (M^2/\Lambda^2)$ replaced by the pole term $\sim 1/\epsilon$ ($\epsilon$ is a deviation of space-time dimension from dimension 4) and the logarithmic contribution $\log (M^2/\mu^2)$, with the 't Hooft normalization scale $\mu$. Even leaving aside the quadratic cutoff contribution, it looks as though there is fine-tuning involved. $m_0$ should be adjusted with high precision to the contribution that is now proportional to the very large mass of the HNL. Moreover, following the logic of Ref.~\cite{Gildener:1976ai}, one should also include higher loop contributions until $(F^2)^N M^2$ becomes smaller than the Higgs mass\footnote{The example of this kind of arguing for naturalness was given in \cite{Vissani:1997ys}, was reproduced in \cite{Shaposhnikov:2007nj}, was generalized in \cite{Farina:2013mla,deGouvea:2014xba}, and was used in \cite{Giudice:2013yca,Cohen:2019wxr} to support the idea that new high scales would feed into the Higgs mass parameter.}. However, as in the discussion of the SM, the parameter $m_0$ cannot be independently measured. All the physical effects depend on the combination in Eq. (\ref{masscorr1}). In other words, the required fine-tuning is needed between the unphysical parameters and thus is also unphysical. Therefore, the theory in Eq. (\ref{lagr}),  with its highly separated mass scales ( the Fermi scale and the mass scale of the superheavy HNLs), is free from any fine-tuning that would make physical sense. In other words, though the SM is an effective field theory in a Wilsonian sense, and there is heavy new physics and thus the physical cutoff, there are no naturalness issues. It does make sense to ask why $M_N \gg m_H$ since this is about measurable quantities, but the question about fine-tunings does not make sense. 

We now begin a discussion of naturalness in grand unified theories. This example is almost identical to that of superheavy HNLs. To this end, one can consider a simplified theory involving two fields $\Phi$ and $\phi$, similar to what was done, for instance, in \cite{Gildener:1976ai}.  The first field can be thought of as an analogue of the 24-plet of SU(5) with a large vacuum expectation value $V$ of the order of the GUT scale $\sim 10^{15}$ GeV,  giving the mass $M_X$ to the leptoquarks. The second field can be thought of as an analogue of the 5-plet with the vacuum expectation $v$ value fixing the Fermi scale and the Higgs mass. The Lagrangian is:
\be
\label{L2}
\L=  \frac{1}{2} \left(\d_\mu \phi\right)  \left(\d^\mu \phi\right)+ \frac{1}{2} \left(\d_\mu \Phi\right)  \left(\d^\mu \Phi\right) - V(\phi,\Phi)\,,
\ee
\[
V(\phi,\Phi)=\frac{m^2}{2}\phi^2  + \frac{M^2}{2}\Phi^2 + \frac{\lambda_\phi}{4} \phi^4+ \frac{\lambda_{\phi\Phi} }{4} \phi^2\Phi^2 + \frac{\lambda_\Phi}{4} \Phi^4\,. 
\]
Working out the minimization of the potential, one finds that for the coupling constants of the order of 1 (in particular, $\lambda_{\phi\Phi}\neq0$), both mass parameters, $m^2$ and $M^2$, must be of the order of the GUT scale and must be fine-tuned to each other with high accuracy to get a small value of the Higgs mass. This type of fine-tuning, though, depends on the way the potential in Eq. (\ref{L2}) is parametrized. The parameters $m^2$ and $M^2$ can be expressed through the vacuum expectation values $v$ and $V$. If $v$ is small, the Higgs mass will automatically be small, without fine-tuning. 

What about the quantum corrections? The previous story is repeated. The quantum corrections to the Higgs mass by naïve power counting are proportional to the large mass $M_X^2$, as in Eq. (\ref{masscorr}). The fine-tuning between the bare value of the Higgs mass and the corrections is required.  However, there is no unique definition of the radiative corrections and the bare mass; these parameters cannot be measured independently, meaning that the fine-tunings between them is not physical.  As previously, the presence of the large physical cutoff in the EFT of the light field does not mean that the theory is unnatural.

In fact, the fine-tuning problem in GUTs was settled a long ago, but this does not seem to be widely appreciated.  As mentioned, the necessity of the initial fine-tuning depends on the choice of the fundamental parameters of the action and thus cannot be expressed in measurable physical terms. For instance, if the fundamental parameters are the mass terms of different GUT scalar multiplets, fine-tuning is needed. If the fundamental parameters are the vacuum expectation values (VEVs) of the multiplets, no fine-tuning is necessary; see \cite{Boer:2019qkn}. As for the radiative corrections, they are not uniquely defined and depend on the renormalization procedure. The latter can be constructed in such a way that no fine-tunings are needed for any order of perturbation theory \cite{Kazama:1981fx}. The same is true in the finite formulation of the QFT developed in \cite{Mooij:2021ojy,Mooij:2021lbc,Mooij:2024rys}. To reiterate:  there is the physics problem of why the GUT scale is so much larger than the Fermi scale, but the problem about the stability of the hierarchy is artificial and related to the choice of formalism but not the physics. This is valid even if the effective low-energy theory is embedded in a more fundamental theory with a large mass scale, playing the role of a physical cutoff.

Yet another example, now in a UV-complete theory by construction. Suppose that space-time is discrete and is a rectangular lattice with the lattice spacing $a$.  Take the action corresponding to the standard lattice $\lambda \phi^4$ theory,  discretizing the  Lagrangian in Eq. (\ref{phi4}).  This model is characterized by three independent constants: $a$, the mass parameter $m$, and the scalar self-coupling $\lambda$. None of these parameters can be computed; they should be taken from an experiment.  The theory is finite if the standard technique of QFT is used. Imagine that we want to have a light scalar particle with a physical mass $m_H$ that is  much smaller than $1/a$ and describe the physics at distances that highly exceed the lattice spacing. If we declare that the fundamental parameters are $a$,  $m$, and $\lambda$, one would have to tune the large (in comparison with the scalar mass) values $m$ and $1/a$ in a specific way, as is done in practice in the lattice simulations. The Wilsonian integrating out of the modes with energies $\sim 1/a$ would lead to a relation $m_H^2 \sim m^2+{\cal O}(1/a^2)$, which indicates the necessity of the fine-tuning. However, if we say that the fundamental parameters are $a$, $m_H$, and $\lambda$, no fine-tuning between them is needed, though the question of why $m_H \ll 1/a$ remains.

Thus far, we have been considering renormalizable  (or even finite)  field theories, where all conclusions can be tested using a well-developed machinery of renormalization, as was discussed in \cite{Wetterich:1983bi}.  We now consider what happens with naturalness if we add gravity and use perturbation theory along the lines of the previous discussion. A possible Lagrangian of this theory can be written as 
\be
\mathcal{L} = \mathcal{L}_{\rm SM} -\xi H^\dagger H R - \frac{M_P^2}{2}R -\epsilon_{\rm vac}\,,
\label{grav}
\ee
where $R$ is the curvature scalar, $\epsilon_{\rm vac}$ is the vacuum energy (the cosmological constant), and $\xi$ is the nonminimal coupling of the Higgs field to gravity.  This action is not unique and depends on the formulation of gravity [for example, the metric, Palatini, and Einstein-Cartan formulations; see \cite{Shaposhnikov:2020frq} for a discussion],  but that is irrelevant to the current discussion. 

This theory is not renormalizable, meaning that it lacks predictability at high energies and may not have a sound UV completion. To remove divergences from Green's functions, one has to add an infinite number of counterterms of all possible structures that are consistent with the gauge symmetry of the SM and general covariance. In particular, in the cutoff regularization, terms such as $H^\dagger H \Lambda^2(\Lambda^2/M_P^2)^N$ , with $N=0,1,2,\ldots$, must be added. These terms are related to the naturalness of the Higgs mass. In the $\overline{\rm MS}$ scheme, where the dimension $D$ of the space-time is fractional ($D=4-2\epsilon$), the counterterms have the structure  $H^\dagger H m_H^2(m_H^2/M_P^2)^N/\epsilon^l$, where $l$ is a positive integer. Exactly as before, in any type of computational scheme, the bare Higgs mass must be adjusted to the radiative corrections, which cannot be measured separately.  Again, there is no fine-tuning between the physical parameters.

For the preceding discussion, the quadratic divergences (and in fact any type of divergences) in the scalar mass were not that relevant. The arguments would go through for any parameter of the standard model, such as fermion masses and coupling constant, and are simply adaptations of the standard renormalization procedure to naturalness.  The arguments can be made even more transparent with the use of the formulation of quantum field theories without infinities considered in Sec.~\ref{finit} \cite{Blaer:1974foy,Callan:1975vs,tHooft:2004bkn,Neumaier2015,Mooij:2021ojy,Mooij:2021lbc,Mooij:2024rys,Ageeva:2024qie}. \subsection{Finite formulations of QFT}
\label{finit}

 Section~\ref{oldnat} may cause uneasy feelings since we were using divergent Feynman diagrams that do not have a mathematical sense. This may lead to a dream for a finite theory that can be formulated as follows. The computations we were doing in the SM, grand unified theories, etc., are all plagued with infinities. Suppose, for the sake of argument, that these infinities arise because the theory is incomplete and that in the ``theory of everything'' new particles or interactions at high energies cut off these divergences. Then, perhaps, the naturalness requirement may strike back.

In this section we argue that it is a formalism (of multiplicative renormalization) to blame, not the theory itself. The QFTs we are dealing with are already finite. This has been known since the 1950s  but has rarely been emphasized. 

The struggle with infinities in QFT led to the program of multiplicative renormalization, which works roughly in the following way \cite{Collins:1984xc}. First, regularize in some way the divergent Feynman diagrams (for instance, use the cutoff, Pauli-Villars, or dimensional regularization). Second, add the local counterterms to the action, choosing them in such a way that the divergences in the Green's functions are subtracted. 

As a result, the main goal of QFT has been achieved:  a certain set of the constants characterizing the theory (for QED it would be the mass of the electron and its charge; for the SM it would be the entire set of 19 parameters) can be used to get an infinite number of predictions, such as cross sections of different reactions and magnetic moments of elementary particles.  For renormalizable field theories, the number of fundamental parameters defining the theory is finite. For nonrenormalizable theories this number is infinite, but the program of the mapping between them and the cross sections is also well defined; see \cite{Kazakov:2020mfp,Kazakov:2023ugc} for a pair of discussions. The renormalization works as a toolbox for the mapping of finite parameters characterizing the theory to the infinite set of finite observables. This toolbox uses expressions that are formally infinite and do not make sense in the absence of regularization.  

One should be able to bypass the steps with infinite expressions and formulate ways to do computations in QFT that are free from any divergences at every step.   The mere existence of such a formalism challenges the naturalness concept. Indeed, if there are no UV divergences and all expressions are finite, the computation of low-energy observables should not require knowledge of the UV domain of the theory. In addition,  there is no difference in terms of divergences between the scalar, fermion, and vector particles, putting all of them on an equal footing. 

There are at least three formalisms that can do the computations in QFT in a divergence-free way. Two of them were designed to handle renormalizable theories \cite{Callan:1975vs,Blaer:1974foy,tHooft:2004bkn,Mooij:2021ojy,Mooij:2021lbc}, though there are no doubts that they can be generalized to nonrenormalizable theories as well \cite{Ageeva:2024qie}, whereas historically the first Bogoliubov-Parasiuk-Hepp-Zimmermann (BPHZ) method works for any type of theory; see the textbook \cite{Bogoliubov1959} and more recent works \cite{Kazakov:2020mfp,Kazakov:2023ugc}. 

In the BPHZ a certain procedure (called $R$ operation) is applied to any Feynman graph (before performing integrations over internal momenta), changing the integrand prescribed by the Feynman rules to another one. The resulting expression is then integrated, with no infinities encountered.  This method is perturbative and can be applied to any single Feynman diagram. It does not require regularization or renormalization. Bogoliubov and Shirkov wrote in a more recent Russian edition of their book (translated here by M. S.), ``Given all this, we do not adhere to the renormalization terminology, considering the procedure of introducing countermembers as a formal technique ensuring finiteness of the computational results.'' Even if the BPHZ approach is well known, it has only rarely been explicitly appreciated as a convergent counterexample to the common lore that UV divergences are inescapable. 

Historically, the second approach is the Callan-Blaer method, which was based on Callan-Symanzik equations \cite{Callan:1970yg,Symanzik:1970rt}. These equations are normally represented as a tool for the investigation of the high-energy behavior of cross sections. The same equations can be used for the construction of a divergence-free and thus completely finite perturbation theory  \cite{Blaer:1974foy,Callan:1975vs}. They were generalized to the case of several scalar fields and used in \cite{Mooij:2021ojy,Mooij:2021lbc} for the analysis of the naturalness. For example, for the theory described by Eq. (\ref{phi4}), the equations for the Green's function read:
\be
2i m^2 ~(1+\gamma)\bar{\Gamma}^{(n)}_\theta= \left[  \left(m ~\frac{\d}{\d m} +\beta~\frac{\d}{\d \lambda}     \right)+n \gamma\right] \bar{\Gamma}^{(n)}\,,
\label{calrel}
\ee
\[
2im^2~(1+\gamma)  \bar{\Gamma}^{(n)}_{\theta \theta} = \left(m~\frac{\d}{\d m} +\beta~\frac{\d}{\d \lambda}+n\gamma+\gamma_\theta\right)\bar{\Gamma}^{(n)}_\theta\,,
\]
where $\bar{\Gamma}^{(n)}$ are the $n$-point vertices that we are interested in, whereas $\bar{\Gamma}^{(n)}_\theta$ and $ \bar{\Gamma}^{(n)}_{\theta \theta}$ are auxiliary functions and $\beta$, $\gamma$, and $\gamma_\theta$ are so-called anomalous dimensions.  These equations are supplemented by the boundary conditions related to the physical parameters of the theory: the scalar mass and self-interaction:
\[
\left[\frac{d}{dk^2}~\bar{\Gamma}^{(2)}(k^2)\right]_{k^2 = 0} =i, \qquad  \bar{\Gamma}^{(2)}\left(k^2 = 0\right) =i m^2,
\]  
\be
\bar{\Gamma}^{(4)}\left(k^2 = 0\right) =-i\lambda~.
\label{bounren}
\ee
Every aforementioned function and parameter is finite. See \cite{Mooij:2021ojy,Mooij:2021lbc} for a detailed discussion of how these equations should be used to get the physical quantities without encountering divergences at any step, and why the heavy scale does not feed into the light scale because of radiative corrections. The same program can be carried out for nonrenormalizable field theories \cite{Ageeva:2024qie}. 

The third method is from 't Hooft \cite{tHooft:2004bkn}. He proposed a set of exact finite-difference equations for irreducible two-, three -, and four-point vertices that do not contain any ultraviolet infinities. The parameters of the theory (such as the electron charge and mass in quantum electrodynamics) enter only in terms of freely adjustable integration constants, in close analogy with the previous method. The only discussion 't Hooft has about naturalness is quoted here, ``Our set of equations appears to be particularly elegant because no direct reference is made to the bare Lagrangian of the theory! All bare coupling parameters are generated by the integration constants when integrating these difference equations\ldots{}. The usual questions concerning `naturalness' are not affected by our procedure; if the integration constants lead to small amplitudes in the far infrared, this may be considered as `unnatural,' but there is no objection to that from a purely mathematical point of view.''

The finite formulations of QFT challenge the arguments in favor of supersymmetry or composite Higgs models based on the absence of quadratic divergences. The question about divergences, as we see, is formalism dependent, whereas the physics results should not depend on how computations are done. In the finite formulation of QFT, the quantum corrections to physics at the energy scale $E$ are dominated by the momenta of the same order since all expressions are given as convergent integrals, in full accordance with the Appelquist-Carazzone decoupling theorem  \cite{Appelquist:1974tg} , which indicates that the heavy fields decouple at low momenta.

From the finite QFT point of view, the standard model plus gravity is also a theory without any divergences. We are not satisfied with this theory:  it depends on an infinite number of parameters, and we do not understand its UV domain and cannot perform reliable computations there. Even at low energies, the number of relevant SM parameters appears to be too large for a theory that pretends to be an ultimate model of nature. However, it does not suffer from the fine-tuning concern. \subsection{Success of naturalness?}
\label{success}

 In most of the previously cited reviews about naturalness, it was argued that it has already led to several successful predictions or postdictions. The list includes the prediction of the positron, the postdiction of the $\rho$ meson from the charged and neutral pion mass difference, and an estimate of the mass of the $c$ quark. We now go through these arguments using well-understood renormalizable theories.

Reference~\cite{Craig:2022eqo} argued that if there were no positron, the electron self-energy would diverge with the UV cutoff as $e^2 \Lambda^2/m_e$. Adding the positron kills this power divergence and converts it into the logarithmic one. While this is presumably true, the analogy of the pathological theory without positrons with the SM does not sound justified. Indeed, contrary to the SM, a local renormalizable theory describing electromagnetic interactions of massive electrons existing without positrons does not exist. The healthy theory is the full renormalizable QED containing electrons and positrons. The SM is already as healthy as the QED. The nonrenormalizable theory without a positron in this respect is close to the nonrenormalizable Fermi theory of weak interactions. In both cases a conclusion about new physics can be drawn from tree unitarity \cite{Cornwall:1974km}, which serves as a solid argument.

Reference~\cite{Craig:2022eqo} related the argument for the existence of new physics ---the $c$ quark in this case--- to quadratic divergences in the mass difference between neutral kaons in a theory without $c$. This theory (SM without charm), however, is not renormalizable and thus suffers from tree unitarity issues. The conclusion about new physics follows from there, rather than from the quadratic divergences (the SM is tree unitary).

Now we take an example of the mass difference between charged and neutral pions. We go into somewhat more detail, as this example is used later in Sec. \ref{new}.  To begin, it is assumed that the pion theory is an EFT that must be UV completed at some mass scale. Then this mass difference is taken as a guide to what that mass scale must be. It is argued from naturalness \cite{Craig:2022eqo} that this difference (pretending that pions are elementary scalars) receives a quadratically divergent electromagnetic contribution (from a photon exchange) of the order of
\be
m_{\pi^+}^2 - m_{\pi^0}^2 \sim \frac{3 \alpha}{4\pi} \Lambda^2,
\label{pion}
\ee
with $\alpha$ the fine-structure constant and $\Lambda$ is taken as the cutoff at which the theory breaks down. Inserting the small pion mass difference on the left-hand side of Eq. (14) gives $\Lambda \leq 850$ MeV: a correct order of magnitude estimate of the $\rho$ meson mass $m_\rho$. 

This estimate happened to be parametrically the same as the rigorous computation of the electromagnetic pion mass difference in a UV-complete theory, containing pions as light particle excitations, QCD \cite{Donoghue:1993xb}, which reads
\be
m_{\pi^+}^2 - m_{\pi^0}^2 =\frac{3\alpha}{4\pi F_\pi^2}\int_0^\infty ds s \log\left(\frac{s}{\mu^2}\right)(\rho_A(s)-\rho_V(s))\,,
\label{pionex}
\ee
where $\rho_A(s)$ and $\rho_V(s)$ are the spectral densities of the axial and vector currents, respectively, and $F_\pi$ is the pion decay constant. The integral on the right-hand side of Eq. (15) is convergent  (because these two contributions asymptote to the same function in the UV domain, which is insensitive to spontaneous chiral symmetry breaking) and numerically is of the order of $F_\pi^2m_\rho^2$. It does not depend on the parameter $\mu$, which has nothing to do with the cutoff $\Lambda$ in Eq. (\ref{pion}) and is introduced simply to have the correct units.

How generic is the aforementioned consideration, and does it serve as a good analogy with the standard model? M. S. does not think so.  The low-energy theory of pions by itself is renormalizable; as such, it is valid up to exponentially high energies related to Landau poles in the coupling constants. The masses of particles in it are the experimental input and cannot be computed. The estimate in Eq. (\ref{pion}) in the stand-alone theory of pions does not make any sense, as the parameter $\Lambda$ is unphysical. The theory is perfectly self-consistent at the scale $\Lambda$ given by Eq. (\ref{pion}) and is predictable well above it. If one adds gravity and takes for granted that the Landau pole in the scalar and electromagnetic couplings pose the problem (see, however, footnote ~\ref{landau}), then it can only be considered as an EFT with the cutoff bounded from above either by the Planck scale or by the Landau pole, whichever is smaller. Only if one assumes that the EFT cutoff of this theory has nothing to do with the Planck scale or Landau pole energy and that  the theory embracing the theory of pions is QCD  does the estimate coming from Eq. (\ref{pionex}) make sense. These are strong assumptions.  The success of the naturalness paradigm with $\pi$ is thus not generic and is rooted deeply in the structure of the underlying renormalizable field theory: QCD in this case. The only statement that can be made is that the mass difference between the charged and neutral pions can be estimated with use of the naturalness in a confining theory with the spontaneous breaking of the chiral symmetry: QCD. Extending it to the SM contains an implicit, but strong, assumption that the theory superseding it is QCD-like and that the Higgs mass is computable in terms of its parameters. \subsection{New naturalness}
\label{new}

 The common feature of the previously considered theories is that there is an independent parameter of the theory that is associated with the light scalar mass: that of the Higgs boson. In other words, the Higgs mass in these theories cannot be predicted; it is simply taken from the experiment. This class of theories is vast: it includes the standard model, an extension of it by heavy neutral leptons, grand unified theories with or without supersymmetry, the minimal supersymmetric standard model (MSSM) and many of its variations, lattice $\phi^4$ theory and the like, and also all these theories with gravity added as an extra piece in the action. None of these theories are better than another from the point of view of fine-tunings. In these theories small and large masses can perfectly coexist, and there is no difference between classical field theory and quantum field theory in this respect. 

It is commonly believed, however,  that the ultimate theory of nature should contain a considerably smaller number of free parameters than the SM, just one essential scale --- presumably the Planck mass--- and include gravity. This is just a hypothesis, but it looks plausible. In this type of theory, the mass of the Higgs boson may happen to be computable in terms of more fundamental parameters. Suppose that this is indeed the case\footnote{The requirement of computability of the Higgs boson mass is philosophical rather than physical. Neither experiment nor theory requires this to be the case.  It may well be that the number of parameters or relevant degrees of freedom increases as one goes from low to high energies.}. Can the mere assumption of computability of the Higgs mass lead to a conclusion about the necessity of new physics right above the Fermi scale, as often argued; see \cite{Cohen:2019wxr}?

The notion of computability in terms of more fundamental parameters is vague and lacks a precise definition. What do we mean by more fundamental parameters? Which parameters are more equal than others?  Are, say, the parameters of grand unified theories more fundamental than those of the SM? If the ultimate theory of nature has more than one arbitrary coupling and mass, we can use a parametrization in which a particular combination of them is the Higgs mass. Though it can be expressed through fundamental parameters, it is an experimental measurement that fixes its value. 

To proceed, we use the word \textit{computability} in the following sense. We assume here that in the ultimate theory, the variety of masses of all the particles (and eventually the Planck scale) are coming from the same source. This definition also has drawbacks. Mathematically, if the theory has many mass scales, we can select one of them and replace the others with dimensionless ratios, pretending that the source of the masses is unique. However, physicswise, we can always determine whether there is one or several mechanisms of mass generation. For instance, in the SM it would be fair to say that the masses of quarks, leptons, and intermediate vector bosons have the same source --- the Higgs VEV--- even though they are scattered over 5 orders of magnitude. If this theory is augmented by heavy neutral leptons, the source of their Majorana masses has nothing to do with the Higgs VEV. Thus, neither the SM plus gravity nor its modification in the neutrino sector can be considered theories in which the Higgs mass is calculable, as the Planck mass has nothing to do with the Higgs VEV. In the first and second cases, we have two and three independent mass scales, respectively (or one and two if gravity is excluded from consideration). \footnote{We thank the anonymous referee for the following remark concerning the string theory perspective: ``Even more extreme in this direction is string theory which has no free parameters, and all the would-be-parameters are determined by in-principle-observable dynamical solutions of the theory. As long as one makes the plausible extrapolation of SM-like string vacua constructions (say in terms of heterotic construction), then one sees that all of the parameters of the SM come from measurable field quantities. If string theory embeds the SM, then it is more fundamental to the extent that SM is a theory with most of the string degrees of freedom integrated out (whether or not the Wilsonian integrating out procedure is used or covariant field integrating out procedure is used). String theory also gives a contrast with the perspective `Mathematically, if the theory has many mass scales, we can select one of them and replace the others with dimensionless ratios, pretending that the source of the masses is unique,' since parameters of the SM are not observable while all the parameters of SM from string theory embedding come from functions of observables.''}

There are three types of theories where the Higgs mass is calculable that are most actively discussed\footnote{According to an anonymous referee, ``Since the 1980s, it seems there has only ever been
one understanding of naturalness, in the context of the SM being understood as an EFT. The new naturalness arguments concerning calculability were introduced more recently solely to avoid the confusion of those who might think it has something to do with regularization-scheme cutoff dependence in a theory in which some parameter is linked to an observable quantity, such as the Higgs mass in the SM.'' In M. S.'s opinion, the fine print about calculability remained unnoticed by many and was not emphasized in the traditional reviews on this subject. One of the goals of this section is to clarify that point.}, though in the first two, gravity is not accounted for. 

The first theory is based on a hypothesis that the Higgs field is composite and that nature in the Higgs domain repeats itself, using QCD as an inspiration; see \cite{Cacciapaglia:2020kgq} for a review. It is assumed that there is some fundamental UV completion of the SM in which the pseudo-Nambu-Goldstone boson masses (in particular, the mass of the Higgs, which is assumed to be the analogue of the pion) are calculable in terms of the UV scale \footnote{Which is an analogue of $\Lambda_{\rm QCD}\sim 300$ MeV (do not confuse this with the cutoff $\Lambda$).} $\Lambda_{\rm comp}$, where the new gauge interactions confining the more fundamental constituents inside the Higgs boson become strong. The extra parameters that determine the Higgs mass are some sources of explicit global symmetry breaking like quark masses in QCD. In this type of theory, there is a rigid connection between the scale of new physics identified with $\Lambda_{\rm comp}$ and the low-energy scale identified with the mass of the Higgs boson, similar to that in QCD, which is expressed, for instance, by Eq. (\ref{pionex}). Since for QCD the power counting estimates based on naïve cutoff-based estimates like Eq. (\ref{pion}) happened to be valid, they are expected to be true for the composite Higgs boson as well, leading us to the conclusion that the scale of new physics is coming from Eq. (\ref{masscorr}).  In the opinion of M. S., whether these theories are more predictable than the SM is an open question, as they may have many more parameters than the SM in order to be consistent with the data. Even the theory used for inspiration, QCD, is qualitatively no better than the standard model from the point of view of predictability. Indeed, in QCD the meson parameters can be expressed through $\Lambda_{QCD}$ and six quark masses. Since the number of all mesons is greater than the number of parameters, the theory is predictive. But this is simply the statement that in renormalizable theories characterized by $N$ ($N=7$ for QCD) parameters, $N$ measurements allow an infinite number of observables to be predicted. In the standard model, the number of parameters is 18 (this number is larger than seven), but otherwise the situation is the same. 

The second theory is supersymmetry; for a recent review, see \cite{Tata:2020afe}.   Because tuning defined in this part of the review is no longer dependent on new physics cutting off loop effects, theories like the MSSM are not better than the SM from the point of view of fine-tuning. Moreover, the MSSM contains many more parameters than the SM. The central tenet of naturalness  for SUSY is that supersymmetry is spontaneously broken by a strong dynamics that is calculable and through dimensional transmutation leads to a hierarchy of scales. As in the previous case, the Higgs mass is generally related to the cutoff (scale of SUSY breaking in this case) as $m_H^2 \propto \Lambda^2$ with the coefficient of the order of some power of coupling constants. These two approaches do not contain gravity, leaving the hierarchy problem formulated in the Introduction  (why the Fermi scale is so much smaller than the Planck scale) not addressed.

The third theory involves the large or infinite extra dimensions, moving the cutoff of the theory associated with gravity toward the Fermi scale; for reviews, see \cite{Antoniadis:2005aq,Maartens:2010ar}. Here again, the estimate in Eq. (\ref{masscorr}) remains generically valid.

No field theories following these three directions, which have fewer free parameters than the standard model, have at least two well-separated mass scales and agree with all the data, have yet been invented. There is no experimental evidence in favor of the generic predictions of these theories. The observations show that the scale of new physics is much higher than Eq. (\ref{masscorr}), thus challenging these classes of models. They have to be fine-tuned. There are several ways out. One approach is to make the models even more complicated, attempting to save the hypothesis that the Higgs is a pseudo-Nambu-Goldstone boson of a strongly coupled theory similar to QCD or that the world is supersymmetric or that we live on a brane embedded in large or infinite higher-dimensional space.  Another possibility is to accept these facts as experimental evidence that nature did not choose to proceed in those directions.

We now return to the question of whether the calculability of the Higgs mass and the requirement of absence of physically sound fine-tunings imply new physics right above the Fermi scale. This indeed happens in the three aforementioned types of theories, but no theorem has proven that this is necessarily the case for any theory embracing the SM and gravity. In Sec. \ref{conf} we discuss a few ideas toward no-scale and one-scale theories (meaning the computability of the Higgs mass) containing both the SM and gravity. They are based on scale and conformal symmetries. In some of these theories, the new physics between the Fermi and Planck scales not only is not required but also is disfavored.  \section{Conformal Symmetry and the Higgs Mass}
\label{conf}

 As discussed in Sec.~\ref{critics}, the hierarchy problem makes sense only in theories where the Higgs mass is computable. A class of theories where this is the case is governed by the classical and quantum scale invariance. In the following we first consider renormalizable field theories and classical scale invariance, turn to exact quantum scale invariance and its spontaneous breakdown, and finally add gravity. \subsection{Anomalous scale and conformal invariance}
\label{class}

We now take the classical Lagrangian of the stand-alone standard model and set the mass of the Higgs boson in it at zero. It is well known that in this case the SM becomes conformally invariant. The space-time symmetry of the SM is enhanced. In addition to ten Poincaré generators, the 15 parameters of conformal invariance \cite{Bateman:1909,Cunningham:1910} contain four special conformal transformations, as well as dilatations.  Dilatations change the length of the rulers, while special conformal transformations can bend the lines but do not alter the angles between them. Even the smaller symmetry, namely, scale invariance, forbids the Higgs mass term. Under the scale transformations, the SM fields $F$ change as
\be
F(x) \to \sigma^n F(\sigma x)\,,
\label{scale}
\ee
where $n = 1$ for scalars and vectors and $n = 3/2$ for fermions, giving the canonical mass dimensions of the fields. 

To discuss quantum effects, in this subsection we constrain ourselves to renormalizable QFTs such as the SM. Then, at the quantum level, this symmetry is anomalous. The divergence of the dilatational current $J_\mu=T_{\mu\nu}x^\nu$ is proportional to the trace of the energy-momentum tensor \cite{Coleman:1970je}. 

To simplify the discussion, we use the (again stand-alone) scalar theory given by the Lagrangian in Eq. (\ref{phi4}). The scale or conformal anomaly equation (for $m^2=0$) reads 
\be
\partial_\mu J^\mu =\frac{\beta_\lambda}{4}\phi^4\,,
\label{an}
\ee
where $\beta(\lambda)$ is the $\beta$ function for $\lambda$,
\be
\mu \frac{\partial}{\partial \mu} \lambda = \beta_\lambda=\frac{9\lambda^2}{8\pi^2}\,.
\label{beta}
\ee
For definiteness  we use the $\overline{\rm MS}$ scheme and dimensional regularization, $\mu$ is the 't Hooft parameter appearing in the matching of coupling constants in $D=4$ and $D=4-2\epsilon$.  If $m^2 \neq 0$, the right-hand side (rhs) of Eq. (\ref{an})  is modified by adding a term $\propto m^2\phi^2$.  The point $m^2=0$ is a fixed point of the renormalization group (RG) evolution of the mass parameter,
\be
\mu \frac{\partial}{\partial \mu} m^2 = \gamma_m\, m^2\,.
\label{anm}
\ee
where $\gamma_m$ is the anomalous mass dimension, which depends only on $\lambda$. 

It is important to stress here that the strong breaking of the scale invariance in the cutoff regularization is unphysical (i.e., there are no terms $\propto \mu^2$) on the rhs of Eq. (\ref{anm}). See the discussion in Secs. \ref{oldnat} and \ref{finit}, as well as Refs.~\cite{Wetterich:1983bi,Bardeen:1995kv}, where the relevance of the scale symmetry to the hierarchy problem was first pointed out, and also more recent works \cite{Shaposhnikov:2007nj,Meissner:2007xv}.

If $m^2=0$, the scale invariance is broken only by the anomaly: the quantum effects associated with the RG running of the coupling constant $\lambda$. This is a theory with only one energy scale (as usual, the RG running of $\lambda$ allows for dimensional transmutation, trading off the value of $\lambda$ at some pilot scale $\mu_0$ to a dimensionful parameter $M_{UV}$ in a manner similar to $\Lambda_{QCD}$). The physical mass of the scalar particle is not necessarily equal to zero but is computable in terms of $M_{UV}$. A close analogue of this type of symmetry breaking is well known in axion physics, where the Peccei-Quinn classical symmetry \cite{Peccei:1977hh} is broken only by the anomaly in the chiral current, allowing the computation of the axion mass. 

The idea that the fundamental theory is classically scale invariant and that this invariance is broken owing only to conformal anomaly has attracted much attention and goes back to a seminal paper by Coleman and Weinberg (CW) \cite{Coleman:1973jx}.  In these theories breaking of gauge symmetry occurs because of radiative corrections and is associated with scale anomaly. Consequently, the scalar mass can be computed (to be more precise, related to the vector boson mass). This indicates that the computability of the Higgs mass does not imply the presence of any new physics at the scale determined from Eq. (\ref{masscorr}). These ideas were applied to the SM in \cite{Linde:1975sw,Weinberg:1976pe,Linde:1977mm}, with the result that the Higgs mass is $m_H \simeq 7$ GeV. The computations were made under the assumption that the top quark is light enough, $m_t \lesssim 80$ GeV.  If we take the physical values of Higgs self-coupling $\lambda$ and top quark Yukawa coupling $y_t$, the effective potential of the scale-invariant  SM has a minimum around the QCD scale $\Lambda_{\rm QCD}\sim 100$ MeV associated with confinement and quark condensates \cite{Witten:1980ez}, a value that is too far from the one realized in nature. If the value of the top quark Yukawa coupling is smaller than a given critical value,  $y_t<y_{\rm crit}$,  this minimum is unique. For $y_t>y_{\rm crit}$ yet another minimum is generated by the CW mechanism \cite{Froggatt:1995rt}, with the large VEV $v \gtrsim M_P$, now many orders of magnitude larger than the electroweak (EW) scale. Owing to experimental uncertainties, it is not yet known whether $y_t$ is larger or smaller than $y_{\rm crit}$ [for an overview, see \cite{Bezrukov:2014ina}], but in any event the predictions of the scale-invariant SM are in sharp contrast to experiments.

Despite this failure, no-scale conformally invariant theories are attractive and have motivated many researchers to search for different extensions of the SM in which the mechanism may work and be phenomenologically acceptable. We now mention a few. The extended scalar sector was discussed on general grounds in \cite{Gildener:1976ih}, while more recent works deal with the SM extended to right-handed neutrinos and a real scalar field \cite{Meissner:2006zh}, to an Abelian $B-L$ gauge field \cite{Iso:2009ss,Boyle:2011fq,Helmboldt:2016mpi}, and to non-Abelian gauge groups \cite{Karam:2015jta,Karam:2016rsz}. 

To be logically consistent, the requirement of the classical scale invariance forbids all explicit mass terms that break this symmetry. When incorporating the grand unified theories into this framework, both the GUT scale and the EW scale should be generated by the CW mechanism. The first work in this direction is \cite{Ellis:1979ub}, while the most recent one is \cite{Held:2022hnw}. A cosmological argument against the CW scenario was discussed in \cite{Sher:1980fu}, where it was argued that the sequence of supercooled CW phase transitions would lead to entropy production that will dilute the baryon asymmetry produced in the early Universe.

There are several drawbacks to the application of the CW to the hierarchy problem. Though the requirement of the classical scale invariance indeed leads to computability of the Higgs mass, it is not clear why to use this requirement. If it is taken away, the theories with the explicit breaking of scale invariance by the scalar mass are not worse than those with $m=0$. They are renormalizable, unitary, and perturbative. They have one fewer counterterm to add (that of the mass), but that is all\footnote{The anomalous Peccei-Quinn symmetry and axion share the same drawbacks.}. There is a logical possibility that for some reason the theory is self-consistent nonperturbatively only if $m=0$. We do not have any rationale for this assertion within QFT, but in Sec. \ref{safety} we discuss a possible dynamical origin of this requirement due to gravity. In addition, in theories based on the CW mechanism in QFT, there is no connection between the Fermi and Planck scales and the question formulated in the Introduction remains unanswered. \subsection{Scale invariance and gravity}
\label{SIG}

 The considerations of the conformally invariant theories in Sec.~\ref{class} were carried out without gravity. We now take the classical SM and add gravity to it as in Eq. (\ref{grav}). At first glance it looks as though gravity breaks scale symmetry badly, as it introduces a large dimensionful parameter: the Planck mass. Note, however, that the Planck mass defines an interaction strength (which is inversely proportional to $M_P^2$) rather than the mass of an elementary particle. In other words,  sending $M_P \to \infty$ restores scale invariance rather than breaking it more and more strongly. 

What happens with scale invariance in the quantum theory of gravity? It is difficult to say since it is not renormalizable. However, a possible answer can be derived in formal perturbation theory following \cite{Bezrukov:2010jz}. Compute the effective action order by order with the use of DimReg, which respects the scale symmetry at the level of counterterms. Add the necessary counterterms to remove the divergences. The resulting action contains an infinite number of higher-dimensional operators suppressed by the Planck mass with unknown coefficients (finite parts of counterterms that cannot be fixed by the requirement of an absence of divergences).  In this way one derives an infinite number of gravitational theories, coinciding in the IR domain but different in the UV domain.  An essential point in this construction is that the graviton is massless in any order of perturbation theory and that in DimReg all the integrals of the type $\int d^D k (k^2)^M$ are equal to zero. The use of the $\overline{\rm MS}$ scheme to handle the infinities provides a specific recipe here for the UV completions of the theory.

What is important is that for any of these actions, the RG equation for the Higgs mass parameter has the form
\be
\mu \frac{\partial}{\partial \mu} m^2 = \gamma_m m^2+ {\cal O}(m^4/M_P^2)+...\,,
\label{anmgrav}
\ee
where ellipsis represents the terms of higher power in the Newton constant of gravity. If the power series in Eq. (\ref{anmgrav})  converges at small $m$, the point $m^2=0$ represents a fixed point of RG evolution, as in the theory without gravity. No counterterm is needed to remove the divergency in the Higgs mass parameter at this point, meaning that the physical Higgs mass becomes predictable. All the remarks at the end of Sec. \ref{class}  concerning computability of the Higgs mass remain in force. We see in Sec. \ref{safety}  why the choice $m=0$ may appear to be unique. In addition, the choice may also be singled out in Weyl-invariant gravitational theories \cite{Karananas:2024xja}, linking the hierarchy and strong-$CP$ puzzles.

In the class of theories constructed in this way, the scale symmetry is anomalous, with the gravity contribution to the right-hand side of Eq.  (\ref{an}) containing the well-known terms constituting $a$ and $c$ anomalies, which are expressed through dimension 4 operators constructed from curvature square terms and derivatives of $R$; see \cite{Duff:1993wm} for a review. In addition, there are contributions from the graviton exchanges that lead to the higher-dimensional operators being suppressed by the Planck scale. The explicit form of all these terms is not essential to the discussion.

We again stress that the construction is purely perturbative; whether it is valid beyond is an open question. We assume from now on that this is the case.

As in Sec.~\ref{class}, the choice $m=0$ does not mean that the physical Higgs mass is 0. The mass is to be determined nonperturbatively. In addition to the field-theoretic CW mechanism that is discussed in Sec. \ref{class}, one should expect to have computable nonperturbative contributions from gravity that are proportional to the Planck mass. Since the CW mechanism alone for the SM gives predictions for the Higgs mass that are far from the experimental value, gravity should provide the most important contribution. 

Nonperturbative phenomena can manifest themselves in various ways. For example, they can be associated with the strong-coupling scale around which the content of the theory is reorganized, and the physical degrees of freedom are rearranged. Nonperturbative objects such as black holes (BHs) must contribute to the mass of the Higgs boson in some way  \cite{Gia,Dvali:2014ila}.  Another possibility is the possible existence of Euclidean classical configurations --- the instantons --- that contribute to correlation functions of the theory and may eventually result in the Higgs mass generation \cite{Shaposhnikov:2018xkv,Shaposhnikov:2018jag,Shkerin:2019mmu,Shaposhnikov:2020geh}.

To find the nonperturbative contribution to the Higgs boson mass, one should be able to compute the two-point function of the Higgs field in the IR domain accounting for the virtual black holes and the relevant semiclassical configurations. This is a formidable task, as the complete theory of gravity lacks a formulation. Nevertheless, some observations can be carried out. 

\begin{figure}[h]
\centerline{\includegraphics[width=0.3\textwidth, angle = 0]{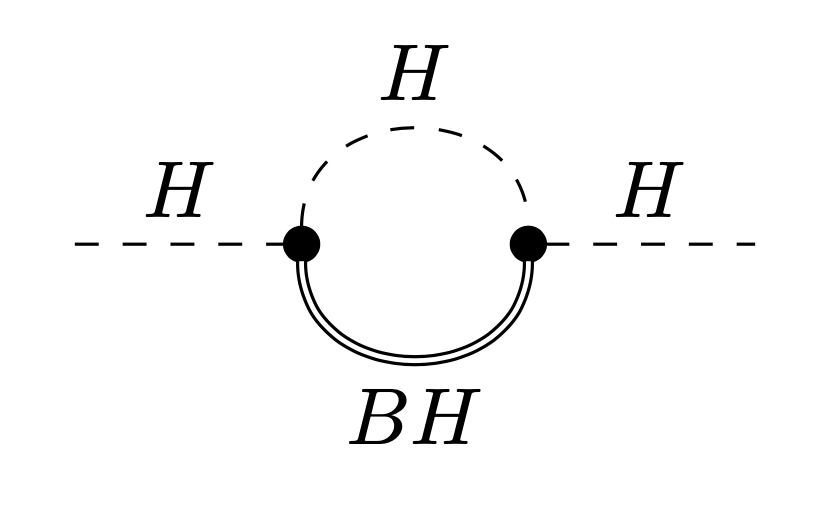}}
\caption{One-loop self-energy diagram with a virtual black hole contributing to the Higgs mass.} 
 \label{BHcont}
\end{figure}

We start with black holes. BHs have the Bekenstein-Hawking entropy \cite{Bekenstein:1973ur,Hawking:1975vcx}
\be
S=\frac{4\pi M^2}{M_P^2}\,,
\label{entropy}
\ee 
The vertex of the interaction of a black hole with two Higgs bosons should be suppressed by the entropy factor $\exp(-S)$ \cite{Dvali:2014ila}; see the discussion in Sec. \ref{UVsens}. The contribution of the large  BHs is suppressed exponentially, leading to an estimate of the Higgs mass (see Fig. \ref{BHcont})
\be
m_H^2 = A \,M_P^2 \,e^{-S_{\rm min}}\,,
\label{BH}
\ee
where $A$ is an unknown prefactor and  $S_{\rm min}$ is the minimal possible entropy that is to be determined via a precise computation (we accounted for the number of channels $\propto e^{S_{\rm min}}$). How this estimate depends on the formulation of gravity (metric, Einstein-Cartan, etc.) is unknown. If $A\sim 1$ and $S_{\rm min}$ happens to be of the order of 1, the BH-induced Higgs mass is of the order of the Planck scale, in contradiction to observations. A way to solve the problem is to say that the starting point about the scale invariance was wrong, meaning that within the SM plus gravity, the Higgs mass is not computable and that we have no hint on how to address the hierarchy problem. 

The correct mass hierarchy is obtained for the entropy $S_{\rm min} \simeq 78$ (for $A\sim 1$), which corresponds to the black hole mass $M\simeq 2.5 M_P$. If the spectrum of BH contributing to the Higgs mass is indeed suppressed strongly below $2.5 M_P$ (in principle, this number should be computable), then the hierarchy problem would be solved.

There is yet another application of the scale invariance that is now applied to the SM augmented by three right-handed neutrinos. The mass term of HNLs is forbidden by conformal invariance (CI), meaning that the source of their mass must be nonperturbative. BHs are known to break global symmetries, in particular, the lepton number. In other words, the virtual black holes may generate not only the Higgs boson mass but also the Majorana masses of HNLs, with all of our previous comments applicable to them. A solution of the hierarchy problem using BHs and CI then automatically means that the HNL masses are in the Fermi scale domain and that they can be searched for experimentally.

The analysis of a special class of gravitational-Higgs instantons \cite{Shaposhnikov:2018xkv,Shaposhnikov:2018jag,Shkerin:2019mmu,Shaposhnikov:2020geh} reveals a picture that is qualitatively similar to the previous one.  The contribution of these configurations to the Euclidean path integral leads to an estimate similar to Eq. (\ref{BH}), with the replacement $S\to 2 S_E$, where $S_E$ is the instanton action. The value of $S_E$ depends on the parameters of the theory (such as the value of the nonminimal coupling of the Higgs field to the Ricci scalar), the  formulation of gravity (metric, Palatini, etc.), and the structure of higher-dimensional operators. It can vary in a large interval that includes the phenomenologically interesting case $S_E\simeq 39$, leading to a possible solution of the hierarchy problem. It would be interesting to see if any nonperturbative effects unrelated to BHs may also lead to Majorana mass generation and if so, what the connection between the HNL and Higgs masses would be.

Lacking a UV-complete theory encompassing the SM and general relativity (GR) leaves these considerations at the level of hypotheses. These considerations emphasize, though, the importance of gravity in particle physics, which, in our opinion, is still not widely appreciated. \subsection{Is asymptotic safety viable as UV completion of the SM and gravity?}
\label{safety}

Though gravity is nonrenormalizable via perturbative methods, it may be UV complete nonperturbatively. We set aside string theory that involves extra dimensions and consequently many new particle excitations and concentrate on theories that do not contain extra degrees of freedom.

The first idea --- asymptotic safety ---  is attributed to Weinberg \cite{Weinberg:1980gg}, who argued that Einstein's theory may exhibit a nontrivial ultraviolet fixed point of the renormalization group flow without any new degrees of freedom. Such a fixed point was indeed found in \cite{Reuter:1996cp} in certain approximations. Many works [see the reviews \cite{Niedermaier:2006wt,Bonanno:2020bil,Dupuis:2020fhh}; for critics of the asymptotic safety program, see \cite{Donoghue:2019clr}] produced further evidence in favor of this conjecture. Reference~\cite{Shaposhnikov:2009pv} proposed extending the asymptotic safety idea to the combination of the SM and gravity. If the number of parameters characterizing the non-trivial UV fixed point is smaller than that of the standard model, some of the SM parameters can be predicted. In this section we discuss two of them: the scalar self-coupling and the Higgs mass term.

An instrument to study asymptotic safety is the functional renormalization group equation (FRGE) \cite{Wilson:1973jj,Polchinski:1983gv,Wetterich:1992yh}, with the most convenient form designed in \cite{Wetterich:1992yh}. It deals with the \textit{effective average action} $\Gamma_k$, which includes all quantum fluctuations with momenta larger than some running infrared cutoff scale $k$. For infinitely large $k$, $\Gamma_k$ coincides with the classical or microscopic action, while for $k=0$ it is the standard effective action, as it is a generating functional for strongly connected Green's functions.

The investigations of the FRGE revealed that the effective Planck mass acquires scale dependence 
\be
M_P^2(k)=M_P^2+2\xi_0 k^2\,,
\label{MPk}
\ee
where $\xi_0\simeq 0.024$  is a number found in numerical solutions of the FRGE \cite{Reuter:1996cp,Percacci:2003jz}. The growth of $M_P^2(k)$ with $k^2$ ensures the regular behavior of the high-energy scattering amplitudes, making the gravity asymptotically safe. 

To see whether the SM with gravity added can be asymptotically safe, one should study the evolution of the SM couplings and the Higgs mass parameter above the Planck scale accounting for the gravity contribution to the running. To study the self-consistency of the theory, the $\overline{\rm MS}$ definition of the couplings in this domain does not make much sense, as perturbative gravity does not contribute to the $\beta$ functions of the standard model couplings \cite{Ebert:2007gf}. One should use the gauge-invariant high-energy physical scattering amplitudes at momentum transfer $k$. 

When the couplings of the SM and the Higgs mass parameter $m^2$ are denoted by $x_i$ (with $i\equiv m$), the RG evolution can be derived from
\be
k\frac{\partial x_i}{\partial k}= \beta_i^{\rm SM}+\beta_i^{\rm grav}\,,
\label{rgev}
\ee
where $\beta_i^{\rm SM}$ are the SM $\beta$ functions. The gravitational contribution is typically
\be
  \label{betagrav}
  \beta_i^{\text{grav}} = \frac{a_i}{8\pi} \frac{k^2}{M_P^2(k)} x_i\,,
\ee
following dimensional analysis, where $a_i$ are some constants to be derived from the FRGE. For the high-energy regime, the gravity contribution dominates, leading to the behavior of the SM parameters 
\be
x_i(k) \propto k^{A_i}
\label{behx}
\ee
where $A_i$ are the gravitational anomalous dimensions, 
\be
A_i=   \frac{a_i}{16\pi\xi_0}\,.
\label{andim}
\ee
If $A_i<0$ for all dimensionless couplings of the SM and $A_m<2$ (leading to $m^2(k)/M_P^2(k) \to 0$ for $k\to\infty$), the SM is asymptotically free due to gravity and is a consistent theory in the UV domain. In this case neither the Higgs mass nor the Fermi scale are predictable. There is only an upper bound on the Higgs self-coupling $\lambda$ corresponding to an upper bound on the Higgs boson mass of $\simeq 175$ GeV (this number uses the physical values of quark masses, the Fermi constant, and gauge couplings) resulting from the requirement that the Landau pole in $\lambda$ lies above the Planck scale \cite{Maiani:1977cg,Cabibbo:1979ay,Lindner:1985uk}. 

The value of the low-energy Higgs self-coupling becomes predictable if $A_\lambda >0$, which appears to be the case according to \cite{Percacci:2003jz,Narain:2009fy}. Below $M_P$ the gravitational corrections to the running of $\lambda$ are not essential. If the SM running brings $\lambda$ to a positive (negative) value at $k \simeq M_P$, the gravity will take over after this point and send $\lambda$ to positive (negative) infinity when $k\to \infty$. There is a particular IR value of the scalar coupling for which the evolution of $\lambda$ is between these two extremes and is safe.  It corresponds to the situation when both $\lambda$ and its SM $\beta$ function are sufficiently close to zero at the Planck scale. This requirement brings $\lambda$ to a boundary between the stable and metastable SM vacuum if computed without gravity \cite{Shaposhnikov:2009pv}, making the prediction numerically the same as that coming from the multiple point principle of Ref.~\cite{Froggatt:1995rt}.

\begin{figure}[tb]
\centerline{\includegraphics[width=0.4\textwidth, angle = 0]{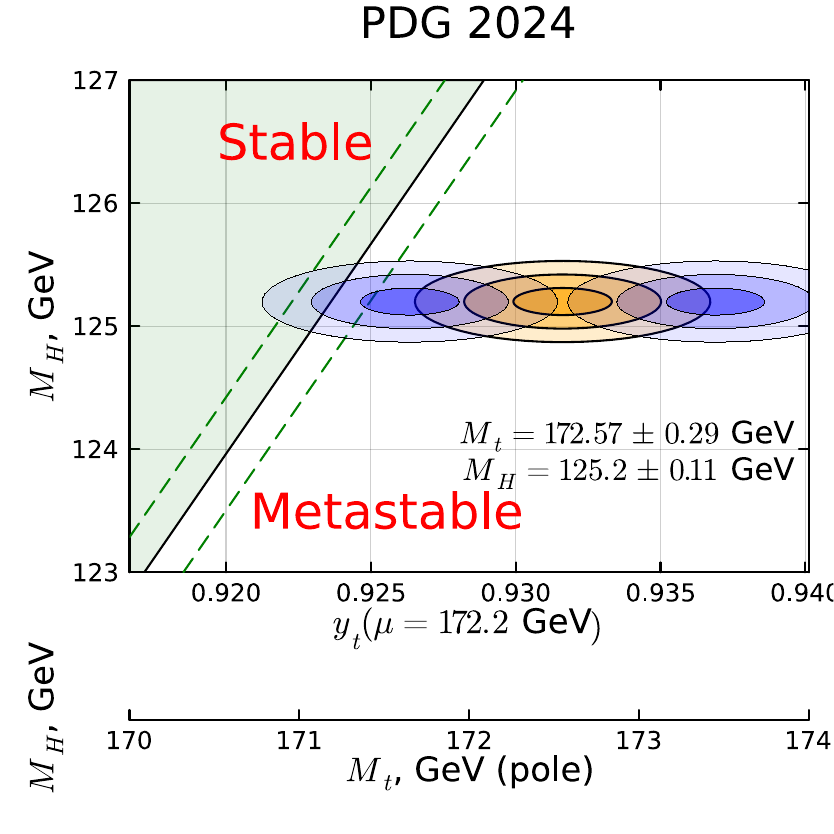}}
\caption{The Higgs boson mass prediction from asymptotic safety lies at the borderline between stable and metastable Higgs vacua. Horizontal axes: top quark Yukawa coupling in the $\overline{\rm MS}$ scheme taken at $\mu=172.2$ GeV and corresponding top quark pole mass. The ellipses correspond to 1, 2, and 3 $\sigma$ standard deviations in the measurements of the Higgs mass and the top Monte-Carlo  (MC) mass.  The relation between the MC and pole top masses contains extra uncertainties. They correspond to moving the central region by $\sim 0.9$ GeV right and left, as discussed in the text. The dashed lines correspond to the strong-coupling constant $\alpha_s$ variation in the admitted experimental interval. The most precise computation of the stability line from Ref.~\cite{Bednyakov:2015sca} was used. Courtesy of Fedor Bezrukov.} 
 \label{stability}
\end{figure}

These considerations led to a successful prediction of the Higgs mass (using the known Fermi scale) before its discovery at the LHC \cite{Shaposhnikov:2009pv}; see Fig. \ref{stability} for the current theoretical and experimental values using 2024 Particle Data Group numbers  \cite{ParticleDataGroup:2024cfk}. This prediction is spoiled if there are particles with masses not far from the Fermi scale interacting sufficiently strongly with the Higgs field, as that changes the running of the Higgs self-coupling over a large energy interval. 

In  Fig. \ref{stability} the main horizontal axis corresponds to the top Yukawa coupling taken in the $\overline{\rm MS}$ scheme at the normalization point $\mu=172.2$ GeV. We chose the top quark Yukawa coupling for several reasons. First, the top Yukawa coupling is entering the SM renormalization group equations, now known up to the three-loop order \cite{Bednyakov:2013eba}. Second, the relation between the Yukawa coupling and the pole  top quark mass is subject to QCD uncertainties, both perturbative and nonperturbative, leading to $\delta m_t \simeq 300$ MeV and $\delta m_t \simeq 110$ MeV, respectively \cite{Beneke:2016cbu}. Finally, the relation between the pole top quark mass and the mass extracted in direct measurements arises due to nonperturbative effects currently modeled in shower Monte Carlo programs. It is expected to be of the order of 0.5 GeV; see the top quark listings and the review of the top quark in \cite{ParticleDataGroup:2024cfk}. In other words, in addition to experimental errors $\simeq 300$ MeV for the Monte Carlo top quark mass reported in LHC experiments, one should add a systematic theoretical error $0.1+0.3+0.5 \simeq 0.9$ GeV (conservatively assuming that all errors add up)  when extracting the top quark Yukawa coupling from measurements. This corresponds to the error in the top quark Yukawa coupling $\delta y_t/y_t \simeq 5\times10^{-3}$. The evidence for the vacuum metastability is slim,  accounting for the systematic errors in the Yukawa coupling--Monte Carlo top quark mass connection.

One more parameter of the SM --- the Fermi scale --- can be predicted if the anomalous dimension for the Higgs mass parameter $m$ is large enough ($A_m>2$), corresponding to self-organized criticality \cite{Wetterich:1981ir,Bornholdt:1992up}.  If this is indeed the case, the running of $m$ would bring it above the effective Planck mass, making an elementary particle with a mass larger than the corresponding black hole, which cannot be the case \cite{Gia}.  Or, equivalently, the gravitational interactions become infinitely strong. This would force us to set $m=0$ and therefore get a theory with classical scale invariance, as  discussed in Sec. \ref{SIG}. The same may happen with the HNL mass term. This would be a predictive scenario, but it is unknown whether $A_m$ could be so large [for scalar theory coupled to gravity,  $A_m=1.83$ \cite{Percacci:2003jz,Narain:2009fy}; what happens in the full SM is still uncertain].

The second idea is attributed to Dvali and Gomez~\cite{Dvali:2010bf}, who argued that Einstein's gravity may be self-complete (meaning that no extra degrees are needed) owing to the existence of black holes. This is discussed in more detail in Sec. \ref{GD}. If true, the ultimate theory of nature may simply be the SM (or its extension in the neutrino sector) plus gravity. Combined with anomalous scale invariance, it may lead to the solution of the hierarchy problem and fix the masses of HNLs. It remains to be seen whether the UV completion of gravity and the standard model via black holes may be combined with the asymptotic safety scenario, as at the moment these ideas look to be independent of each other.  \subsection{Quantum scale invariance}
\label{quant}

 If gravity is taken away, the discussion of the hierarchy problem thus far has been constrained to renormalizable field theories. There is yet another class of self-consistent quantum theories that are valid at all energy scales. These are conformal field theories (CFTs), enjoying invariance under conformal transformations [see \cite{Mack:1969rr} for an early paper and \cite{Rychkov:2016iqz} for a more recent review]. The Lagrangian formulation of these theories may even not exist; they can be defined by what is known as CFT data. The CFT data include the set of primary operators,  their operator dimensions, and operator product expansion coefficients. CFTs are usually used for analyses of the critical points of the phase transitions in condensed matter physics and UV and IR asymptotics of QFT, but they may have a much wider area of applications in particle physics. In particular, they may appear to be relevant to the hierarchy problem, as they could provide a much different UV completion from ordinary QFTs.

The CI forbids the presence of any inherent dimensionful parameters in the theory. For that reason CFTs have neither fundamental scales nor a well-defined notion of particle states if their ground states are conformally invariant. However, the CI can be broken spontaneously.  This breakdown introduces an energy scale determined by the vacuum expectation value of a scalar dimensionful operator. The notion of a particle is now well defined. In addition to massive excitations, the theory contains a massless dilaton, the Goldstone mode of the broken CI. At energies below the scale of symmetry breaking $\Lambda_{\rm CFT}$, the CFT looks like the ordinary (nonrenormalizable) effective QFT with the cutoff scale $\Lambda_{\rm CFT}$,  while above the scale it should presumably asymptote to the CFT with the symmetric ground state. A noteworthy fact about spontaneously broken CI is that the energy of the ground state is equal to zero; see \cite{Amit:1984ri,Einhorn:1985wp,Rabinovici:1987tf,Shaposhnikov:2008xi} and our later discussion. This may be important for the explanation of the smallness of the cosmological constant.

The most notable and well-studied example of a CFT with spontaneous symmetry breaking that is well defined for all energies is an $\mathcal{N}=4$ SUSY Yang-Mills theory.  However, this theory is far from phenomenologically relevant. There is a simple way to construct effective field theories enjoying exact but spontaneously broken CI that have in their low-energy limit only the SM and an extra particle, a dilaton. This way was found in \cite{Shaposhnikov:2008xi}, following the ideas of \cite{Englert:1976ep,Wetterich:1987fm}; for further developments see \cite{Gretsch:2013ooa,Ghilencea:2015mza,Mooij:2018hew}, and for a review see \cite{Wetterich:2019qzx} and references therein. 

To explain the main idea, we return to our simplest scalar theory [Eq. (\ref{phi4})] and add to it an extra field $\chi$, the dilaton. At the classical level, the action respecting the conformal symmetry is
\be
{\cal L}=\frac{1}{2}\left[(\partial_\mu\chi)^2 +(\partial_\mu h)^2 \right]-\lambda\left(h^2-\zeta^2\chi^2\right)^2-\beta \chi^4\,,
 \label{Lchi}
\ee
where we assume that $\lambda>0$.  If the dilaton self-coupling $\beta <0$, the theory does not have a stable ground state. If $\beta>0$, the vacuum is unique and corresponds to $h=\chi=0$. At the classical level, one concludes that the theory contains two scalar massless excitations for the ground state respecting CI. If $\beta=0$, the potential contains flat directions $h = \pm \zeta \chi$ and the vacuum is degenerate. If $\chi =\chi_0 \neq 0$, the CI is spontaneously broken. Then the theory contains a massive Higgs boson, $m_H^2(\chi_0) = 2\lambda \zeta^2(1+\zeta^2)\chi_0^2$ and a massless dilaton. The only choice for $\beta$, of interest for phenomenology, is $\beta=0$; otherwise, the vacuum does not exist or the theory does not contain any massive particles. 

In the renormalizable theories discussed in Sec.~\ref{class}, the scale and conformal invariance was not exact and was broken by radiative corrections. The main reason for this breaking was the presence of a dimensionful parameter needed to define the theory. This parameter can be a cutoff used to cut the momenta in Feynman diagrams, 't Hooft parameter $\mu$ in dimensional regularization, or the choice of momenta at which the boundary conditions are imposed in a finite formulation of QFT. We now discuss how to avoid this explicit breaking of scale invariance in dimensional regularization.

A way to regularize the quantum theory is to replace the dimensionality of space-time with a fractional value $4\to D=4-2\epsilon$ and change the couplings 
\be
\lambda \to \mu^{2\epsilon}\lambda,~~\beta \to \mu^{2\epsilon}\beta\,, 
\label{muhooft}
\ee
where $\mu$ is the parameter with the dimension of mass. Since this procedure breaks CI, in the resulting QFT, the CI is broken by the anomaly. However, the theory is proven to be renormalizable \cite{tHooft:1972tcz}.

This continuation of the theory to $D$ dimensions is not unique. For instance, instead of $\mu^{2\epsilon}$, one can use the dynamical dilaton field  \cite{Englert:1976ep,Shaposhnikov:2008xi},
\be
\mu^{2\epsilon} \to \chi^{\frac{2\epsilon}{1-\epsilon}}\,,
\label{si}
\ee   
where the power of $\chi$ matches the correct mass dimension. This construction is perturbative and can be used only if CI is spontaneously broken; i.e., in the ground state we have $\langle \chi \rangle=\chi_0\neq 0$.  Otherwise, it is impossible to perform an expansion of Eq. (\ref{si}) near $\chi=0$. 

We first discuss in more detail the existence of the flat direction in the effective potential, which is needed for the spontaneous breaking of CI. Consider the exact effective potential $V_{eff}(h,\chi)$ while incorporating all quantum corrections.  Because of exact CI, the potential can be written as 
\be
V_{eff}(h,\chi) = \chi^4 V_{\chi}(x)\,,
\label{form}
\ee
where $x=h/\chi$. For the ground state to exist, we must have $V_{\chi}(x)~\geq~0$  for all $x$. For the minimum of $V_{eff}(h,\chi)$ to lie in the region where $\chi\neq 0$, we must have 
\be
V_\chi(x_0)=0\,,
\label{condci}
\ee
 where $x_0\neq 0$ is a solution of $V_\chi'(x_0)=0$ and the prime denotes the derivative with respect to $x$. If these conditions are satisfied, the theory has an infinite set of ground states corresponding to the breakdown of CI. Note that if $V_{eff}(h,\chi)$ is considered from the point of view of perturbation theory, the requirement [Eq. (\ref{condci})] looks like a term-by-term fine-tuning between different contributions. These fine-tunings, however, are not physical and depend on the procedure used; what matters is a physical quantity expressed by $V_\chi(x_0)$. Only if $V_\chi(x_0)=0$ can the CFT describe particles. One of these excitations, the dilaton, is massless in all orders of perturbation theory. Phenomenologically, this leads to the long-range ``fifth'' force between particles, which, however, disappears if the theory is coupled to gravity in a scale-invariant way; see Sec. \ref{Qscale}.

The resulting field theory, by construction, is scale invariant for any number of space-time dimensions $D$; i.e., the regulator does not break CI. This means that if the $\overline{\rm MS}$ subtraction scheme is used for calculations, the renormalized theory is also scale invariant in any order of perturbation theory\footnote{The use of DimReg and the $\overline{\rm MS}$ subtraction scheme is the simplest and most convenient for computations. However, the use of any other regulator is possible. For instance, in the cutoff regularization, the cutoff is replaced by the dynamical field $\chi$ \cite{Wetterich:1987fm}. On the lattice the spacing is the inverse power of $\chi$ \cite{Shaposhnikov:2008ar}.}. A more subtle question is whether the theory still keeps the invariance under the full conformal group. This was studied in \cite{Gretsch:2013ooa,Shaposhnikov:2022zhj}, and the answer was affirmative. The theory, however, is not renormalizable \cite{Shaposhnikov:2009nk}. To remove divergences, an infinite number of counter-terms should be added. They represent the CI structures, as they are the ratio of local operators constructed from the fields $\phi$ and $\chi$ to $\chi$ in the corresponding positive power. Every counterterm, in addition to a singular $1/\epsilon^N$ contribution, contains an arbitrary finite contribution, which results in an infinite number of conformally invariant theories that can be generated from a unique action [Eq. (\ref{Lchi})]. 

At energies well below $\chi_0$, the higher-order contributions to the effective action can be neglected and the theory is given by the action [Eq. (\ref{Lchi})]. It is simply the ordinary QFT containing massive and massless scalars. At energies $E$ above $\chi_0$, perturbation theory does not work and resummation of all orders of perturbation theory is needed. Given the infinite arbitrariness in the coefficients in front of higher-order conformally invariant operators, it is conceivable to think that there may be either one unique or several choices of these coefficients leading to the high-energy behavior corresponding to an unbroken CFT, though this is not proven. An example of resummations in nonrenormalizable theories leading to sensible UV behavior of two-point spectral functions was given in \cite{Shaposhnikov:2023hrg}. Since the theory is conformally invariant, the dimensionless fundamental couplings are the true constants, whereas effective constants at low energies determining the scattering amplitudes run in a way prescribed by the ordinary renormalization group \cite{Shaposhnikov:2008xi}.

Everything that we have mentioned allows a direct generalization to the SM. Take the SM Lagrangian, put the mass of the Higgs boson to zero, and add to it an extra scalar field in the previously described manner. In the conformally invariant theory constructed in this way, the Higgs mass is computable in terms of UV parameters (the dilaton VEV $\chi_0$ and couplings $\zeta$ and $\lambda$). Moreover, its small (in comparison with $\chi_0$) value is technically natural, if one uses a 't Hooft definition of naturalness. Indeed, setting $\zeta$ and $\beta$ at zero enhances the symmetry of the theory, making it invariant under the shift $\chi \to \chi+{\rm const}$ at the classical level. At the quantum level, this symmetry is broken by evanescent terms coming from the expansion of $\chi^\epsilon$ with respect to $\epsilon$,
\be
\chi^\epsilon = (\chi_0+\delta\chi)^\epsilon\approx \chi_0^\epsilon\left(1+\epsilon \frac{\delta\chi}{\chi_0}+...\right)\,,
\label{evan}
\ee
where $\delta\chi$ corresponds to the dilaton excitation. The generic properties of dimensional regularization \cite{tHooft:1973mfk} ensure that the contribution to the Green's functions coming from these terms contains either the logarithm of $\chi_0$ or inverse powers of $\chi_0$, and never positive powers of $\chi_0$. The logs induce the standard logarithmic running of the couplings, whereas other contributions  vanish in the limit of large $\chi_0$ \cite{Shaposhnikov:2008xi,Ghilencea:2017yqv,Shaposhnikov:2022zhj}.

In summary, the quantum CFTs with the spontaneous breakdown of conformal symmetry can be constructed as effective field theories, respecting CI in any order of perturbation theory. Their low-energy limit $E \lesssim \chi_0$ may contain only the standard model fields plus the massless particle: a dilaton, the Goldstone boson of the broken CI. The Higgs mass in these theories can be expressed in terms of UV parameters. It does not suffer from any naturalness issues, even if $m_H \ll \chi_0$. In these theories no physics beyond the SM appears at the energies following from Eq. (\ref{masscorr}). Whether these theories can have a well-defined UV limit at  $E \gtrsim \chi_0$ remains an open question, but it is plausible to think that at some choice of higher-dimensional, conformally invariant operators, it may exist and coincide with a specific unbroken CFT. 

The hierarchy problem formulated in the Introduction is still not addressed, as the gravity was not yet included. In Sec.~\ref{Qscale} we discuss the addition of gravity. \subsection{Quantum scale invariance and gravity}
\label{Qscale}

 The theory in Eq. (\ref{Lchi}) can be extended to include gravity in a scale-invariant way by adding the terms 
\be
{\cal L}_G = -\left(\xi_\chi \chi^2  + \xi_h h^2 \right)\frac{R}{2}\,,
\label{GG}
\ee 
where $\xi_\chi$ and $\xi_h$  are nonminimal couplings\footnote{This theory is not invariant under local Weyl transformations. Weyl invariance requires specific values for $\xi_\chi$ and $\xi_h$: $\xi_\chi=\xi_h=-\frac{1}{6}$.  In the metric formulation of gravity considered here, the Weyl invariance is broken by the anomaly \cite{Duff:1993wm}; for recent discussions see \cite{Shaposhnikov:2022dou,Shaposhnikov:2022zhj}. In Weyl gravity this invariance can be kept; see \cite{Ghilencea:2023sti}.}. 

This is the Lagrangian of ``induced gravity'' that traces back to Refs.~\cite{Zee:1978wi,Smolin:1979uz}. Together with the scalar part given by Eq. (\ref{Lchi}) (or with the full SM), this is an action with several significant properties. At the perturbative quantum level, the theory enjoys scale invariance, if it is considered in the manner described in Sec. \ref{quant}. In other words, it does not contain any intrinsic mass parameters and is a no-scale theory.  Without gravity the requirement of spontaneously broken scale invariance selects a specific value of the dilaton self-coupling in Eq. (\ref{Lchi}), $\beta=0$. With gravity added any value of $\beta$ leads to the existence of the state with the spontaneous breaking of the scale symmetry and $\chi_0\neq 0$ \cite{Garcia-Bellido:2011kqb,Ferreira:2018itt}, albeit with a nontrivial gravitational background. Namely, $\beta>0$ corresponds to the de Sitter space, $\beta=0$ corresponds to the flat one, and  $\beta<0$ corresponds to that with the negative cosmological constant. In other words, the generation of mass scales is automatic, whereas the problem involving the small value of the cosmological constant is transformed to the following question:  Why is the dilaton self-coupling so small?  The massless particle, the Goldstone boson of the broken scale invariance, has only derivative couplings to matter, meaning that there is no long-range fifth force \cite{Wetterich:1987fk,Wetterich:1987fm,vanderBij:1993hx,Cervantes-Cota:1995ehs,Shaposhnikov:2008xb,Ferreira:2016kxi}, and thus satisfies all laboratory and astrophysical constraints. This would not be the case if gravity were absent.  Finally, the dilaton VEV provides the unique source of all mass scales of the theory, including the mass of the Higgs boson and $\Lambda_{QCD}$ via dimensional transmutation \cite{Shaposhnikov:2008xi}. 

Though the Higgs VEV, the cosmological constant, and the Planck scale are all coming from the dilaton VEV, the expressions for them contain other parameters ($\zeta$ for the Higgs VEV, $\beta$ for the cosmological constant, and $\xi_\chi$ for the Planck scale). All these constants are arbitrary and the observed hierarchy between them, 
\be
\beta\ll \zeta \ll \xi_\chi\ll1
\label{ciier}
\ee
remains unexplained\footnote{The last inequality in Eq. (35) is phenomenological and comes from consideration of cosmological inflation in the Higgs-dilaton model \cite{Garcia-Bellido:2011kqb}.} within the effective field theory framework applied to scale invariance. However, the hierarchy of couplings in Eq. (\ref{ciier}) is suggestive: if $\beta= \zeta = \xi_\chi =0$, the classical theory acquires a shift symmetry $\chi\to\chi+{\rm const}$. As discussed in Sec. \ref{quant}, this symmetry at the quantum level is broken in DimReg only because $D \neq 4$, but this breaking does not generate these parameters at any order of perturbation theory. The nonperturbative contributions differ in this respect.

The following scenario, which was outlined in \cite{Shaposhnikov:2018jag}, does not seem to be excluded. The computation of semiclassical contributions to the path integral around different classical solutions---instantons---would produce the terms of a generic structure $\chi_0^N e^{-S_{E}}$ with positive powers of $\chi_0$, coming from the determinant of small fluctuations around the classical solution; see the classic paper \cite{tHooft:1976snw}.  The classical solutions generating the cosmological constant, the Higgs mass, and the dilaton-gravity nonminimal coupling may appear to be different and thus have distinct actions, explaining the hierarchy of scales. The first steps in this direction, addressing the Fermi scale, were taken in \cite{Shaposhnikov:2018jag}, where it was demonstrated that certain scale-invariant SM plus gravity actions can indeed generate the required hierarchy.  \subsection{Cosmological constant}
\label{cc}

\begin{figure}[tb]
\centerline{\includegraphics[width=0.5\textwidth, angle = 0]{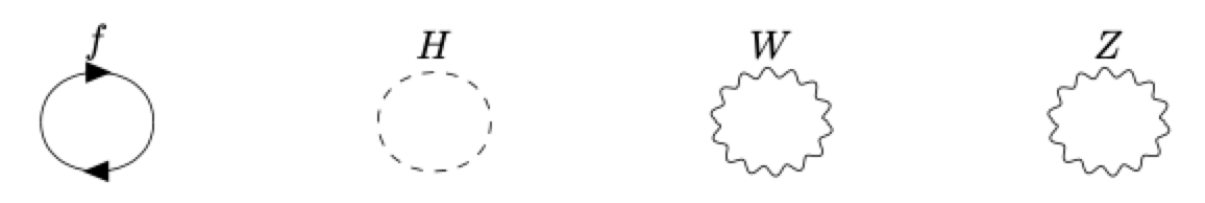}}
\caption{One-loop  diagrams contributing  to the vacuum energy.} 
 \label{vacuum}
\end{figure}

 Yet another puzzle, one that is often presented as enormous fine-tuning, is the small value of the vacuum energy. Here the radiative corrections are proportional to the fourth power of the cutoff scale,  $\delta \epsilon_{\mbox {vac} }\propto \Lambda^4$; see Fig. \ref{vacuum}. If naturalness were right, this would lead to the necessity of new physics at energies larger than $\epsilon_{vac}^{1/4}\simeq 10^{-3}$ eV.  The fact that this is not observed provides yet another experimental argument against it. From the theory side, the situation is the same as that with the Higgs mass. If in the theory at hand the cosmological constant is not computable (such as the SM with gravity and all other types of theories mentioned in Sec. \ref{new}), the cosmological constant is to be determined from the experiment. The fine-tunings appearing in certain renormalization schemes are between unphysical parameters and thus do not hold any meaning.  The theory where the cosmological constant is computable has not yet been formulated. 

A possible step toward understanding of the relation among the hierarchy problem as formulated in the  Introduction, the cosmological constant problem, and the strong-$CP$ problem was taken in a recent work \cite{Karananas:2024xja}. They showed that the embedding of the standard model in the Weyl-invariant (and thus scale-invariant)  Einstein-Cartan gravity, supplemented by a required absence of ghosts, leads to a theory that contains, in addition to graviton and the fields of the SM,  just one extra scalar degree of freedom with the properties of an axionlike particle (ALP). The tree masses of the ALP, the Higgs boson, and the value of the cosmological constant appear to be related to the gauge coupling constants of the local Lorentz group. The requirement of small values of these gauge couplings ensures the simultaneous smallness of the cosmological constant, of the ALP mass (leading to a solution of the strong-$CP$ problem),  of the Higgs boson mass [parameter $\zeta$ in Eq. (\ref{Lchi})], and of Majorana leptons (if added to the standard model to solve the neutrino mass, baryogenesis, and dark matter problems), creating the possibility of their computability in terms of the fundamental parameters of the theory owing to non-perturbative effects. \section{M.~S.'s Conclusions}
\label{msconcl}

 In Secs. \ref{critics} and \ref{conf}, we discussed the hierarchy problem: namely, why the Planck scale is so much larger than the Higgs mass. What makes this discussion relevant for the current situation in high-energy physics is that the mere existence of this hierarchy has led many physicists to conclude that there must be a new physics around the Fermi scale. These expectations are based on a widespread belief that the fundamental scalar particles, such as the Higgs boson, are special: the quantum corrections to their masses are quadratically divergent,  leading to the quadratic sensitivity of the Higgs mass to the scale of new physics. The zero value of their mass does not enhance the symmetry of the system and thus is unnatural. It is the requirement of the absence of fine-tuning between radiative corrections and bare  or high-energy values of the parameters in the EFT sense  --- the stability of the Higgs mass against radiative corrections--- that has led to the expectation of new physics. As we argued, the quadratic divergences do not necessarily lead to fine-tunings between physical parameters  and thus do not require new physics.  Moreover, the infinities in the Feynman diagrams are specific to a particular formalism rather than the physics and may be completely avoided in finite formulations of quantum field theory.  The stand-alone standard model does not exhibit physically significant fine-tuning. The same holds for the SM embedded in a more fundamental theory, such as an extension with superheavy Majorana fermions or a grand unified theory with or without supersymmetry. This conclusion also holds when gravity is added to each of these theories.

We also discussed new naturalness in theories where the mass of the Higgs boson can be computed in terms of more fundamental parameters. This formulation is not precise and is more philosophical than physical \footnote{Those arguing for new naturalness often say that if this is not the case,  reductionism would end at the electroweak scale.}. However, it considerably limits the number of models. In three classes of models based on the ideas of the composite Higgs boson,  dynamically broken supersymmetry,  and large extra dimensions, the new physics is predicted at the tera-electron-volt scale. In the first two classes of models, which are natural from the traditional viewpoint, the hierarchy problem formulated in Sec. \ref{intro} ---namely, why is the weak force $\sim 10^{33}$ times stronger than gravity? --- is not addressed, as the two classes do not include gravity or, in particular, a gravitational nonperturbative contribution to the Higgs mass. The absence of new physics in experiments requires fine-tuning of parameters of these models, making them unnatural.  The previously discussed theories based on anomalous or exact scale invariance do not suffer from fine-tunings, whereas the presence of new states with masses between the Fermi and Planck scales spoils the relevant symmetries and thus provides the argument for the absence of these particles.

The conjecture that there is no new physics between the Planck and Fermi scale and that all the standard model observational problems are solved by the feebly interacting particles with masses below the Fermi scale expressed two decades ago \cite{Shaposhnikov:2007nj} has been strengthened since then. In particular, it was realized that the Higgs boson of the SM can inflate the Universe without the need for any new particles \cite{Bezrukov:2007ep}. The Higgs boson in the stability-Landau pole window\footnote{The lower bound for the Higgs mass - $129$ GeV quoted in \cite{Shaposhnikov:2007nj}  was based on the computations of the vacuum metastability that were available at the time. The most precise computations of it \cite{Bednyakov:2015sca} and recent measurements of the top quark mass \cite{atlas_cms2023}  place the Higgs mass about $1\sigma$ away from this window; see Sec. \ref{safety}.} has indeed been discovered, and no new physics showed up. The specific value of the Higgs boson mass found at LHC was predicted \cite{Shaposhnikov:2009pv} before the discovery of the Higgs boson within the hypothesis about minimalistic UV completion of gravity: the asymptotic safety. As for the hierarchy problem, new possible solutions emerged based on scale symmetry, as discussed in this review.  The following quotation from Meissner and Nicolai~\cite{Meissner:2007xv} is perfectly aligned with the preceding and effectively describes the feelings of M. S. as well: ``[I]t is often said that the worst case for high energy physics would be if LHC discovered only the Higgs particle(s), but nothing else. We think otherwise: if there are no intermediate scales there is nothing to obstruct our view of the Planck scale. The challenge would then be to explain the observed structure of low energy physics directly and in a minimalistic way from a Planck scale theory of quantum gravity and quantum space-time, rather than evade the problem by introducing myriads of new particles and couplings, whose direct verification may well remain out of experimental reach.''

\section{Introduction to G.~D.'s View: Gravity and Naturalness}
\label{GD}

The purpose of this part of the review is to present a view
of the hierarchy problem that is drastically different from the one discussed in the first part. 
This does not necessarily imply that all conclusions 
reached by the two researchers  are uniformly contradictory. However, the approaches are transparently distinct. 

The key new ingredient is that we take into account 
a highly prominent role of gravity both in defining the hierarchy problem and in solving it. 
  This role plays out in two ways that  are determined by the unique properties of the gravitational interaction, which is mediated by a massless spin-2 field. 
  
  The first key feature is the existence 
  of black holes in the spectrum of the theory. 
      This has an extraordinary impact on determining the 
  UV properties of gravity.  In particular, black holes 
  provide a nonperturbative upper bound 
  on the masses of elementary particles in the form of the Planck scale. 
   This bound is absolute and is unrelated to particularities  
   of perturbative series or of any other method of computation. 
   It is this  absolute cutoff that elevates the hierarchy problem 
   into a fundamental puzzle \cite{Gia}.

   Another way in which gravity impacts the hierarchy problem is 
 through the consistency of the formulation of quantum gravity,
 which is organically based on the notion of the $S$ matrix \cite{Dvali:2020etd}. 
 This puts severe restrictions on the vacuum landscape of 
the theory, in particular, eliminating de Sitter vacua as well as  all vacuum landscapes supporting the so-called eternal (i.e., self-reproduction) \cite{eternalV,eternalL} regime of inflation
\cite{Dvali:2013eja,Dvali:2014gua,Dvali:2017eba}.  
The basic reason for this is that on any such landscape, the $S$ matrix cannot be defined self-consistently \cite{Dvali:2020etd}.

 An immediate consequence of this restriction is the  exclusion of  the cosmological constant 
as a valid contributor into the energy budget of our Universe.  
Thus, through its $S$-matrix formulation, gravity 
unintentionally  nullifies another  outstanding 
 cosmological puzzle: the cosmological constant problem. 
  
   At the same time, the absence of the de Sitter landscape
   and eternal inflation \cite{eternalV,eternalL}  
   eliminates the known cosmological mechanism of actualization of different values of parameters, 
  even if the fundamental theory provides the plentitude of 
  valid vacua with such choices \cite{Dvali:2021kxt}.   
 This makes it very difficult to explain the hierarchically small value of the weak scale through anthropic \cite{Agrawal:1997gf} 
or entropic \cite{attractor} 
selection of the vacuum.     
    
 In this way  gravity has a dramatic impact on two 
 severe  puzzles, known as the cosmological constant and the hierarchy problems.  
  While nullifying the former, it sharpens the latter. 

   In addition, gravity profoundly affects the third puzzle of the standard model, which is  
 known as the strong-$CP$ problem
\cite{Dvali:2018dce,Dvali:2022fdv,Dvali:2023llt}.  In standard discussions
 this issue is presented as a naturalness 
 puzzle aimed at understanding of the experimental upper 
 bound  on the $CP$-violating $\theta$ parameter of QCD. 
 
   Gravity sheds a much different light on this problem by 
promoting it into the consistency issue  and simultaneously  
generalizing it to all other parts of the theory that include  the superselection $\theta$ sectors.  This covers all  Yang-Mills 
sectors as well as the gravity itself. 

  Gravity, through its $S$-matrix formulation, demands 
 that all such superselection sectors must be absent,
 thereby requiring in each sector the presence of a proper axion or a chiral fermion with an anomalous symmetry \cite{Dvali:2022fdv,Dvali:2023llt}. 
This includes the electroweak sector 
\cite{Dvali:2024zpc,Dvali:2025pcx} as well as 
gravity \cite{Dvali:2024dlb}, both of which are predicted 
to house the new axionlike degrees of freedom.
 Moreover, the quality of each axion must be exact, meaning 
 that the axion mass must be generated exclusively from the 
 topological susceptibility of the proper gauge vacuum.  
 
  This extraordinarily powerful constraint comes 
  from the sensitivity of the $S$ matrix to the vacuum structure 
  of the theory.  Owing to this feature, the presence of a landscape of $\theta$ vacua in any sector 
of the theory would be incompatible with the $S$-matrix formulation of gravity.  Therefore, 
the $\theta$ vacua must be rendered unphysical by axions.
In this way, through its vacuum sensitivity, the $S$ matrix
imposes the notable consistency requirements on the spectrum of the theory.

    Before proceeding, we stress that 
     this review does not claim to cover
   in a standard review style the existing solutions  to the hierarchy problem. For this reason many interesting constructions are omitted.      Instead, we present a focused discussion on the 
   prominent role of gravity and its consistent formulation 
   in understanding the fundamental hierarchies of nature.

   Beyond the peer-reviewed articles cited in the text, the ideas presented here were included in 
   reviews and talk summaries, some of which \cite{Gia,Dvali:2021kxt,GiaRelax} we closely follow in the corresponding discussions.  Some of the presented ideas can be found in online presentations at Galileo Galilei Institute winter school lectures on physics beyond the  standard model. 

     When discussing the conventions, throughout the review we suppress the obvious numerical factors in certain equations. 
     We display the factors explicitly wherever they are important.   \section{What Is Naturalness?}

 The main motivation (if not the only one) for seeing the new physics 
 at LHC was and is the  hierarchy problem.  This is a tremendous
 puzzle  that spans scales over $34$ orders of magnitude. 
   Gravity plays the key role in 
 defining this problem.
 The reason, as explained in \cite{Gia}, is that gravity introduces the Planck mass $M_P$ that separates the worlds of elementary particles and black holes. This makes the hierarchy problem real. 

 In a world without gravity, one could take the attitude 
that in a renormalizable theory, the quadratic sensitivity of the Higgs mass
toward the cutoff scale $\Lambda$  is 
an artifact of perturbation theory. In the end,  what matters are the measurable physical parameters. They are what they are and we should not try to explain their smallness.  Thus, if a renormalizable theory contains a single input scale, it is meaningless to ask why it takes a particular value.   

  In the presence of gravity, this argument fails for the following reason \cite{Gia}. No elementary particle can exist 
  when its mass $m$ largely exceeds $M_P$. Any such object becomes an extended classical  object, with its localization radius 
  bounded from below by its gravitational radius $r_g = m/M_P^2$. 
 For $m \gg M_P$  this radius exceeds the 
 Compton wavelength of the particle in question, $r_g \gg L_C=1/m$. This signals that the object that we are dealing with is no 
  longer microscopic and quantum but rather is macroscopic and (semi)classical.

For these reasons  some hierarchies are more puzzling than others. 
 For example, we are not bothered by the following question: Why is the Higgs much lighter than the Sun.  This is because we intuitively understand that
in the opposite case, the  Higgs boson would represent not an elementary particle but
rather a classical  black hole with solar mass. 
 Within the framework of the standard model plus Einstein gravity, 
 no such argument exists for explaining why the Higgs boson  cannot have 
 a nearly Planckian mass.  
Thus, we, as low-energy observers, are puzzled by the fact that the Higgs boson  is much lighter than the Planck scale. 
 We think this is unnatural. \\
 
    What exactly is naturalness? \\To answer this question, we must first understand whether and how we can distinguish a naturalness problem 
from a consistency one. For example, take the hypercharges of quarks and leptons in the standard model. It is impossible to judge their assignment     
 by naturalness. Instead, the hypercharges of fermions  are fixed by the anomaly cancellation, which is a consistency  requirement.  How do we know that the Higgs mass is not  fixed by some underlying consistency
 requirement? Well,  we do not. All we can say is that this does not 
 appear to be the case within the standard model understood as an effective low-energy theory. 
 
 If we think deeper, we may realize that in our judgment we could be dealing with the power of precedent. 
The reason why usually we do not 
 classify  the smallness of the Higgs mass as a consistency issue is that 
 solutions do exist 
 that can explain it  naturally.  That is, subconsciously,
 we use the existing solution as a reference point.   
Thus,  in some sense, 
 when we attribute a certain puzzle to a naturalness category, we reason  
backward, abstracting from a sample solution. 
The representative examples of such sample solutions are provided by low-energy supersymmetry, by Technicolor \cite{Weinberg:1975gm}, and by large extra dimensions \cite{Arkani-Hamed:1998jmv,Arkani-Hamed:1998sfv,Antoniadis:1998ig,RS}.  

Alternatively, when the search for a natural solution to a given puzzle fails after many attempts, 
we start thinking that the answer may hide in consistency 
rather than naturalness. An example of the latter situation is provided 
by the cosmological constant problem \cite{Weinberg}.  Literally all the attempts at solving 
this problem in terms of naturalness have failed miserably. 
That fact provides serious grounds for moving this problem from the naturalness category into the consistency one, as proposed in \cite{Dvali:2013eja,Dvali:2014gua,Dvali:2017eba}. 
They argued that quantum gravity excludes a positive cosmological constant for consistency. 
And indeed, as we soon explain,  
the cosmological constant problem is nullified by the $S$-matrix formulation of quantum gravity \cite{Dvali:2020etd}.

Another point is that we recognize 
naturalness whenever we encounter it. 
Again, this encounter usually comes \textit{post factum} after we discover  an 
explanation to a phenomenon that we adopt as  natural. 
This is especially true when the underlying mechanism is elegant. 
For example, in light of asymptotic freedom, we accept that having protons much lighter than the Planck 
mass is natural because the QCD gauge coupling 
runs logarithmically with energy. Therefore,
it takes a descent to very low energies for the QCD to become strong and form bound states such as protons. 

 The goal of this part of the review is to understand the essence of the hierarchy problem and establish the
 central role of gravity both in defining it and in 
 determining the viable directions of the attack.  
 We do not give a detailed review of particular proposals 
 but instead group them into two categories according to 
 the presence or absence  of new stabilizing  physics not far from  the Higgs mass. We weight  these 
 categories according to their compatibility with certain fundamental features of 
gravity.  \\

 In the following we emphasize the following 
 messages. \begin{itemize}
  \item  Gravity makes the hierarchy problem real. 
  \item  This is due to its spin-2 nature, which 
  excludes  the possibility of Wilsonian UV completion and 
   at the same time makes the existence of black holes inevitable.      \item  The $S$-matrix formulation of quantum gravity (currently the only consistent one) imposes further restrictions: 
    it excludes scalar potentials that support eternal inflation, particularly 
  the landscape of metastable de Sitter vacua.  
This nullifies the cosmological constant puzzle.    \item   By eliminating the eternal inflation, the $S$-matrix also eliminates the main engines of anthropic selection and of cosmological relaxation of the Higgs mass.     \item  This sharpens the hierarchy problem, strengthening 
   the case for seeing new physics at energies 
   not far from scales presently accessible at particle colliders.   
  
\end{itemize}

 \section{What Is Gravity?}
\label{whatgrav}
     Starting with Newton, gravity is a mediator of an universal 
   attractive force between masses.  
   In the Newtonian theory of gravity, there is already a concept of a mediator, the  Newtonian gravitational field $\phi_N$. 
    This allows us to understand the attractive Newtonian potential,  
     \begin{equation}\label{NV}
    V(r) = - G_N \frac{Mm}{r} 
     \end{equation}   
  between two pointlike masses, say, a source $M$ and a 
 probe $m \ll M$, in terms of the potential energy,
 $V=m\phi_N$,  of $m$ in the gravitational field, 
     \begin{equation}\label{Nphi}
    \phi_N(r) = - G_N \frac{M}{r} \,,  
     \end{equation}   
 produced by $M$. 
This simple theory describes with extraordinary accuracy the
gravitational dynamics of slowly moving objects.   
   
   Einstein's  gravity represents 
  a completion of this concept in two directions: 1) relativity 
  and 2) nonlinearity. As a consequence, in Einstein's gravity
  fast-moving sources (such as light) as well as gravity itself gravitate. 
  
  Einstein assigns a geometric meaning to classical gravity. 
GR is a theory of a dynamical metric field $g_{\mu\nu}(x)$.
  In Einstein gravity, viewed as an EFT,
  the sole propagating degree of freedom 
  is the graviton $\hat{h}_{\mu\nu}$, a massless field of spin 2.   
  
  The defining feature of a graviton is that it
  is universally sourced by the energy-momentum tensor 
  $T_{\mu\nu}$,  including the energy-momentum tensor 
  of its own.  Because of this feature, gravity is nonlinear. 

 The strength of the graviton interaction can be measured 
 using the following dimensionless coupling: 
 \begin{equation} \label{Alpha} 
 \alpha_G \equiv  \frac{q^2}{M_P^2} \,, 
 \end{equation}  
    where $q$ is the momentum transfer. 
    
The quantity $\alpha_G$ is the measure of the importance of quantum gravitational effects in any given process. 
 That also explains why it is extraordinarily hard 
 to detect the quantum effects of Einstein's gravity in 
 laboratory settings. For example, at the QCD scale 
 ($q \sim $GeV), we have $\alpha_G \sim 10^{-38}$. 
 That is $38$ orders of magnitude weaker than 
 the effect of the nuclear force at the same scale.

   The connection between a graviton and a perturbation of a classical metric $\delta g_{\mu\nu} (x)$ is established through the expectation value. For example, 
  a  classical gravitational wave can be described as 
  the expectation value of the graviton field over
  a coherent state  of gravitons, $\ket{coh}$,  
     \begin{equation}
   \delta g_{\mu\nu} (x)   =  \frac{1}{M_P} \bra{coh} \hat{h}_{\mu\nu} \ket{coh} \,.
  \end{equation} 
   The higher the mean occupation number 
  of gravitons in   $\ket{coh}$, the better the classical approximation.

 In the following, under a theory of 
 quantum gravity,  we assume the consistent 
 theory that, in low-energy EFT below a certain cutoff 
 scale $\Lambda$,  contains $\hat{h}_{\mu\nu}$
 as the valid quantum degree of freedom.  In general, other degrees 
 of freedom sourced by  $T_{\mu\nu}$, 
 for example, a tower of massive spin-2 
 modes,  can (and will) also be present. 
 
  Currently, the only existing formulation of such a theory 
is through the $S$ matrix.  In particular, this is organic to string theory.  However, there are excellent arguments indicating 
that an $S$ matrix is inevitable in any sensible formulation 
of quantum gravity understood as an EFT of the graviton. 
We elaborate on such arguments later.

  At the moment we  fix our framework in general terms as an EFT that propagates a graviton on the asymptotic 
  $S$-matrix Minkowski vacuum.   
  We do not make any assumptions about  what happens above the scale $\Lambda$. The power of the EFT and the unique properties of spin 2 allow us to establish 
a crucial role for gravity in the hierarchy problem.       \subsection{The role of black holes}

 We now consider a particle of mass $m$. 
 There are the following important length scales associated 
 with it, some quantum and some classical.
 To keep the distinction, we temporarily 
 make $\hbar$ dependence explicit (while keeping $c=1$).  
  The following scales then emerge.

  The first length scale is the Compton wavelength, 
 \begin{equation} \label{LC}
 L_C \equiv  \frac{\hbar}{m}\,. 
\end{equation} 
  At this scale the energy of quantum fluctuations is comparable to the 
 rest energy of the particle.

The other two length scales are related to gravity. 
The first one is the Planck length,
\begin{equation} \label{LP}
L_P \equiv  \sqrt{\hbar G_N} =  \frac{\hbar}{M_P} \, . 
\end{equation}
  The physical meaning of this length is 
  that around it the quantum gravity becomes strong. 
 For example, in particle scattering at an impact parameter 
  approaching $\sim L_P$,   the momentum transfer 
  approaches $q \sim M_P$.  The graviton coupling in Eq. 
  (\ref{Alpha}) at this scale is therefore strong, $\alpha_G \sim 1$.  Therefore,  in this regime the graviton is no longer a good EFT degree of freedom.  
    
  In addition, gravity endows the
   particle with another scale, the gravitational (Schwarzschild) radius, 
  \begin{equation} \label{RG}
  r_g \equiv  2 G_Nm \, . 
\end{equation}
This length scale is classical, as it is independent of $\hbar$.

We can now analyze how these length scales behave 
 when we vary $m$.  From now on, we restore the convention $\hbar =1$.

  For $m \ll M_P$,  the dominant length scale 
  is in the Compton wavelength: $L_C \gg r_g$. 
   That is, the particle is spread over a distance larger than 
   its gravitational radius. 
   For this reason the gravitational effects of a particle, 
   both classical and quantum,  are weak.
   In particular, at distance $L_C$, the  
   metric perturbation produced by the particle is 
   $\sim m^2/M_P^2 \ll 1$.

  When we increase $m$,  the gravitation radius 
  grows, whereas the Compton wavelength decreases. 
  The crossover takes place at $m \sim M_P$. 
  For this mass all three length scales are equal, 
  \begin{equation} \label{LCRGLP}
  L_C \sim r_g \sim L_P \,. 
  \end{equation}
 Thus, 
  for such a particle, both the quantum and the classical gravitational effects measured at its Compton radius are strong.

   A further increase of $m$ turns the particle 
 into a classical black hole. For $m \gg M_P$, 
 the dominant scale is the gravitational radius. 
 The classical metric perturbation produced 
 by the source at this distance is of order 1. 
 However, at the same scale, quantum gravity is weak, 
 \begin{equation} \label{Alargem}
  \alpha_G \sim \frac{M_P^2}{m^2}  \ll 1 \,.  
  \end{equation}
   That is,  we are dealing with a strong-field but weak-coupling 
   regime of gravity.

    What we are establishing is that $M_P$ is an absolute 
    cutoff on the mass of any elementary particle. 
      In Einstein gravity the heavier elementary states are no longer particles but rather
    macroscopic black holes. 
    
 However, two comments are in order. 
 First, the preceding argument by no means 
 excludes the existence of other extended objects heavier (or lighter) than the 
 Planck mass that are not black holes.  The important 
 feature of these objects is that  their physical extent exceeds their gravitational 
 radius.  Therefore, they are not elementary in the field-theoretic sense. In particular, in weakly coupled  renormalizable 
field theories, one can have resonances of arbitrarily high mass. 
The example can be provided by solitons. The masses of these entities 
scale as the inverse coupling and can be large provided that 
the coupling is weak.  With a proper choice of parameters, the size 
can freely exceed the gravitational radius.  In this way one can have arbitrarily heavy resonances that are not black holes.

 Another example is provided by higher string excitations 
in string theory. Like solitons, the string excitations 
can have arbitrarily high masses. Again, if their extent exceeds the gravitational radius, they are not elementary entities. 
The excitations that are localized within their gravitational 
radii are simply black holes. 

 Second, the actual cutoff can be much lower than $M_P$ (see forthcoming discussion).  For example, in a weakly coupled string theory, the tower of string excitations starts above the string scale $M_s$, which is below the Planck mass $M_P$.    

None of the aforementioned comments change the fact that, within the validity of EFT, it is impossible to extend the mass window of elementary particles above 
the Planck scale.
 This statement is fully nonperturbative and cannot 
 be modified by specifics of calculations, such as the  regularization schemes or the resummation techniques.  
 
  The reason for this is that the existence of a black hole
  in any consistent UV completion of GR is insensitive 
  to shortdistance physics \cite{Dvali:2010bf,Dvali:2011th}. Instead, it is fully determined 
  by the IR properties of gravity. 
     As we soon discuss,  the specifics of UV physics can affect the characteristics of the smallest black holes, 
 such as their mass and entropy,     
     but never their very existence.

  Instead of considering a single particle of mass
  $m$, we can equally apply the previous reasoning 
  to colliding massless particles with the  
  center-of-mass energy $m$. 
   Such particles can therefore form black holes for $m\, >\, M_P$,
   provided that the impact parameter is less than $r_g$.  
   This leads us to the powerful conclusion that  
   some massive excitations necessarily exist in gravity,
the least in the form of microscopic quantum black holes \cite{Dvali:2010bf}. \\

 Such states contribute to the 
loop diagrams, thereby adding to the UV sensitivity 
of low-energy parameters such as the Higgs mass
or the vacuum energy.  \\  We thus reach the following conclusions.
 \begin{itemize}
  \item  Gravity provides an absolute upper bound 
  on the mass of elementary quanta such as the Higgs boson.    \item  Simultaneously, gravity predicts the existence of new 
 massive quantum degrees of freedom. 
 Even if no new physics is presumed beyond the standard model, their role will be assumed by quantum black holes.       \item  As with generic massive degrees of freedom, 
    the micro black holes are expected to generate the cutoff-sensitive contribution to the Higgs mass 
    and in the vacuum energy. 

\end{itemize}

Thus, there are two parts to the story. First, the upper bound on the Higgs mass, which is  
imposed by gravity in the form of $M_P$, is physical. That is, 
the bound is independent  
of the computational  methods of quantum corrections.
 The physical Higgs mass obtained via a fully resummed
series cannot exceed $M_P$.  
 Thus, in gravity the quadratic UV sensitivity of the Higgs mass term 
 is automatically cut off at $M_P^2$.  
At the same time, in the standard model there is no obvious cutoff 
below this scale. 

 This fact raises the question of what 
 stabilizes the extraordinary 
 hierarchy at 
 \begin{equation} \label{HHPP}
 \frac{M_P^2}{m_H^2} \sim 10^{34} \,.
 \end{equation} 
  
  Second,  owing to the same physics that bounds the particle masses 
   by $M_P$,    
   Einstein gravity predicts the existence 
  of new massive modes around $M_P$ in the form of 
  quantum micro black holes \cite{Dvali:2010bf}.
  This is important for the hierarchy problem since 
  the contribution to virtual processes, for example, the 
  loop diagrams,  from such objects 
  is expected to be unsuppressed.   Therefore, they 
  are fully capable of generating $M_P$-sensitive contributions 
  to a Higgs mass of order $\delta m_H^2 \sim M_P^2$. \\   \subsection{UV-sensitive contribution from micro black holes}  
\label{UVsens}
  
  We now elaborate on the last point.
  The existence of an unsuppressed cutoff-sensitive contribution  from micro black holes can be understood 
   using the following argument.   \\
       
    We  first estimate the contribution 
   from a black hole of mass $M \gg  M_P$ into the 
 Higgs-Higgs correlator,   $\bra{0} T\{H(x),H(x') \} \ket{0}$.
 The correlator  receives contributions  from an infinite set of intermediate states. 
 They include the tower of all possible black hole states.
  The contribution from 
   a macroscopic black hole 
 of mass  $M$ is expected to be exponentially suppressed as 
 \cite{Dvali:2017mpy}  
 \begin{equation}  \label{HHH}
 \langle Higgs,Higgs\rangle_M  \sim e^{- S}\, ,
 \end{equation} 
where 
$S \sim M^2/M_P^2$ is the Bekenstein-Hawking 
entropy \cite{Bek} of the black hole. 
 The entropic nature of the suppression is important and can be  understood using the following 
physical arguments. 

 To begin, we can think of an effective loop with a virtual black hole (BH).  Each effective  Higgs-BH-BH vertex 
 must scale as $e^{-S}$. This is because 
  the rate of a transition (merger)  
 of a pair of black holes into an off-shell Higgs 
 amounts to a decrease of the entropy of the initial state 
 by a factor of $2S$.  This costs the probability price 
  of $e^{-2S}$, implying the 
  suppression $e^{-S}$ in the amplitude.  
 
 The two vertices appearing in the loop
give a factor $e^{-2S}$. However,  we must sum over all 
 microstates of the virtual black  hole, which causes enhancement by a factor of  $e^{S}$.  The resulting scaling is 
given by Eq.  (\ref{HHH}).

The exponential suppression of the aforementioned correlator by 
 the entropy factor is made more quantitative 
 in a microscopic picture \cite{Dvali:2011aa,Dvali:2012en,Dvali:2013eja} in which 
 the gravitational field of a black hole of mass $M$ 
 is resolved as a coherent state, or a condensate,  of gravitons 
 of mean occupation number $n = 1/\alpha_G = S$ and wavelengths 
 $ \lambda \sim M/M_P^2$. 
 
  In this picture the transition of a
   virtual Higgs boson into a pair of black holes represents 
 a process in which a single initial quantum is converted 
 into $n = 2S$ soft gravitons.  
  The scaling of the suppression can be read out from the explicit computation of such processes performed in \cite{Dvali:2014ila,Addazi:2016ksu}.  This analysis studies the conversion of few initial quanta  into many soft gravitons.  
 For the center-of-mass energy $M$ and the impact 
 parameter $ \ll  M/M_P^2$,
 this multiparticle process describes a formation of a black hole 
 of mass $M$ when 
 the number of produced soft gravitons of momenta $M_P^2/M$ 
 is $n = S$.   
 
     The transition to each microstate is suppressed
   as  $e^{-n}$, but the black hole entropy factor 
  $e^{S}$ exactly compensates 
   the suppression.   As a result, in the aforementioned kinematic regime, 
   the scattering is unitarized by the black hole production. 
 
    In the case of a black hole pair production,  with $n \, = \, S$ in each instance,  the 
  number of final state gravitons is $n = 2S$, and this computation shows the suppression 
   $e^{-2S}$.  However, the microstates of a virtual pair are 
   correlated. Therefore, the summation over the microstates  
  gives a factor $e^{S}$ that only partially compensates for 
  the suppression.  Therefore, the  remaining suppression factor 
  in the correlator in Eq.~(\ref{HHH})  is  $e^{-S}$. 
  
 The aforementioned suppression  represents a particular case of the exponential suppression of the multiparticle transition processes of the 
 type
  few$\leftrightarrow$many. 
  According to a general argument \cite{Dvali:2020wqi}, 
 at large $n$ the transition probability for such a process is bounded from above by $e^{-n}$. 
  This can be understood as the general effect of suppression 
  of a ``quantumization''-  type transitions \cite{GiaLukas}, i.e., a process during which a multiparticle state transits into few quanta, or vice versa. \footnote{As discussed in \cite{Dvali:2020wqi}, the exponential 
  suppression of $2\rightarrow n$ type processes
  is the key reason why the unitarization 
  by classicalization \cite{Dvali:2010jz,Dvali:2011th} requires the final $n$-particle states of maximal microstate degeneracy, which can compensate for the suppression.  
  Only such states can dominate the scattering process and unitarize it. In gravity this role is taken up by black holes \cite{Dvali:2010bf,Dvali:2011th,Dvali:2014ila}, which represent the $n$-graviton states \cite{Dvali:2011aa} of maximal microstate entropy $S = n$.}
   The analogous suppression effects are encountered in various explicit computations \cite{Son:1995wz,Brown:1992ay,Argyres:1992np,scalar1,scalar2,scalar3,scalar4,scalar5,GiaLukas}.  
    
    The fact that  the contribution from 
    heavy black holes in low-energy correlators is 
    exponentially suppressed is not surprising. 
   However, the informative aspect is that the suppression 
    is controlled by the entropy.

  Extrapolating the aforementioned  results  to black holes of masses
  $M\sim M_P$  (i.e., $S\sim 1$), we can conclude that for such states the exponential suppression must be absent. 
  This makes clear physical sense since, as argued,  the ``black holes'' of mass $\sim M_P$ are essentially the quantum particles. 
      
  Thus, the virtual micro black holes of masses $M\sim M_P$ are expected to contribute into the UV-sensitive quantities of the low-energy EFT  in  the manner similar to ordinary massive particles close to a scale of strong coupling
\footnote{ Note that one cannot argue that the UV-sensitive contribution to the Higgs mass from virtual black holes could be absent owing to an approximate  shift symmetry of the Higgs field.  Such a symmetry is exhibited by the minimal coupling to gravity in the limit of zero Higgs mass and vanishing nonderivative couplings such as the Yukawa coupling to the top quark. However,  in the real world, these couplings break the shift symmetry maximally.  A particular manifestation of this breaking in a theory with gravity is that any  increase of the Higgs  VEV beyond the Planck mass would collapse the top quark into a black hole.}.  For example, a qualitative analogy can be made with the virtual contributions from massive resonances around the QCD scale. 

 In summary, in the picture that we paint, the scale $M_P$ represents 
a boundary between the two domains with well-defined expansion parameters. In the IR domain ($q \ll M_P$), the graviton is weakly  interacting and the expansion parameter is its coupling $\alpha_G = q^2/M_P^2 \ll 1$. 
In the UV domain, $q \gg M_P$,  in which the scattering processes are unitarized by 
black holes of entropy $S = q^2/M_P^2$,  the expansion parameter 
is $1/S \ll 1$.   At the same time, the contributions from virtual black holes in the low-energy observables are  suppressed exponentially, $e^{-S}$.   

At around $q \sim M_P$, both expansion parameters become order 1 and the validity of the expansions breaks down.  Despite this, 
 extrapolation of the physics from the two domains allows some useful conclusions to be drawn about the sensitivity of $m_H$ to the physics at $M_P$. 

 In particular, the existence of classical black holes
  necessitates the existence of massive degrees of freedom 
  around $M_P$ in the form of microscopic black holes. 
   These black holes are similar to strongly interacting quantum particles. 
  They are expected to contribute to the quadratic sensitivity 
  of the Higgs mass term toward $M_P$.  
     At the same time, the sensitivity toward the higher scales is suppressed 
exponentially. This makes the hierarchy problem well defined.     The same applies to the UV sensitivity of the 
 vacuum energy density: 
 the existence of micro black holes tends to make   
  the cosmological constant  UV sensitive to $M_P$. 
 
 In both cases we do not know how to compute
 the contributions exactly. By default it is impossible 
 to compute the cutoff-sensitive parameters within the low-energy 
 EFT. Therefore, in neither of the cases can we exclude 
 the extraordinary cancellations among different 
 entries. 
   However, the cancellations can be of two different categories: 
 the ones that do not have a visible consistency justification 
 within EFT and the ones that do.

 This brings us to a fundamental distinction
 between the Higgs mass and the cosmological term. 
  As we later discuss,  there 
  is a powerful guiding principle 
 demanding the exact cancellation of the vacuum energy 
 in our Universe. 
 This is the $S$-matrix formulation of gravity \cite{Dvali:2020etd}.
     This principle tells us that the theory can be formulated only 
 in a vacuum with exactly zero energy.  Any state of nonzero energy must be temporary and must asymptotically 
  relax into the Minkowski vacuum \cite{Dvali:2013eja,Dvali:2014gua,Dvali:2017eba}.  This fact nullifies  the cosmological constant puzzle and, as we soon see, has profound implications for  certain approaches to the hierarchy problem. 
  Moreover, it promotes the strong-$CP$ problem into a consistency 
  issue demanding the absence of physical $\theta$ vacua in all sectors of the theory.

   In contrast, we are not aware of any fundamental 
   principle  demanding the elimination of the  UV sensitivity 
   of the Higgs mass.  In the absence of such a 
  guiding principle, the cancellation between various contributions in $m_H^2$ would be highly unlikely, and we dismiss it accordingly.   \subsection{The power of Källén-Lehmann spectral representation} 
 
    In a certain sense, the situation with micro black holes is 
  similar to the situation with QCD resonances such as glueballs 
  and mesons.   
  Hints of their existence can be obtained  
  via a low-energy observer dealing with the EFT of pions. 
   The indication comes from the fact that the pion theory becomes strongly coupled at around the QCD scale.  
      This is a clear signal that new degrees of freedom are expected to enter the game. 
   This part is similar to gravity since  GR, as 
 the low-energy  EFT of the graviton, enters the strong-coupling 
 regime around $M_P$. 
 
  However,  the existence of massive quantum resonances 
  around $M_P$ is supported by another powerful indicator: 
  the large classical black holes. These have no direct 
 analogue  in QCD \footnote{The closest analogue of a black hole in QCD is a baryon, which can also be viewed 
 as a soliton of pions called a skyrmion \cite{Skyrme,WittenSK2}. 
 The analogy becomes close in theory with a large 
 number of colors and flavors. In particular, 
  the baryon or skyrmion  possesses an entropy similar 
  to a black hole \cite{Dvali:2020wqi,Dvali:2019jjw}. However, unlike black holes in gravity, which can be arbitrarily large, 
  the size of the baryon is fixed by the QCD scale.}. 
     
    It is the existence of macroscopic black holes that necessitates the existence of microscopic ones around the scale $\Lambda$, where quantum gravity effects are strong. 
In pure GR, viewed as the EFT of a graviton, the strong-coupling  scale is $\Lambda = M_P$.  
 If we move from the IR to the UV domain, gradually increasing 
 the momentum transfer $q$ in particle collisions, 
  we must discover some 
  new resonances, with the latest at the scale $q\sim M_P$. 
That is,  it is not possible to postpone the existence of 
  new massive degrees of freedom well above the Planck mass.        

    Can the preceding conclusion be altered if we 
    deform the theory of Einstein? 
   Following \cite{Dvali:2010bf}, we argue later in the review that
   this is not possible. That is, any consistent modification 
   of the theory lowers the scale $\Lambda$ at which 
   the quantum gravitational effect becomes significant. 
     This follows from the general form of the spectral 
     representation of a graviton-graviton correlator in a 
     ghost-free theory \cite{Dvali:2006su,Dvali:2010bf}.

 Assume that we are dealing with a generic theory of 
gravity. The only constraint that we impose is that in the deep IR domain it flows 
to a theory that propagates a massless graviton
with the Newtonian coupling $G_N$.
This fixes the IR coupling of the graviton as Eq. (\ref{Alpha}). 
  Our question 
 is whether there is any universal bound 
 on the running of the strength of gravity toward the UV domain, in particular,  whether it is possible to tame the growth 
 of $\alpha_G$ in such a way that the strong-coupling scale 
 $\Lambda$ is either pushed above $M_P$ or
 never reached.  In the latter case, gravity would  stay 
 in a weak-coupling regime in the asymptotic UV domain.

 We provide an argument that likely excludes such a possibility.    
 We formulate our reasoning on a Minkowski vacuum. 
 This is sufficient since 
 conclusions can be generalized for curved backgrounds 
 as long as the curvature is below the cutoff scale. 
 This covers all the relevant regimes since 
in  the opposite case the EFT would be outside of its validity domain.

 With these specifications, the degrees of freedom that represent the asymptotic particle states 
are classified according to
the irreducible representations of the Poincaré group.  They can be labeled with the eigenvalues of their  Casimir  
operators, the mass and the spin.  
 
 An important characteristic of gravity that is the focus 
 of this discussion is the correlator
 between the two sources. These sources are represented by 
 the conserved energy-momentum tensors  $T_{\mu\nu}$
 and $\tau_{\mu\nu}$.
 Note that this by no means implies that we are limiting our 
 considerations to a tree-level gravity.  We are summing up 
 over all possible contractions among the 
 metric perturbations $h_{\mu\nu}$ that are sourced by $T_{\mu\nu}$ and $\tau_{\mu\nu}$,
    \begin{eqnarray} \label{contactions} 
   T^{\mu\nu}\langle h_{\mu\nu},...,h_{\alpha\beta} \rangle  \tau^{\alpha\beta} \,.
\end{eqnarray} 
  The notation in Eq. (47) implies that all intermediate operators 
  are fully contracted, whereas $T_{\mu\nu}$ and $\tau_{\mu\nu}$ are normal ordered.  
 This is equivalent to resummation of all possible 
 Feynman diagrams with external legs represented 
 by $T_{\mu\nu}$ and $\tau_{\mu\nu}$.   
   
   Since the external sources are our choice, we can 
   always make this correlator a dominant 
   representative of the interaction
   between them. For this it suffices to 
   assume that the energies of the sources, 
 as well as the momentum transfer in their 
 interaction,  are below the  cutoff $\Lambda$.  We determine $\Lambda$ self-consistently below. 
 The quantity 
 $\langle h_{\mu\nu},...,h_{\alpha\beta} \rangle \equiv 
 \Delta_{\mu\nu,\alpha\beta}$
 represents a fully renormalized graviton propagator evaluated at the scale of the momentum transfer.   
    
 The key point is that causality, which, in particular,
 implies the positivity of the norm, puts a severe constraint 
 on the structure of the aforementioned correlator. 
 Its Källén-Lehmann spectral representation is restricted 
   by the following form \cite{Dvali:2006su,Dvali:2010bf}:  
   \begin{eqnarray} \label{spectral} 
  T^{\mu\nu}\Delta_{\mu\nu,\alpha\beta} \tau^{\alpha\beta} 
   &= & \int_0^{\infty} ds ~\rho_2(s)  
   T^{\mu\nu}\Delta^{(2)}_{\mu\nu,\alpha\beta}(s) \tau^{\alpha\beta} +
     \nonumber \\ 
   & & + \rho_0(s)T^{\mu\nu}\Delta^{(0)}_{\mu\nu,\alpha\beta}(s) \tau^{\alpha\beta}\,, 
\end{eqnarray} 
  where $\rho_2(s)$ and $\rho_0(s)$ represent the spectral 
  weights for the spin-2 and spin-0 propagators, respectively. 
  These propagators are uniquely fixed as 
     \begin{eqnarray}  \label{propagators} 
  \Delta^{(2)}_{\mu\nu,\alpha\beta}(s=0) &&= 
  \frac{\frac{1}{2}(\eta_{\mu\alpha} \eta_{\nu\beta}  + 
  \eta_{\mu\beta}  \eta_{\nu\alpha}) - 
 \frac{1}{2} \eta_{\mu\nu} \eta_{\alpha \beta}}{p^2 +i\epsilon} 
     \nonumber \\ 
     \Delta^{(2)}_{\mu\nu,\alpha\beta}(s\neq 0) &&= 
  \frac{\frac{1}{2}(\tilde{\eta}_{\mu\alpha} \tilde{\eta}_{\nu\beta}  + 
  \tilde{\eta}_{\mu\beta}  \tilde{\eta}_{\nu\alpha}) - 
 \frac{1}{3} \tilde{\eta}_{\mu\nu} \tilde{\eta}_{\alpha \beta}}{p^2 - s +i\epsilon} 
     \nonumber \\     
 \Delta^{(0)}_{\mu\nu,\alpha\beta}(s)  &&=
   \frac{\eta_{\mu\nu} \eta_{\alpha \beta}}{p^2 - s +i\epsilon} \,,    
\end{eqnarray}    
    where $p$ is a four-momentum and  
 $\tilde{\eta}_{\mu\nu}  \equiv  \eta_{\mu\nu} - p_{\mu}p_{\nu}/s$.   The tensorial structure for $s=0$ 
is given in a particular  gauge (de Donder), but the gauge-dependent 
part cancels in convolutions with the conserved sources.   
 Note that pure Einstein's  GR corresponds to 
 $\rho_2(s) \propto  \delta(s) G_N, ~\, \rho_0=0$.

   The necessary requirement is that the spectral functions 
   $\rho_2(s)$ and  $\rho_0(s)$ must be semipositive definite. 
   Having a negative spectral function for any $s$  implies the existence of a ghost pole (or a branch cut) that renders the theory inconsistent. The same happens for any departure from the tensorial structure in Eq. (\ref{propagators}).  
    We now explain why this is the case.

  To begin, we note that the aforementioned correlator 
is reproduced by the exchange of the tower of 
Fierz-Pauli $h_{\mu\nu}^{(s)}$ and 
Klein-Gordon $\phi^{(s)}$ fields with 
the following effective Lagrangian: 
     \begin{eqnarray}  \label{Leff}
L =  \sum_{s}  
&& \frac{1}{2 \rho_{2}(s)} \left( h^{\mu\nu (s)} {\mathcal E}_{\mu\nu}^{(s)} -  s (h_{\mu\nu}^{(s)}h^{\mu\nu (s)}
- (h^{(s)})^2) \right )  -    \nonumber \\ 
  - &&  h_{\mu\nu}^{(s)}  T^{\mu\nu}  + \frac{1}{2\rho_{0}(s)} \phi^{(s)} (\Box + s) \phi^{(s)}
  -  \phi^{(s)}  T \,,
   \end{eqnarray}    
where 
     \begin{eqnarray}  \label{hEq}
 {\mathcal E}_{\mu\nu}^{(s)} \equiv  && \, \Box h_{\mu\nu}^{(s)} - \eta_{\mu\nu}\Box h^{(s)} -
  \partial_{\mu}\partial^{\beta} h_{\nu\beta}^{(s)}  
 -   \partial_{\nu}\partial^{\beta} h_{\mu\beta}^{(s)}  +\nonumber \\  
   + &&
   \eta_{\mu\nu} \partial^{\alpha}\partial^{\beta} h_{\alpha\beta}^{(s)}   +  \partial_{\mu}\partial_{\nu} h^{(s)}  \,, 
\end{eqnarray}    
is the linearized Einstein tensor. 
 The corresponding equations of motion have the form 
    \begin{eqnarray}  \label{EQH}
&& {\mathcal E}_{\mu\nu}^{(s)}\,  + \, s\, (h_{\mu\nu}^{(s)} - \eta_{\mu\nu} h^{(s)} ) \,  = \,  \rho_{2}(s) \,T_{\mu\nu} \,, \\  \nonumber 
&&
 (\Box + s) \phi^{(s)} = T \rho_{0}(s) \,.
 \end{eqnarray}
Thus, a generic correlator between the two conserved 
sources can be mapped on the tower of tree-level exchanges. Equivalently, such a correlator in an arbitrary theory of gravity can be resolved by integrating in a tower of massive spin-2 and spin-0 fields. 
 
 In this light the positivity of the spectral function acquires an obvious meaning since it determines the positive norm of the mediator field.  
 The uniqueness of the tensorial structure follows from
 the uniqueness of linearized spin-2 and 
 spin-0 Lagrangians. For spin-0 Lagrangians, this structure is 
 obvious.  We therefore focus on spin-2 Lagrangians.

 The mode $s=0$ is of special importance, 
 as it propagates the two polarizations of Einstein's graviton.  
 In de Donder gauge ($\partial^{\mu} h_{\mu\nu}^{(0)} = \frac{1}{2}
 \partial_{\nu} h^{(0)}$), its equation 
  takes the form 
     \begin{eqnarray}  \label{DSLin}
\Box \, h_{\mu\nu}^{(0)}  \, \propto \, (T_{\mu\nu} -  
 \frac{1}{2}\eta_{\mu\nu} T) \,,    
 \end{eqnarray}      
 which gives the propagator for $s=0$ in Eq. (\ref{propagators}). 
 In any theory that in the deep IR domain gives GR, this fixes the normalization of the spectral weight $\rho_2(0)$. \\

 The modes $s>0$ propagate five polarizations each. It is convenient to split  this five, $5=2_h + 2_A +1_{\chi}$,
 into a tensor   $\tilde{h}_{\mu\nu}^{(s)}$, a vector 
 $A_{\nu}^{(s)}$, and a scalar  $\chi^{(s)}$, 
     \begin{eqnarray}  \label{Hmodes}
  h_{\mu\nu}^{(s)} = && \tilde{h}_{\mu\nu}^{(s)} + 
  \frac{1}{\sqrt{s}} (\partial_{\mu}A_{\nu}^{(s)}
  + \partial_{\nu}A_{\mu}^{(s)}) +   \nonumber \\  
   && ( \eta_{\mu\nu} 
 -  2 \frac{\partial_{\mu}\partial_{\nu}}{s} ) \chi^{(s)} \,.   
 \end{eqnarray}    
  In Eq. (54) the kinetic terms are diagonal. However, the fields mix through the mass term. 
   Therefore, for $s >0$ the three objects are not independent 
   and form a single irreducible representation of the Poincaré group of spin$=2$ and mass $m^2=s$. 
   
   From the $S$-matrix perspective, the aforementioned representation is extremely useful. 
  First, it is useful because the Poincaré group is the symmetry of the asymptotic $S$-matrix vacuum.  Second, it is also useful since the modes mix only 
  through the mass term; in the $s\rightarrow 0$ limit, the massive 
  spin 2 disintegrates  into three irreducible massless 
  multiplets of spins $2,\, 1$ and $0$. 
  
   The fact that $\tilde{h}_{\mu\nu}^{(s)}$ propagates the
   two polarizations of the would-be Einstein's graviton can be seen by explicitly integrating out the spin-1 and spin-0 components; see Appendix~\ref{app}.
 The resulting effective  equation in proper gauge is \cite{Dvali:2006su}
        \begin{eqnarray}  \label{DSLinS}
\left(1 - \frac{s}{\Box} \right ) \Box \, \tilde{h}_{\mu\nu}^{(s)}  =  - 16\pi G_N (T_{\mu\nu} -  
 \frac{1}{2}\eta_{\mu\nu} T) \,.    
 \end{eqnarray}      
  When we take the limit $s\rightarrow 0$, Eq. (55) goes smoothly into Eq. (\ref{DSLin}). 
   
   Note that $A_{\nu}^{(s)}$ represents  St\"uckelberg components  maintaining the gauge redundancies 
     \begin{eqnarray}  \label{GaugeRed}
  \tilde{h}_{\mu\nu}^{(s)}  \rightarrow && \tilde{h}_{\mu\nu}^{(s)} + 
  \partial_{\mu}\xi_{\nu}^{(s)}
  + \partial_{\nu}\xi_{\mu}^{(s)}  \nonumber \\  
 A_{\nu}^{(s)} \rightarrow  && A_{\nu}^{(s)} - \sqrt{s}\, \xi_{\nu}^{(s)} \,.   
 \end{eqnarray}    
where $\xi_{\nu}^{(s)}$ is  the gauge parameter.  

When we couple $h_{\mu\nu}^{(s)}$ to a conserved 
source, the scalar polarization $\chi^{(s)}$ survives
and mediates an additional attractive force. 
This explains the difference between the 
numerical factors $1/2$ and $1/3$ 
for propagators of $s=0$ and $s > 0$ in Eq. (\ref{propagators}). 

Note that although the propagator of $s=0$ in Eq. (\ref{propagators}) is gauge dependent, 
the correlator in Eq.  (\ref{spectral}) is not, since the energy-momentum sources are conserved and satisfy the usual energy positivity conditions.  
The positivity of the spectral functions is strictly defined. 
The mode decomposition in Eq.
(\ref{Hmodes}) makes this even more transparent since the vector helicity decouples from the  conserved sources, whereas the scalar helicity couples to the trace. 
 The signs of the spectral functions for 
 the helicity-2 components of all $s$ are 
 uniform and normalized to the $s=0$ component. 
 This is also clear from Eq. 
 (\ref{DSLinS}), which goes smoothly into Eq. 
 (\ref{DSLin}) for $s\rightarrow 0$. 
 This fixes the signs of the spectral functions 
 uniquely.

 Using the aforementioned decomposition, it is evident that 
 any alteration of the tensorial  structure results 
 in the appearance of equations of motion with higher-order 
 time derivatives or, equivalently, the ghost degrees of freedom.    This is an exact statement.  Because of its importance, we now elaborate on the absence 
of possible loopholes.  One may ask whether the  
highorder time derivatives resulting from a deformation 
of the theory beyond the propagator structure in Eqs. (\ref{spectral}) and (\ref{propagators}) could be potentially cured by the addition of an infinite series of 
high derivatives.   This is not possible, for the following reason. Say that a deformation results in the appearance of a ghost pole  at some value of $s_*$. 
Then, to solve the problem caused by such a pole,  one  needs to add the infinite series of higher derivatives that start
around the scale $\sqrt{s_*}$. This means that the scale 
$\sqrt{s_*}$ is automatically promoted in the UV cutoff of the theory.   This proves our point, that, within 
the validity of the weakly coupled EFT of gravity, a consistent deformation of the propagator structure in Eq.  (\ref{propagators}) is not possible.  A more detailed discussion is given in Appendix~\ref{appB}.

 Thus, any modification of the Källén-Lehmann spectral representation in Eq. (\ref{spectral}) beyond the tensorial structure in Eq. (\ref{propagators}) and the semipositive spectral functions renders the theory inconsistent.  
  As noted in \cite{Dvali:2006su,Dvali:2010bf}, this leads us to a powerful conclusion. Imagine an 
  arbitrarily modified theory of gravity that
  reproduces the physics of Einsteinian gravity at a certain 
  scale $r=r_0$ but otherwise deviates from it. 
   We assume that the EFT theory is within its validity domain. 
   That is, it is ghost-free and operates in a weak-coupling regime. 
    Then the following must be true. 
  
  When flowing from the 
  UV to the IR domain  ($r > r_0$), the force mediated by the modified gravity 
 can only become weaker compared to Einstein.
 Conversely, when we flow to the UV domain ($r < r_0$), modified gravity can only become
 stronger than  the Einstein gravity at the same scale. 
  Thus, the running  of the gravitational coupling 
 in a consistent theory is bounded from below 
 by the Einsteinian curve \cite{Dvali:2010bf}. 
   
 The reason for this behavior is transparent in the language of mediators.  Imagine that we measure a 
 gravitational force at a gradually increasing distance 
 $r$.  Each massive pole $s$ decouples
 at distances $r \, > \, 1/\sqrt{s}$ as $\sim exp(-r\sqrt{s})$.
 Since each mediates an attractive force, their decoupling 
 weakens the effect when we move toward larger distances, $r \rightarrow \infty$. 
 
   Therefore, when moving toward the UV domain ($r \rightarrow 0$),
 the gravitational force can only become stronger 
 relative to Einstein since more and more poles contribute and all with strictly positive signs.  In particular, the positivity of the spectral functions  excludes any sort of exotic ``antigravity'' from the sphere of our interest as inconsistent.

  It is instructive to examine the correlator in Eq. (\ref{spectral}) 
  in the case 
 of two nonrelativistic (nearly static)  sources of masses $M_1$ and $M_2$ placed at a distance $r$ apart.  
 The potential energy obtained 
from Eq. (\ref{spectral}) has the following form:  
  \begin{equation} \label{NewtonM}
V(r)  =  - G_N  \frac{M_1M_2}{r} 
\int_0^{\infty} ds ~(\delta(s) +  (\frac{4}{3} \rho_2(s) +  \rho_0(s)) {\rm e}^{-r\sqrt{s}})  \, .
\end{equation} 
or, equivalently, 
 \begin{equation} \label{NewtonM1}
V(r)  =  - G_N  \frac{M_1M_2}{r}\left( 1 + (\frac{4}{3} \sum_{s >0} \rho_2(s)  +  \sum_s \rho_0(s)) {\rm e}^{-r\sqrt{s}}\right ) \, .
\end{equation} 
In Eqs. (57) and (58) the contribution coming from the massless graviton is 
separated and normalized to the usual Newtonian potential,
 \begin{equation} \label{Newton} 
V_N(r)  =  - G_N \frac{M_1M_2}{r}  \, . 
\end{equation}   
If a theory in the deep IR domain flows to Einstein gravity, this 
contribution must be the dominant one in the IR domain.  
The spectral weights for $s>0$ are conveniently rescaled. 
The factor $\frac{4}{3}$ gives the relative Newtonian 
force between massive and massless spin-2 fields coupled 
to the same $T_{\mu\nu}$ with identical strengths. 
This difference is also a source of the so-called van Dam--Veltman--Zakharov discontinuity  \cite{vanDam:1970vg,Zakharov:1970cc}. 

 In general, the information about the
 departure from Einstein gravity is encoded in the spectral functions.  
  For example, the spectral function 
  $\rho_2(s) \, \propto  \, G_5 \, \frac{1}{\sqrt{s}}$ 
    gives a five-dimensional Newtonian potential \cite{Dvali:2006su} 
     \begin{equation} 
 V(r) \, \propto \, 
  - G_5 \frac{M_1M_2}{r^2} \,,    
\end{equation}
     with the five-dimensional Newton's constant $G_5$.

 The important point is that, owing to the positivity of the spectral functions, all additional contributions to Eq. (\ref{NewtonM1})
 have the same signs as the 
 Einsteinian one.  These contributions add up, 
 increasing the strength of gravity. 
 This means that by going beyond the Einstein level, gravity can only be made stronger in the UV domain and weaker in the IR domain.  
 
 This conclusion has far-reaching consequences.  In particular, it excludes the UV completion of gravity via asymptotic safety since the latter would demand that gravity in UV be weaker relative to 
 Einstein gravity.   In general, the  UV completion of gravity cannot be Wilsonian 
 \cite{Dvali:2010bf}.  The strength of gravity grows toward the UV domain until the 
 EFT hits its cutoff $\Lambda$. 
 At this scale the theory requires a UV completion. However, irrespective 
 of its nature,  at  sufficiently 
 high center-of-mass energies, the scattering process is 
 dominated by black hole production. 
  In this sense, for asymptotically high center-of-mass 
  energies, gravity is self-complete due to black holes \cite{Dvali:2010bf}.

Perhaps the simplest language for understanding this effect is the 
entropy count in a scattering process
\cite{Dvali:2020wqi}. Since a black hole 
carries the maximal microstate degeneracy, 
it must take up all possible final 
states formed in a scattering 
process in which the initial center-of-mass 
energy becomes localized within the corresponding 
gravitational radius. That is, up to $1/S$ accuracy, any out state 
has to match one of the microstates of a black hole. 

This feature is universal and is insensitive to 
  the UV-completing theory that operates above the scale $\Lambda$. Specifically, it is fully
  shared by string theory, for which $\Lambda$ is given by the string scale \footnote{ In pure Einstein gravity near the Planck mass, the 
scattering dynamics is not well understood, owing to the issues  of the strong coupling.  Moreover, within a weakly coupled string theory, a new window of energies 
opens up in which the scattering is dominated by string resonances.  For example, at a zero impact parameter, 
the window opens up above the string scale, which 
at weak string coupling is below the Planck scale. 
The important point, however, is that, for any fixed impact parameter, this window is 
always finite and, at sufficiently high center-of-mass energies, 
the scattering is unitarized by black holes. The upper edge of the window is set by the condition  that the gravitational radius 
corresponding to the center-of-mass energy exceeds the string scale as well as the impact parameter.   Therefore, the non-Wilsonian nature 
of UV completion is an asymptotic statement that holds equally in string theory.  This has been backed up by the explicit calculations of multiparticle amplitudes in string theory; see \cite{Dvali:2014ila,Addazi:2016ksu}.}.

 This can be the right moment for commenting about the possible role of black holes for addressing the 
  nongravitational strong-coupling 
  effects of the standard model in the UV domain. 
  It is well known that in the absence of gravity the perturbative 
  standard model is not a UV-complete
  theory. This is due to the Landau poles coming from quartic Higgs and hypercharge interactions. One could expect gravity
  to make these problems irrelevant since the corresponding scales are much above $M_P$. 
  That is, to probe the physics of the Landau pole, one needs to perform an
  experiment at distances much shorter 
  than the Planck length $M_P^{-1}$. This requires scattering processes with momentum transfer among particles $\gg M_P$.  However, black holes make such processes impossible.  
  Putting it in more conventional terms, 
  one hits the gravitational strong coupling 
  long before encountering a Landau pole. 
 This is also one reason why we
 do not include the Landau pole physics in our 
 discussion of the hierarchy problem, which 
 instead is fully focused on gravity. 
 We assume that such scales are completely ``blurred'' by gravitational physics, particularly by black holes. 
 That said, by no means do we downplay 
 the importance of understanding 
 of the effects of nongravitational UV strong-coupling scales in the consistent embedding of the standard model in gravity.  \subsection{Black holes and species} 
 
Black holes represent powerful tools for
censoring deviations from Einstein's gravity. The reason is that 
in the semiclassical limit of the theory, the certain properties of black holes are understood exactly. This implies that 
within the validity of  the EFT description, the 
deviations from such properties must be small. 
Whenever this is not the case, we can be certain  
 that the EFT description is invalidated.  
  Using this criterion, we can establish the boundary of
EFT validity as the region of the parameter space for which 
  the corrections to semiclassical quantities become order 1. 
   The corresponding scale determines $\Lambda$.

An example of a powerful constraint provided by black holes, put forward in \cite{Dvali:2007hz} and studied in more detail in \cite{Dvali:2007wp,Dvali:2008ec,Dvali:2010vm,Dvali:2008fd,Dvali:2020wqi,Dvali:2009ks,Dvali:2012uq}, is the following absolute upper bound on the scale $\Lambda$ imposed in terms of the  
 number of particle species $N$,   
   \begin{equation} \label{Mstar} 
 \Lambda  =   \frac{M_P}{\sqrt{N}} \,.
    \end{equation}  
  Equation~(\ref{Mstar}) is written in four space-time dimensions.     
   Therefore, in $d$ space-time dimensions, the 
   cutoff reads 
   \begin{equation} \label{MstarD} 
  \Lambda  =   \frac{M_{(d)}}{N_{(d)}^{\frac{1}{d-2}}} \,, 
    \end{equation}       
    where $M_{(d)}$ is a $d$-dimensional Planck mass
    and $N_{(d)}$ is the number 
    of $d$-dimensional particle species in the 
   theory.  
     
   This bound is nonperturbative and cannot be removed by 
   any resummation.   
  One can arrive at it in several alternative ways. 
  Therefore,  the bound in Eq. (\ref{Mstar}) can be given 
 several different physical meanings. 
  We first recount the two physical arguments of Refs.~\cite{Dvali:2007hz,Dvali:2007wp}.  More nonperturbative evidence supporting Eq. (\ref{Mstar}) emerges later.

 The first argument is based on the black hole evaporation. 
Within the validity of semiclassical gravity, a black hole
of mass $M$ and radius $R = M/M_P^2$ emits a thermal Hawking radiation
of temperature $T = 1/R = M_P^2/M$ \cite{Hawking:1975vcx}.
 Because of its thermal nature  
and the universality of gravitational interaction, 
the Hawking radiation is democratic in 
all particle species. 
 For this reason the mass of a black hole changes in time according to the 
 following Stefan-Boltzmann law, 
\begin{equation}\label{SB}
    \dot{M} \, = \, -\, N  \,T^2 \,. 
\end{equation}      
 Using the relation between the mass and the temperature, we can rewrite Eq. (63) in the following form: 
 \begin{equation}\label{nonT}
    \frac{\dot{T}}{T^2} \, = \,  N \, \frac{T^2}{M_P^2} \,. 
\end{equation}      
 Equation (64) is highly instructive. The left-hand side of the equation 
 represents a measure of the departure of the system from both semiclassicality and thermality. That is, 
 within the validity of the semiclassical treatment, 
 this quantity must be less than 1. 
 
  This puts a universal  
 upper bound on a temperature of a semiclassical black hole,  
 \begin{equation} \label{Tstar} 
  T_*  =   \frac{M_P}{\sqrt{N}} \,.  
    \end{equation}  
    This maximal temperature marks the gravitational cutoff of the 
low-energy theory in Eq. (\ref{Mstar}). An extrapolation of the 
semiclassical regime above this scale would lead us into an obvious  
inconsistency. In particular, a black hole of 
temperature $T\gg T_*$ would lose energy faster than its own inverse temperature.   Note that it would radiate its entire mass within
the time $\Delta t <  1/T \sim R$. This is absurd.
Under no circumstances can such a black hole be 
 treated semiclassically.

Alternatively, we can arrive at the bound in Eq. (\ref{Mstar}) by considering a maximal 
possible Gibbons-Hawking 
temperature of a de Sitter--like state in a theory with  
$N$ species.   
Since the pioneering work by Gibbons and Hawking \cite{Gibbons:1977mu}, it has been well known 
that a de Sitter--like universe (such as an inflationary universe) is constantly creating particles with a 
 thermal-like spectrum of temperature $T_{GH} = H$. 
 Here $H$ is the Hubble parameter, which is related to the de Sitter curvature (Hubble) radius as $H = 1/R$.  
 The value of 
 $H$ is determined by the energy density $V$ as $H^2 \sim V/M_P^2$.   In inflation $V$ is dominated by the potential energy density of the inflaton field. 
 
Like the Hawking radiation of a black hole, 
within the validity of semiclassical gravity, 
Gibbons-Hawking radiation is nearly thermal. 
Its energy density is given by 
 \begin{equation} \label{Maxdensity} 
  \rho_{GH}  \, = \,   N \, T_{GH}^4 \,.  
    \end{equation}  
  We can verify that, for a temperature $T_{GH}  \gg T_*$,
  where $T_*$ is given by Eq. (\ref{Tstar}), this expression would exceed the energy density $V$ of the de Sitter state. However, this is impossible.
 Therefore, the Hubble scale is bounded as  
         \begin{equation} \label{BoundH} 
  H \leqslant \frac{M_P}{\sqrt{N}} \,  \,.
    \end{equation}   
Note that in the opposite case, the Hubble patch would convert an order-1 fraction of its entire energy into the Gibbons-Hawking radiation in less than one Hubble time, $\Delta t \sim 1/H$.  
 This would be an obvious inconsistency that proves the bound in Eq.
 (\ref{BoundH}).  
 Thus,  as with the temperature of a black hole in Eq. (\ref{Tstar}), 
 $T_{GH}$ is bounded by the scale  
 $\Lambda$ given by Eq. (\ref{Mstar}).

  The bound in Eq. (\ref{Mstar}) has also been derived 
  \cite{Dvali:2008ec,Dvali:2008jb,Brustein:2009ex,Palti:2019pca,Dvali:2020wqi}
  from the requirement 
  that a black hole should not exceed 
  the maximal capacity of information storage and processing.  In particular, the species entropy should not 
  exceed the standard Bekenstein-Hawking entropy \cite{Bekenstein:1973ur} of a black hole.

 More evidence for Eq. (\ref{Mstar}) is coming from the unitarity of multiparticle scattering \cite{Dvali:2020wqi}. Namely, a good indicator is a process 
in which two initial gravitons produce $n$ particles in the final state. 
  Since the particles can belong to $N$ different species,
  the final state has a microstate entropy, the species entropy.   
 This enhances the transition rate.
 For $n \sim N$,  the cross section saturates unitarity for the momentum-transfer $q \sim M_P/\sqrt{N}$. 
 Hence, the scale in Eq. (\ref{Mstar}) sets the cutoff of the theory.

 Note that an indication toward Eq. (\ref{Mstar})  
 can already be found  at the level of perturbative arguments, 
 such as corrections from the species loops to the graviton kinetic term; see \cite{Dvali:2001gx,Veneziano:2001ah}.
 However, we rely here on nonperturbative ones enforced by black holes \cite{Dvali:2007hz}, as they cannot be avoided either by cancellations or by resummations of the perturbation series.   In this light  we adopt the species scale in Eq. (\ref{Mstar}) as an absolute upper bound on the cutoff.    \section{Gravity and the Hierarchy Problem} 
\label{gravhier}
  
In Sec.~\ref{whatgrav} we argued that, owing to the very
nature of gravity, 
in our current understanding 
of  EFT,  the quadratic sensitivity of the Higgs mass to 
$\Lambda$ is unavoidable.   
 When this conclusion is reached, the fundamental role is played by black holes, which are necessary attributes for any theory propagating a 
 massless graviton.

Some accidental cancellations 
cannot be excluded. By \textit{accidental} one means 
the cancellations that have no visible 
justification within the low-energy EFT in the form of 
some consistency requirement, such as the anomaly 
cancellation.

As we later discuss, there is  a consistency condition for the cancellation of the vacuum energy. This justification comes from the  $S$ matrix. 
In contrast, we currently possess no analogous criterion for the
cancellation of the Higgs mass. 
   
   Given where we are at present, the 
   taming of UV sensitivity of the Higgs mass requires  
 a mechanism.  The known mechanisms 
 can be grouped into two broad 
 categories, with the criterion being whether or not 
 they require the existence of stabilizing physics beyond the standard model at low energies, not far from $m_H$.

  The category that does not rely 
  on  a new low-energy physics includes the following 
  approaches: 
  (1) the idea of the anthropic selection \cite{Carr:1979sg,Weinberg:1987dv,Vilenkin:1994ua}
  applied to the Higgs mass \cite{Agrawal:1997gf} 
 and (2) the idea  of a cosmological relaxation of 
 the Higgs mass \cite{attractor,att1}. 
  We postpone their discussion until later.

   Here we explore the second category that 
eliminates the UV sensitivity of the Higgs mass 
by means of  new physics at low energies.  
    Our goal is not to promote a particular solution but to 
    bring across the message of its necessity.   
  We thereby limit ourselves by setting the general directions, 
      not necessarily maintaining the historic order.    \subsection{Low \texorpdfstring{$\Lambda$}{Λ}}

   Since the origin of the hierarchy problem is 
    gravitational, a natural expectation would be that it is 
    also resolved by gravity.  The idea is that gravity lowers $\Lambda$ toward the energies close to $m_H$.      
     This defines the first line of reasoning. 
     
    The spectral representation of the 
    graviton-graviton correlator in Eq.  (\ref{spectral}) 
    unambiguously tells us how this can happen:
      new  spin-2 poles must appear that speed up the running of the 
 gravitational coupling toward the UV domain.    For addressing the hierarchy problem, $\alpha_G(q)$ must become strong at a scale $\Lambda$ that is not far from its current experimental lower bound, 
\begin{equation}
    \Lambda \,  \gtrsim 10~ {\rm TeV} \,. 
    \label{LHC1}
\end{equation}
The bound in Eq. (68) is universal and comes from non-observation of strong quantum gravity effects such as black hole or string resonances  
at LHC experiments \cite{ATLAS:2021kxv,CMS:2021far}.

  Note that  the black hole species bound in Eq. (\ref{Mstar}) imposes  a universal constraint on the number of poles.  
    Indeed, this bound implies 
 that in any theory of gravity with macroscopic black holes, the number of poles $n_{poles}$ with 
 $s < \Lambda^2$ is limited by 
 \begin{equation} \label{npoles} 
 n_{poles} \,  \leqslant \,  \frac{M_P^2}{\Lambda^2}\,.
 \end{equation}    
  From a black hole perspective,  the constraint in Eq. (69) 
  has a clear physical meaning. Indeed, owing 
  to universality of the graviton coupling, each pole 
  participates in the black hole evaporation process as an 
  independent species.  Hence, according to Eq. 
  (\ref{Mstar}),  their number is bounded
  by Eq. (\ref{npoles}).

    There is an experimental upper bound 
    on the Compton wavelength of any $s > 0$  
 pole coupled with the strength of $G_N$,  
 which comes from the tabletop tests of Newton's law.
  The current upper bound reads~\cite{ParticleDataGroup:2022pth,Lee:2020zjt,Adelberger:2009zz,Tan:2016vwu} 
\begin{equation}
    \frac{1}{\sqrt{s}} \, \lesssim \,  30 \,  \mu  \, {\rm m} \,. 
    \label{PPP}
\end{equation}
  
   Other characteristics of the poles, 
   such  as their distribution on the complex plane, is 
   theory dependent.  For illustrative purposes we provide examples of two extreme, opposite  proposals.    \subsubsection{Large extra dimensions}

    The original proposal that addresses the hierarchy problem    
   by lowering $\Lambda$ is the Arkani-Hamed--Dimopoulos--Dvali (ADD) model \cite{Arkani-Hamed:1998jmv,Arkani-Hamed:1998sfv,Antoniadis:1998ig}. In that theory the poles of the spectral representation in Eq. (\ref{spectral}) acquire a geometric meaning: they correspond to a tower of Kaluza-Klein excitations for a high-dimensional 
  graviton.  
  
   In general, from four-dimensional perspective,   
   the $4+d$ - dimensional gravity corresponds to  
 a particular case of the  general formula [Eq. (\ref{spectral})] with   the spin-2 spectral function of the following form: 
      \begin{equation} \label{Dspectral}
 \rho_2(s) =   V_d s^{\frac{d}{2} -1} \,,
\end{equation} 
 where $V_d$ is the volume of extra $d$-dimensional space.
Note that the infinite-volume limit must be understood as the 
following double-scaling limit,  
\begin{eqnarray}  \label{DLimit}
&&G_N  \rightarrow 0,~ V_d \rightarrow \infty,~ \nonumber  \\
 && G_{(4+d)} \equiv (G_N V_d) = {\rm fixed} \,,
\end{eqnarray}
  where the quantity $G_{(4+d)}$, which is kept 
  finite, represents the $4+d$ - dimensional  Newton's constant. 
  Simultaneously, it defined the Planck 
  scale of the $(4+d)$-dimensional theory $M_{(4+d)}$ 
  as   
         \begin{equation} \label{DPlanck}
  G_{(4+d)} = \frac{1}{M_{(4+d)}^{2+d}} \,.  
\end{equation} 
  
   When inserting Eq.  (\ref{Dspectral}) 
into Eq.  (\ref{NewtonM}),  
 we see 
that we have reproduced the $4+d$ - dimensional Newton's 
law,  
     \begin{equation} \label{NewtonD}
V(r)  =  - G_{(4+d)}  \frac{M_1M_2}{r^{1+d}} \,. 
\end{equation} 
  In $(4+d)$-dimensional gravity, the role 
  of the cutoff $\Lambda$ is taken up 
  by the fundamental Planck mass,  $\Lambda = M_{(4+d)}$. 
  Therefore,  the parameter $M_{(4+d)}$  automatically falls under the universal experimental constraint 
  in Eq.~(\ref{LHC1}).   
   
  Everything we said about the UV sensitivity of the Higgs 
  mass  and the role of black holes in it applies 
  in $4+d$ dimensions with the replacement 
  of $M_P \rightarrow  M_{(4+d)}$. 
   In particular, the masses of elementary particles are 
   bounded from above by $M_{(4+d)}$.  Elementary objects heavier than $M_{(4+d)}$ are black holes. \\
  
   The ADD scenario addresses the hierarchy problem 
   by introducing  the idea  that we live in a
  $4+d$-dimensional Universe with the fundamental scale 
   $M_{(4+d)}$ around a few tera-electron-volts.  
    To not contradict the observations, 
    the volume $V_d$ must be finite. However, 
   the current experimental bounds in Eq. (\ref{PPP})
   allow it to be sufficiently large for lowering
    $M_{(4+d)}$ to the desired value.

  That is, the  ADD scenario represents a version of a
  $4+d$-dimensional theory in which $V_d$ is finite 
  but sufficiently large.  In other words, the double-scaling limit in Eq. 
 (\ref{DLimit})  is not exact but represents a good approximation  at distances less than the compactification radius. 
 
    The relation between 
 four-dimensional and high-dimensional Planck masses, 
         \begin{equation} \label{Plancks}
  M_{(4+d)}^{2+d} V_d  = M_P^2 \, ,  
\end{equation} 
  fixes the volume as 
          \begin{equation} \label{V32}
  M_{(4+d)}^d V_d  \sim 10^{32}\, .  
\end{equation}  
 
 Owing to a finite volume, the continuum of poles becomes a discretuum corresponding to the masses of Kaluza-Klein (KK)
  modes, $s = m^2_{\vec{k}}$. 
   For example, for compactification on a $d$-dimensional torus 
   of radii, $R_1,...,R_d$, these can be labeled with a set of integers represented as the $d$-dimensional vector  $\vec{k}= (k_1, \dots , k_d)$ and are given as
\begin{equation}
    m_{\vec{k}} \, = \, \sqrt{\frac{k_1^2}{R_1^2} + \dots + \frac{k_d^2}{R_d^2}} \,.
    \label{masssplitting}
\end{equation}

 Since the radii are much larger than the cutoff length, 
 for the purpose of UV physics, the continuum is a good approximation.  
  For example, when one takes all radii to be equal to $R$ at a separation $r \ll R$, Newton's law changes into 
\begin{equation}
  \frac{1}{M_P^2}\frac{1}{r}   \, ~ \,  \rightarrow \, ~ \,  \frac{1}{M_{(4+d)}^{2+d}}\frac{1}{r^{1+d}} \,. 
    \label{NewtonD1}
\end{equation}
This modification can be understood as the result of the exchange of the KK tower of gravitons, 
\begin{equation}
 \lim_{R \rightarrow \infty}  \frac{1}{M_P^2} \sum_k \frac{e^{-m_kr}}{r}  \, = \,   \frac{1}{M_{(4+d)}^{2+d}}\frac{1}{r^{1+d}} \,, 
    \label{NewtonLimit}
\end{equation}
where masses of KK gravitons $m_k$ are given by Eq. (\ref{masssplitting}). 
Each graviton mediates a Yukawa interaction, and the summation over them gives a power-law high-dimensional Newtonian potential. 
 
   For this reason the radius of the largest extra dimension
 is subjected to  the universal bound in Eq. (\ref{PPP}) 
 coming from the  tabletop measurements of Newtonian force
 ~\cite{ParticleDataGroup:2022pth,Lee:2020zjt,Adelberger:2009zz,Tan:2016vwu}.  \subsubsection{Lowering \texorpdfstring{$\Lambda$}{Λ} by species}

  As noted in \cite{Dvali:2007hz}, Eq. (\ref{Plancks}) represents a particular case of the black hole relation in Eq. (\ref{Mstar}) between species and the cutoff scale.  This is because the quantity in Eq. (\ref{V32}) is equal to the number of KK species, 
            \begin{equation} \label{V32KK}
  N_{KK} \, = \,  M_{4+d}^d V_d \, .  
\end{equation}   
  Thus, the geometric effect of lowering $M_{(4+d)}$ 
 relative to $M_P$ via a dilution of the gravitational flux in extra dimensions admits an equivalent interpretation 
 in terms of its suppression by the number of particle species,
          \begin{equation} \label{Plancks1}
  M_{(4+d)} =  \frac{M_P}{\sqrt{N_{KK}}} \, .  
\end{equation} 
  \\
 
   Since Eq. (\ref{Mstar}) is universal
 and is independent of the existence of extra dimensions, one can abstract from the geometry and propose a more general solution to the hierarchy problem 
   by postulating the existence of $N \sim 10^{32}$ 
   particle species \cite{Dvali:2007hz}.

   The precise nature of species is not important. For instance, they can come from exact hidden copies of the standard model interacting with each other via gravity, as proposed in \cite{Dvali:2007hz} and further studied in \cite{Dvali:2007wp,Dvali:2009ne}.  In the most restrictive case, the copies can be related through a permutation symmetry. 
   
   Alternatively, they can emerge from some large gauge symmetry of the hidden sector.      
   Regardless, any theory with  $N \sim 10^{32}$ potentially addresses the hierarchy problem via  Eq. (\ref{Mstar}).
  By consistency of black hole physics,  any such theory
must deliver in the  correlator in Eq. 
(\ref{spectral})  the proper structure of  
 poles that takes the EFT of gravity out of its validity 
above the scale $\Lambda$ given by Eq. (\ref{Mstar}). 
 
  Note that the number of spin-2 poles 
 can be much lower than the total number 
 of species. In addition, they need not be organized in
 any smooth geometric structure. 
   What matters is their cumulative contribution, which 
  must make  the quantum gravitational effects significant at the scale $\Lambda$.   
   
   In general, in addition to the two universal constraints, Eqs. 
   (\ref{LHC1}) and (\ref{PPP}), each particular 
    theory will be subjected to more specific 
 model-dependent constraints. 
  There is a  list of 
 relatively standard cosmological and 
 astrophysical constraints, such as the restrictions from  
 big bang nucleosynthesis, star cooling, and other observations.  
   In the context of ADD, these constraints were addressed in \cite{Arkani-Hamed:1998sfv} and in a number of subsequent papers. 
   
    The analogous studies have been performed for 
   the theory with many copies of the standard model \cite{Dvali:2009ne}. 
 Various implications of this scenario \cite{Dvali:2009fw,Kovalenko:2010ti,delRio:2018vrj,Cohen:2018cnq,Dvali:2019ewm,Ettengruber:2022pxf,Baker:2022rkn,Ettengruber:2023tac,Easa:2022vcw,Zander:2023jcu,Ettengruber:2024fcq} and its modifications \cite{Arkani-Hamed:2016rle} have been discussed in the literature.   \subsection{Stabilization at scales \texorpdfstring{$\ll \Lambda$}{≪ Λ}} 

    An alternative  class of approaches to the hierarchy problem is the one based on stabilization at the scale 
    well below the actual gravitational cutoff.
    The famous examples are provided by the technicolor \cite{Weinberg:1975gm,Susskind:1978ms} or the low-energy supersymmetry.  In both cases there is a low-energy symmetry reason for cancellations of the divergences in the Higgs mass and a new physics enters the game around the stabilization scale.

    A somewhat special position is held by the Randall-Sundrum (RS)
    scenario \cite{RS}, which carries the ingredients of both 
    categories. In this scenario the stabilization of the Higgs 
    mass around the scale $\Lambda \ll M_P$ is achieved due to 
    strongly coupled spin-2 poles at $\sqrt{s} \sim \Lambda$. 
   These poles represent the KK excitations of graviton 
   in a warped extra dimension.        
   In this sense this scenario can be attributed to the category   
   of a low gravity cutoff.  
      
   However, the same  KK gravitons can alternatively be described as technicolor-type resonances. In this sense the 
    RS approach can be considered the realization 
of the idea of technicolor.
In either case the RS scenario relies on the existence of 
a new low-energy physics for the stabilization of the Higgs mass.

   Our goal is not to give preference to any of the aforementioned  approaches or to several variations that are not reviewed here. 
    The important thing is to unify all the aforementioned approaches
   in the same universality class according  to an important 
 common feature: the existence of new stabilizing physics at low energies that should become accessible at particle colliders achievable by our civilization within the near future. In Sec.~\ref{nolow} we discuss the approaches that defy this property.   \section{Hierarchy without New Low-Energy Physics?}  
\label{nolow}
 
  In Sec.~\ref{gravhier} we considered   
approaches to the hierarchy problem that imply the 
existence of new stabilizing physics not far
from $m_H$. 
   We now review approaches that 
 avoid this feature.

   In this category there are two entries.
\begin{enumerate}[label=(\arabic*)]
\item Anthropic selection \cite{Agrawal:1997gf}.
\item Cosmological relaxation of the Higgs 
 mass \cite{attractor,att1}.
\end{enumerate}
 
  These approaches, although 
 based on fundamentally distinct concepts, include 
 the following common ingredients. \begin{itemize}
  \item  \textit{The plentitude}. Many vacua  with different values of a target physical parameter such as the Higgs mass or the vacuum energy.
  \item \textit{An actualization mechanism}. A dynamics that 
  makes the materialization of the distinct vacua possible 
  during the cosmological history of the Universe.  
  \item \textit{A selection mechanism}. A mechanism that justifies the realization of an observed value of the target parameter in the present Universe. 
  
\end{itemize}

 The anthropic selection and the cosmological relaxation of the Higgs 
 mass share the first two ingredients but fundamentally differ
 regarding the third one.  We therefore review them separately.  \subsection{Anthropic selection} 

The possibility of an anthropic selection \cite{Carr:1979sg,Vilenkin:1994ua}
  of the Higgs mass was 
suggested by Agrawal et al.
\cite{Agrawal:1997gf}, who generalized the reasoning 
originally applied by Weinberg \cite{Weinberg:1987dv}
 to the cosmological constant. 
Various implementations of this idea have been discussed in the 
literature \cite{Arkani-Hamed:2005zuc}. 
 We do not enter into the details of model building
 but instead  focus  on general necessary ingredients of the approach. 
 
 The first ingredient is that a theory must possess a plentitude of vacua with different values of the Higgs mass. 
   The second ingredient is that it must provide a mechanism for actualizing these values in different parts of the Universe. 
   
The generic mechanism of actualization is the eternal inflation \cite{eternalV,eternalL}. The scenario is the following. 
 The quantum excursions of the inflaton field explore the plentitude of vacua. If the inflation is eternal, all values available in the theory 
 get scanned. 
The requirement of eternal inflation puts constraints 
on the scalar potential landscape of the theory.
Whether the fundamental theory of gravity can tolerate such a landscape is a separate matter.

The third key  concept of the anthropic approach is that the observed value of the Higgs mass (likely in combination with some other parameters) is crucial for the existence of human observers.  This observer dependence makes the anthropic
approach controversial. The goal here is not to enter in this controversy. Our point of view is that the anthropic explanation must 
 be taken seriously, under the condition that the fundamental theory is able to provide the
 plentitude of $m_H$ as well as the actualization mechanism. 
 
   As we later argue, the problem with the anthropic selection 
   is \cite{Dvali:2021kxt} that the known mechanism of actualization  via the eternal inflation is incompatible with certain 
 fundamental principles of quantum gravity,  
 such as the existence of the $S$ matrix \cite{Dvali:2020etd}. 
 The reason for this is that in any eternally inflating universe, neither a globally defined time nor a complete set of asymptotic in and out states  exists. 
 This problem is fully shared by the approach of 
 the cosmological relaxation of the Higgs mass. 
  We discuss this scenario next.   \subsection{Cosmological relaxation of Higgs mass}

 The mechanism involving cosmological relaxation of the Higgs mass was introduced in \cite{attractor} and was refined in subsequent papers \cite{att1,att3,att2,att7a,att6,att5,att4,att11,att10,att12,att14,Fowlie:2016jlx,att7,att9,att8,att15,att13,att16,att17,Giudice:2019iwl,att18,Lee:2019efp,TitoDAgnolo:2021nhd}. 
In reviewing this class of theories,  we closely follow \cite{GiaRelax}.

 In this framework the selection of the 
 weak scale is not anthropic. However, the actualization mechanism is similar.  During a long period of inflation, the values of the parameters are scanned.  

The crucial ingredient is that the 
 Higgs mass acts as a control parameter for the scanning process. 
The scanning stops via 
a certain backpropagation mechanism when the Higgs mass  reaches a desired value \cite{attractor,att1}.  This value 
acts as an attractor point for the cosmological relaxation of 
the Higgs mass. 
The driving force of the cosmic evolution 
toward the attractor is the number density of vacua, which diverges in the neighborhood of the attractor point. 

 In this way, after a sufficiently long period of cosmic inflation, 
 the actualized values of the Higgs mass in different 
inflationary domains  statistically converge toward the attractor value.  This value is stable
 with respect to quantum corrections since 
it is determined by non-UV-sensitive 
parameters of the standard model such as the QCD scale.  
 We now review this approach.      \subsubsection{Naturalness of plentitude}  
  
 There are cases in which the concept of naturalness can be defined precisely. One is the ``old'' naturalness in the sense of Ref.~\cite{tHooft:1979rat}.  According to this definition, a value $\Phi_*$ of a 
 physical quantity $\Phi$ is natural if this value corresponds to an enhanced 
 symmetry point,
\begin{equation} \label{thooft} 
  \Phi \rightarrow \Phi_*  \, ~~ = ~{\rm enhanced~symmetry}  \, :
 \end{equation}
 This concept is  extremely well known and is sometimes referred to as 
 \textit{technical naturalness}. This is because radiative corrections are controlled by symmetries, at least in the absence of anomalies.  
 
  The application of this  notion of naturalness to the hierarchy problem leads us to postulate a new symmetry that protects
 the Higgs mass against quantum corrections. A well-known example
 of this sort is provided by low-energy supersymmetry.  In this context the  naturalness \textit{\`a la} 't Hooft applied to the solution of the hierarchy problem prompts a search for new 
 physics at LHC in the form of the superpartners of the standard model particles.

 The attractor mechanism of cosmic relaxation of the Higgs mass
 \cite{attractor,att1} introduces a much different concept 
 of naturalness.
  This naturalness can be defined as enhanced entropy of the vacuum.   
  That is, a value $\Phi_*$ of a 
  physical quantity $\Phi$ is natural if the theory contains 
  a sharply enhanced number $n_V$ of vacua with $\Phi = \Phi_*$. 
  In such a case, we can define the vacuum entropy  as 
  \begin{equation}\label{VE}  
  S_V  \equiv 
  \ln(n_V)\, .  
  \end{equation}
  Thus, the natural value $\Phi_*$ corresponds 
  to the enhanced vacuum entropy point.  
 In short,
 \begin{equation} \label{ENature} 
  \Phi \rightarrow \Phi_*  \, ~~ = ~{\rm Enhanced~Entropy} \, . 
 \end{equation}
   The essence of the naturalness defined in this way is intuitively clear. 
   After all, the systems that we observe in everyday life either already exist in their maximal entropy states or evolve toward them. 
   Therefore, if we succeed in constructing a theory in which the 
 vacuum with a small weak-scale-to-Planck-scale ratio has a maximal entropy, it would be natural to find ourselves in such a vacuum sector.   
  
  However, two elements must be distinguished. 
  First, the theory must possess 
  such an enhanced entropy vacuum. Second, there must be a cosmological mechanism that allows us to populate it. In the original construction \cite{attractor}, the latter was achieved via the cosmological relaxation of the Higgs mass during the eternal inflation. 
  In the process of this relaxation, the Higgs mass acts as a feedback control parameter dictating to which vacuum 
  the cosmic evolution must converge.  That is, the Higgs mass is dynamically promoted  into a 
self-controlling stochastic variable.

 A  novel and potentially puzzling feature of the aforementioned scenario is that the hierarchy 
 is made natural thanks to new physics that can be arbitrarily heavier than the weak interaction scale.  A legitimate question pertains to how this story is reconciled 
 with the effective field theoretic notion of Wilsonian decoupling.  
  Before making this clear, we summarize the essence of the solution.     \subsubsection{Back-control mechanism}
    
   Since all the subsequent scenarios are based on the same general idea and mechanism, we illustrate the point by closely following the original construction of Refs.~\cite{attractor,att1}.  
  The advantage of this version is that it offers a maximal hierarchy. 
  That is, the scale of new physics $M$ can naturally be pushed all the way to $M_P$.  \\
    
    The model incorporates the following two aspects. 
    \begin{enumerate}[label=(\arabic*)]
  \item \textit{Statics}.  The vacuum with the hierarchically small Higgs VEV represents an infinite entropy  point in the space of vacua.  

  \item \textit{Dynamics}.  By cosmological evolution due to eternal inflation, 
  the Universe is driven toward this infinite entropy point.  

\end{enumerate}    In this way the desired vacuum with a strong hierarchy between the 
   weak and Planck scales becomes a dynamical attractor point of  the cosmic evolution. 
    The mechanism is realized using the following three ingredients. 
 
  \begin{enumerate}[label=(\arabic*)]
     
    \item A scalar $\Phi$ that  represents  a prototype of the standard model Higgs
    (for simplicity we take it as real). 
   \item A massless 3-form field  $C_{\alpha\beta\gamma}$ 
    with corresponding 4-form  field strength 
    $F_{\alpha\beta\gamma\delta} \equiv 
    \partial_{[\alpha} C_{\beta\gamma\delta]}$  
   and its Hodge-dual scalar, $F \equiv \epsilon^{\alpha\beta\gamma\delta}F_{\alpha\beta\gamma\delta}$.

 \item   
    A 2-brane that is sourcing $F$. The strength of the source, i.e., the 2-brane charge $Q(\Phi)$,   is controlled by $\Phi$.
 Alternatively, the 2-brane can be replaced by an axionlike field
    $a$.  Both ingredients of Refs.~\cite{attractor,att1} were taken from an earlier work \cite{DV}.    \end{enumerate}

    The three entities control each other in the following way. 
   The VEV of the Higgs field $\Phi$ in each vacuum depends on $F$.   
 Since $F$ is sourced by a 2-brane, we can move to a different vacuum provided we cross the 2-brane that separates the two vacua. 
 During this move $F$ experiences a jump given by 
 \begin{equation}\label{jump}
 \Delta F = Q(\Phi) \,.  
 \end{equation} 
 This  jump triggers the respective change of the
Higgs VEV $\Delta \Phi$.  
 In this way the  $\Phi$ dependence of the brane charge $Q(\Phi)$ back controls the subsequent variation of the Higgs VEV. That is, if we decide to move 
 to a third vacuum, the new step now will be given by 
 $\Delta F = Q(\Phi + \Delta \Phi)$.    
Thus, the magnitude of the jump $\Delta F$ decreases in the direction in which $|Q(\Phi)|$ decreases.  It is clear that if for some value of the Higgs VEV $\Phi_*$
 we have $Q(\Phi_*) = 0$, then  
  reaching the point $\Phi_*$ requires an infinite number of jumps. 
  Thus, the vacuum $\Phi_*$ is separated from any 
 infinitesimally close value 
  $\Phi \neq \Phi_*$ by an infinite  number of vacuum states.  
  That is, the vacuum $\Phi_*$ exhibits an infinite degeneracy and an infinite entropy. 
  
  To make this more explicit, consider the following Lagrangian \cite{attractor}:        
   \begin{eqnarray}   \label{L1} 
      L &=&   (\partial_{\mu} \Phi)^2\,  +\,  F^2 + \,   \\ \nonumber
    && + \, \left ({F^2 \over M^2}  - m^2\right ) \Phi^2 \,  - \, {\lambda \over 2}\Phi^4  -\\ \nonumber
    &&\, - \,  J^{\mu\nu\alpha}_T C_{\mu\nu\alpha} \,, 
    \end{eqnarray}  
 where $M$ is a cutoff and $m$ parametrizes all possible contributions 
 to the Higgs mass in the absence of $F$.  Since 
 we want to solve the hierarchy problem, we assume 
 that $m$ is naturally of the order of the cutoff $M$. We then show 
 that in the attractor vacuum the effective Higgs mass will be almost cancelled 
 by the contribution coming from $F$. 
 In Eq. (\ref{L1})  a simple coupling between the Higgs field and $F$ has been chosen. The mechanism is universal 
 and works for a generic form of $F$ dependence.   
  The quantity $J^{\mu\nu\alpha}_T$ stands for  the transverse part of the following
 2-brane current: 
  \begin{equation} \label{current}
  J^{\mu\nu\alpha}\equiv Q(\Phi)\int d^3\xi  \delta(x-Y(\xi))
  {\partial Y^{\mu} \over \partial \xi^a} {\partial Y^{\nu} \over \partial \xi^b}{\partial Y^{\alpha} \over \partial \xi^c} \epsilon^{abc} \, ,
 \end{equation} 
 where $\xi^{a} \,~(a =0$, 1, or 2) are the brane world-volume coordinates  
 and $Y^{\mu} \, ~(\mu=0$, 1, 2, or 3) are the embedding coordinates 
 that parametrize the 2-brane history from the point of view of 
 $3+1$-dimensional space-time with coordinates $x^{\mu}$.
 In Eqs. (86) and (87), the obvious combinatoric factors are assumed but not displayed for compactness.\\
  
Owing to sourcing of $F$, the brane separates domains with different values of the vacuum energy. This fact was used by Brown and Teitelboim~\cite{Brown:1987dd} for a neutralization of the cosmological constant via brane nucleation.
 The idea of Refs.~\cite{attractor,att1} was to use the analogous process for scanning the Higgs mass due to the coupling between $F$ and $\Phi$.  The difference from the cosmological constant is that the 
 scanning happens in a self-controlled  manner.

  The key point is that the effective charge of the brane $Q(\Phi)$ 
  depends on $\Phi$ in such a way that 
  $Q(\Phi_*)=0$. \footnote{Since $Q$ is not a constant, 
  3-form gauge invariance demands that $C$ is sourced by 
  the transverse part of the current in Eq. (\ref{current}). This is achieved by 
  integrating out a St\"uckelberg field as shown in \cite{att1}.} 
  
  For example, 
  \begin{equation} \label{Q}
  Q(\Phi) = \pm {1 \over M^{NK -2}} (\Phi^N - \Phi_*^N)^K  \, , 
  \end{equation} 
where $N$ and $K$ are positive integers and $M$ is a cutoff scale 
that can be arbitrarily high and all the way up to $M_P$.  
The quantity $\Phi_*$ is of the order of 100 GeV.

 In the formulation of Ref.~\cite{att1},  this value of $\Phi_*$ emerges as an interplay 
between the cutoff  $M$ (approximately the Planck mass) and the QCD condensate of the quarks. 
For the details of the construction, which 
is rather involved, see the original paper 
\footnote{For clarity we now sketch the main idea. The point is to make the brane charge also the function of the quark invariants, schematically, 
$Q(\Phi, \bar{\psi}\psi) \propto  (a\Phi^N - b(\bar{\psi}\psi)^{N'})^K$,
where $\psi$ are quark fields, and $N,N',K$ are integer numbers; and $a$ and $b$ 
are mass parameters of proper dimensionality set by the powers of the Planck mass.  As explained later in the text, the attractor point is $Q(\Phi_*)=0$. 
Without the quark fields, the point would be at $\Phi_*=0$. However, the quark condensate forms around the QCD scale, $\langle \bar{\psi}\psi \rangle \sim \Lambda_{QCD}^3 \ll M_P^3$. This is 
the source of the small shift of the attractor point. 
 With the proper choice of $N,N'$, and $K$, this creates an effective attractor point $Q(\Phi_*)=0$ at which $\Phi_*$ is hierarchically smaller than $M_P$.
 As mentioned, the model building is rather involved 
 and will not be discussed here.
 A detailed analysis was given in \cite{att1}. }.
For the present discussion, we take the value $\Phi_* \sim 100$GeV for granted.    
Note that this quantity is stable with respect to radiative corrections. 
 In a minimalistic sense, the choice is technically natural.

  The vacuum with a corresponding 
  Higgs VEV $\Phi_*$ is dynamically selected by the attractor mechanism as follows.    
 By minimizing the Higgs potential in Eq. (\ref{L1}),  the VEV of the 
 Higgs as a function of $F$ is given by 
 \begin{equation} \label{VEV}
   \Phi^2 = {1 \over \lambda} \left ( {F^2 \over M^2} - m^2 \right )\, .
     \end{equation}   
  We assume for definiteness that all parameters [and the rhs of the Eq. (89)]  are positive. 
 Once we move into a neighboring vacuum across the 2-brane, 
 $F$  changes via Eq. (\ref{jump}).
  The corresponding change of the Higgs VEV from Eq.  
  (\ref{VEV}) is 
 \begin{equation} \label{DVEV}
   \Phi \Delta \Phi = {1 \over \lambda} {F \over M^2}  Q(\Phi) \, .
    \end{equation}
    Since we are interested in the vacuum structure near the attractor point, 
  terms up to linear in $Q(\Phi)$ have been kept.   
 For definiteness we assume that we are approaching the attractor from above, meaning that 
 $\Phi$ and $F$ are decreasing and $Q(\Phi)$ is negative. 
 From there we can easily estimate the density of vacua in some small 
 neighborhood of the attractor point $\Phi_*$.  
 Since  near the attractor $Q(\Phi)$ is almost zero, the VEVs  
 $\Phi$ and $F$ are nearly frozen and their variations from vacuum to vacuum  are infinitesimal.  
   Thus, the number of  vacua within a finite  
   interval  between  $\Phi_0$
and  $\Phi_* + \epsilon$, where $|\Phi_0 - \Phi_*|  \gg \epsilon$, 
can be estimated as 
     \begin{equation}
  n_{V} \simeq  \lambda {M^{2} \over F_*}  \int^{\Phi_* + \epsilon}_{\Phi_0}
 {\Phi d \Phi \over Q(\Phi)} \,,
   \end{equation}
   where 
 \begin{equation} \label{Fstar} 
  F_* = M \sqrt{\lambda \Phi_*^2 + m^2} \,, 
  \end{equation} 
    is the value of $F$ for $\Phi = \Phi_*$. 
   Since near the attractor point $F$ remains uniformly large 
   ($\sim M^2$) and constant,  we moved it out of the integral.  

  For any finite interval $|\Phi_0 - \Phi_*|$, this expression diverges for $\epsilon \rightarrow 0$. 
  For example, taking  $Q(\Phi)$ as in Eq.  (\ref{Q}), 
    we obtain 
    the following form of the divergence of the number of vacua: 
    \begin{equation} \label{divergence} 
  n_V|_{\epsilon \rightarrow 0}  =   \begin{cases}
    c {1 \over (K-1) \epsilon^{K -1}} & \text{for}~ K> 1, \\
    c\ln 
      \left ({1 \over  \epsilon } \right )  & \text{for}~K=1, 
\end{cases}
  \end{equation} 
  where the constant coefficient is given as $c=\left ( {\lambda  M^{NK} \over F_* \Phi_*^{NK -K -1}N^K}  \right )$.     
 Note that in the limit $\epsilon \rightarrow 0$, the dependence on $\Phi_0$ drops out owing to the divergent number of vacua around the attractor point $\Phi_* $.    Thus, the attractor mechanism generates infinite 
  entropy vacuum with the Higgs VEV given by $\Phi_*$,  
  \begin{equation} \label{entropyVL}
  \lim_{\Phi \rightarrow \Phi_*}   S_V =  \infty \,.
    \end{equation}   
  
 Two comments are in order. First, do not be 
 frustrated by the notion infinite entropy.  The objects 
 of finite radius and mass cannot have an infinite entropy \cite{Bek} within a valid unitary field theory \cite{Dvali:2020wqi}. However, the vacua can. 
 
  Second, the attractor vacuum is clearly stable
 at zero temperature.  Namely, the existence of an infinite number of closely spaced vacua in the field space does not increase 
the decay probability.  In fact, the instability rate is negligible since the bubble nucleation gives transitions between neighboring vacua only. 
The difference between the energy densities of the neighboring vacua can be estimated as 
$\Delta {\mathcal E} \sim  Q(\Phi)F$.  Then, for the brane tension given by the cutoff scale $\sim M^3$, the Euclidean action of the bounce that describes tunneling is $S_E \sim M^6/Q(\Phi)^3$. This makes the transition around the attractor point  $\Phi_*$ essentially impossible at zero temperature. 

During inflation the story is far different. 
 As shown in \cite{attractor,att1}, the attractor vacuum is actualized by the mechanism of eternal inflation \cite{eternalV,eternalL}. 
 Indeed, during inflation the transition among different vacua take place 
 with a nonzero rate, regardless of the brane tension separating these vacua.
 If the brane tension is of the order of $M^3 \sim M_P^3$, the production rate of the bubbles is $\sim {\rm e}^{-\pi {M_P^2 \over H^2}}$, where $H$ is the inflationary Hubble parameter \cite{rate}. 
 Therefore, since inflation lasts eternally, the Universe has 
infinite time for exploring the entire vacuum landscape.  In this situation 
most of the Universe is expected to be driven toward 
the attractor vacuum owing to its infinite entropy.   

Finally, we make a technical remark.  Having an explicit 3-form field is not essential. As shown in \cite{attractor,att1}, we can resolve the brane as a domain wall of an axion-type field $a$ with a periodic potential $V(a)$, say, with periodicity $2\pi$. 
In this case the brane current becomes 
 \begin{equation} \label{resolve}
  J^{\mu\nu\alpha} \rightarrow  Q(\Phi)\epsilon^{\mu\nu\alpha\beta}\partial_{\beta}
  a \, .
 \end{equation}  
 Next, integrating out the 3-form results into a coupled Higgs-axion system. The  stationary points of it (at the leading order)   
 are determined by the following equations \cite{attractor,att1}: 
   \begin{eqnarray}   \label{EFF} 
    &&  \left (a^2 {Q(\Phi)^2 \over M^2} - m^2 \right ) = \lambda \Phi^2  \\ \nonumber
    &&  d_aV(a) + Q(\Phi)^2\, a =0 \,,  
    \end{eqnarray} 
  where for clarity the numerical factors have been rescaled properly and integration constant has 
been set to zero.   
The second equation in Eq. (96) gives the effective potential for the axion field. 
The noteworthy point about this potential is that it  becomes exactly periodic  asymptotically for
 \begin{eqnarray}   \label{LIM} 
     && \Phi \rightarrow \Phi_*   \\ \nonumber
    && a \rightarrow {M \over Q(\Phi_*)} \sqrt{ \lambda \Phi_*^2 + m^2} = \infty \,.  
    \end{eqnarray} 
 Equation (97) is a manifestation of infinite degeneracy 
of vacua with $\Phi  \rightarrow \Phi_*$. This version of relaxation 
was further adopted in several subsequent papers 
\cite{att4,att5,att10}.\footnote{Note that, as shown in \cite{DV}, in the absence of back-reaction on $\Phi$, the axion potential, obtained 
after integrating out the 3-form, would have a shape of a washboard  of the type used by Abbott \cite{abbot} for the relaxation of the cosmological constant. 
The level splitting 
that is proportional to $Q(\Phi)$ can be made naturally small by
symmetries of $\Phi$ \cite{DV}. 
However, with such a potential, the hierarchy problem would not be solved, since the Higgs mass would not act as a self-control parameter. 
This problem was solved in \cite{attractor,att1}. The crucial novelty is that $Q(\Phi)$ depends on the VEV of the Higgs field $\Phi$, which is back controlled via its coupling to $F$.}   

  At the end of this section, we make some comparative remarks about the scenario by Graham, Kaplan, and Rajendran 
\cite{att4}.  This scenario can in principle avoid the need for eternal inflation for the actualization of the required values of the Higgs mass. However, this is achieved at the expense of a much milder hierarchy between the cutoff and the weak scale. The first question is whether this feature can be retained for a hierarchy as large as that in Refs.~\cite{attractor,att1}.  Another important 
question is whether the eternal inflation can be avoided altogether. This is nontrivial since  the radiatively stable washboard-type potentials tend to give eternally inflating universes in general, 
irrespective of how fast the exit can be reached in a particular Hubble patch. 
 Settling these questions is important in the later discussion of the embedding of the 
 relaxation scenarios in framework of $S$-matrix gravity.    \subsection{Reconciling with decoupling} 
 
 One of the most fundamental concepts of effective field theory  is
Wilsonian decoupling:   high-energy physics must decouple from low-energy physics.  Misinterpretation of this concept may create a 
certain prejudice against the 
 possibility of dynamically solving the hierarchy problem 
 without the employment of new physics around TeV energies.

  Indeed, at first glance it is difficult to imagine a dynamical adjustment mechanism that eliminates the cutoff sensitivity of the Higgs mass and relaxes it to a value of the order of 100 GeV if the new degrees of freedom are as heavy as the Planck mass.  How does the cosmic attractor mechanism defy this intuition? \\
  
  The answer is simple: { \it eternity}. \\   The point is that even very-high-energy physics can have extremely important low-energy effects over sufficiently long timescales, especially 
in a cosmological context.   
  
   To understand this, it is sufficient  to recall the phenomenon of proton decay in grand unification. 
  Indeed,  in grand unified theories the exchanges of heavy particles mediate very-lowenergy processes such as proton decay.   Despite the fact that the corresponding effective high-dimensional operators 
are extremely suppressed,  they have vital effects over sufficiently 
long timescales and/or for high occupation numbers of particles. 
This is why experimental searches for proton decay
require large tanks of water. 
 However, to gather many samples, we need to employ some low-energy interactions
 with long-range correlations. In other words, a long waiting time and/or  a high occupation number  
 can overpower the  decoupling of heavy physics. 
  
  The vacuum relaxation mechanism for the Higgs mass \cite{attractor,att1}  works in a similar way.  Indeed, the physics that leads to the 
existence of the high entropy Higgs vacuum involves heavy degrees of freedom. 
  These are branes that have a tension given by the cutoff scale 
  $M$ or, equivalently,  an axion-type field of a high mass. 
 However, to solve the hierarchy problem we need to actualize 
 enormous number of vacua. This is like gathering large tanks of water.   
  To achieve this goal, a physics with long-range correlations is required. 
  There is indeed such a degree of freedom that 
  actualizes all possible vacuum states and in this way takes the effect of heavy physics down to low energies.  This degree of freedom is the
  massless graviton.  
  
   Indeed, a short-time effect of the heavy branes at low energies is absolutely negligible. 
  For example, a zero temperature observer 
 has no chance of reaching the attractor vacuum via brane nucleation.
  However, gravity, through the eternally lasting inflation, changes the story dramatically. 
 Although the hot big bang epoch of our observable Hubble patch is still relatively young, it was likely preceded by the inflationary era. 
 According to the concept of eternal inflation 
 \cite{eternalV,eternalL}, the latter era can last
 permanently because of the mechanism of self-reproduction.
 This requires a certain favorable shape of the scalar potential. 
 
  In such a scenario, 
 the Universe has an unlimited time to explore all possible vacuum 
 domains.  
  During eternal inflation the vacuum landscape is scanned due to permanent nucleation of the vacuum bubbles. Since the inflation is everlasting, the  Universe is inevitably driven to the attractor point owing to its infinite entropy. 
  
  In other words, it is the existence of the massless graviton that reconciles 
  the attractor solution to the hierarchy problem with the notion of 
  decoupling.  That is, gravity, thanks to inflation, is capable of driving the Universe toward  the highest entropy vacuum state. 
  In this sense the  actualization  of the attractor vacuum  via eternal inflation can be 
 spiritually compared with the formation of a black hole during a gravitational 
 collapse or in any other very-high-energy process.  There too 
 the system is driven toward a maximal entropy state that is represented 
 by a black hole. 
 
 The latter connection is deeper than what one may naïvely think.
 Indeed, to be able to form an arbitrarily large black hole, it is crucial for gravity to be both gapless and universally coupled.
 To put it differently, the equivalence principle makes Einstein gravity an universal actualizer. 
 That is, to actualize 
the black hole states of arbitrarily high entropy, the  graviton must be massless.  Likewise, the massless graviton is crucial for maintaining the eternally inflating Universe. The latter is necessary for actualizing the infinite entropy  Higgs vacuum that solves the hierarchy problem \cite{attractor,att1}.     
 Thus, in both cases the gaplessness and universality of gravity plays a crucial role in actualizing the states (either black holes or vacua) of maximal entropy.     \section{Constraints from the \texorpdfstring{$S$}{S}-Matrix Formulation}
\label{Smatrix}  
 
  The actualization mechanism via eternal inflation, which is 
  shared by the two discussed 
  approaches,  anthropic selection and cosmological relaxation,  
   is in conflict with the
  $S$-matrix formulation of quantum gravity \cite{Dvali:2020etd}. 
   The latter is the only currently existing formulation.
 In particular, the $S$-matrix formulation is intrinsic to string theory but  goes beyond.

  The $S$-matrix formulation severely restricts the potential energy landscape of quantum gravity \cite{Dvali:2020etd}. In particular, it excludes local and global de Sitter minima, as well as any scalar potential supporting an eternal inflation. 
 Originally, this was argued to be 
  a generic property of any consistent theory of quantum gravity 
  in \cite{Dvali:2013eja,Dvali:2014gua,Dvali:2017eba}.  
Note that this view brings a conceptually new angle 
 to the subject and goes beyond the previously discussed difficulties of formulating quantum gravity in de Sitter space that were given in \cite{Witten:2001kn} and in references therein.

  Following \cite{Dvali:2020etd}, we now elaborate on the $S$-matrix impact on the vacuum landscape.   
  As discussed, the term \textit{quantum gravity} implies 
  a theory containing in its spectrum a massless spin-2 degree of freedom.   In particular, this is an automatic property of any theory that in the classical limit reproduces the correct gravitational  physics for the Solar System,  including 
  the Keplerian orbits and the deflection of star light by the solar gravity.  These observable effects are determined by the  correlators of the respective energy-momentum tensors that 
uniquely point toward the presence of a massless spin-2  exchange.
This was already made clear in the analysis of the Källén-Lehmann spectral representation [Eq. (\ref{spectral})].   
  
   Currently, the only known formulation of a theory 
   describing such a degree of freedom is via the $S$ matrix. 
   We must observe the difference: while for quantum theories of 
   low spins, such as $0, 1/2$, or $1$, the $S$ matrix can be viewed as a purely computational tool, for a theory of spin 2 it represents the basis of the formulation.  That is, the theory 
   is formulated in terms of a complete set of 
in and out states and their $S$-matrix rules.  This demands that  a unitary $S$ matrix must be well defined  for arbitrary center-of-mass energies.  That is, for the in states of arbitrary 
center-of-mass energy, the transition matrix elements 
to various final states must exist.  

This requirement  does not imply that the 
computations of the matrix elements must be exact. 
 As usual, the computations can be performed 
approximately, for example, in perturbative series of the 
gravitational coupling $\alpha_G$.  
 Moreover,  these considerations do not imply that every gravitational 
 process, for example, a cosmological evolution, 
  must be easily computable as an $S$-matrix process. 
  In many cases it is much easier to solve the classical 
  equations of motion or use the semiclassical methods. 
 In other words, the $S$ matrix is the foundation of the theory 
 rather than its universal optimal computational tool.
 However, as such, its validity must be exact. \\

   The necessary conditions for the $S$-matrix formulation
  are as follows.  \begin{itemize}
  \item  A globally defined time.
  \item  A rigid vacuum reachable in the asymptotic future in the global time. 
 \end{itemize}   Neither of these conditions can be satisfied in an eternally inflating universe \cite{Dvali:2020etd}.  
  In such a universe \cite{eternalV,eternalL}, even if inflation finishes in some  Hubble  patches, most of the volume is eternally inflating,
  producing an infinite number of causally disconnected 
  domains.   This excludes the possibility of a well-defined 
  $S$ matrix \cite{Dvali:2020etd}\footnote{Note that the situation is much different for black holes. In $S$-matrix gravity, the black holes enter as the intermediate  $S$-matrix resonances that decay after a finite time.  Therefore,  they create no obstruction  for defining the time globally.  Note that this is true 
  even if the black holes are extremal and (semiclassically) stable. Even if such black holes exist in the spectrum of the theory, in  $S$-matrix descriptions  they simply become part of initial and final states, like, say, the stable magnetic monopoles in field theory.  }.

    The incompatibility of the de Sitter state with the $S$-matrix formulation of quantum gravity can be understood
    in number of ways. For example, we now present a simple scaling argument of Ref.~\cite{Dvali:2020etd}.
   The key point is that the rigidity of the de Sitter vacuum, as well as  
   the quantum coupling of gravitons $\alpha_G$, is controlled by the
   same parameter: the Newtonian gravitational coupling, $G = 1/M_P^2$.  
  A scattering of gravitons at momentum transfer $q$ is controlled by 
  the quantity $\alpha_G  = q^2G$ (\ref{Alpha}). 
  
  To have a nontrivial $S$ matrix for quantum gravity, this quantity must be nonzero.  This is in conflict 
  with the rigidity limit of the de Sitter vacuum, 
  \begin{equation} \label{limit} 
   G \rightarrow 0\,, ~  {\mathcal V} \rightarrow \infty\,,  ~
      {\mathcal V} G \equiv  \frac{1}{R^2} = {\rm finite}\,.    
   \end{equation} 
   In Eq.~(\ref{limit}) ${\mathcal V}$ is the vacuum energy density 
  and $R$ is the curvature (Hubble) radius. 
  The last condition in Eq. (98) indicates that the de Sitter curvature radius 
  $R$ is kept finite. 
   Equation (\ref{limit}) describes a unique limit in which the back-reaction
on the de Sitter state from the scattering process vanishes.  This is a necessary condition for the existence of a valid $S$-matrix vacuum. 
    However, it is obvious that in the limit in Eq. (\ref{limit}) the quantum gravity trivializes. As is clear from Eq. (\ref{Alpha}),  the gravitational coupling  $\alpha_G$  becomes zero for any 
    finite value of the momentum transfer  $q$.     
   We thus reach the following conclusion:  \\     A nontrivial quantum gravity is incompatible
 with the rigidity limit of the de Sitter space \\
 
 This feature is fully adopted and made more prominent  
by string theory \cite{Dvali:2020etd}.  In string theory the known approach 
for obtaining an inflationary  state is via 
the mechanism of D-brane uplifting, which was originally proposed in \cite{Dvali:1998pa}. Various realizations of this mechanism were discussed in \cite{Dvali:1999tq,Dvali:2001fw,Burgess:2001fx,Kachru:2003sx} and in many subsequent papers. 
 
  The idea of the D-brane uplifting \cite{Dvali:1998pa} is to use a D-brane background for creating a de Sitter like state in string theory.  This makes sense since, up to duality transformations, 
  the D-branes are the only known gravitational 
  sources in string theory
  that possess the energy-momenta with positive energy densities and the negative pressures.  Both features are necessary for 
  creating a de Sitter like geometry. However, they are not 
sufficient for generating the eternally inflating state. 
 An additional necessary requirement is that the degree of freedom that ensures a graceful exit from this state must be sufficiently slow for inflation to be eternally maintained. 

It was argued in \cite{Dvali:1998pa} that a D-brane background can potentially support inflation with a sufficiently large number of $e$-foldings for accomplishing the original goal by Guth~\cite{Guth:1980zm}, namely, solving the horizon and flatness problems.  
 At the same time, creating an eternally inflating state, as either a metastable minimum or 
a self-reproducing slow-roll regime \cite{eternalV,eternalL},
is a completely different matter.  
   The existence of such a state would make the formulation of the 
   $S$ matrix impossible and thereby would 
   contradict the very foundation of string theory. 
   This constraint must be built in in any consistent 
   D-brane construction, which must not admit an eternally inflating 
   de Sitter--like state. 
   
  As discussed in \cite{Dvali:2020etd,Dvali:2024dzf}, the impossibility of eternal de Sitter--like state in string theory can be viewed as 
   a direct consequence of open-closed correspondence. This correspondence implies that the generic string-theoretic phenomena must possess the equivalent 
   descriptions in terms of closed and open strings. In particular, 
   this must apply to characteristics of the 
   de Sitter state such as the Gibbons-Hawking entropy. This entropy must be equally accountable by the closed and open string degrees of freedom. 
   However, the aforementioned papers show that this 
   is not possible.  In particular, the Gibbons-Hawking entropy can be matched by the open string one only if the curvature approaches 
   the string scale, thereby invalidating the geometric description.   
Following \cite{Dvali:2020etd,Dvali:2024dzf}, we now review this point.

 We first show that 
for finite values of the string and gravitational couplings, the D-brane system can never produce a rigid de Sitter vacuum or any other de Sitter--like background. 
 This is clear from the fact that D-branes are dynamical objects, and any scattering process in 
their background results in a nonzero recoil.  

Indeed, a rigid 
background can be achieved only in a stringy version 
of the double-scaling limit of Eq. (\ref{limit}). 
For illustrative purposes it suffices to consider 
a simplified setup of brane inflation  \cite{Dvali:1998pa,Dvali:2001fw}. 
 We take $n$ pairs of D-branes and anti-D-branes piled 
on top of each other.   For simplicity we can consider the 
space-filling 9-branes directly in ten dimensions.  This allows us to bypass the secondary issues of compactification. 
 The system can be reliably treated at weak coupling  
\cite{Srednicki:1998mq}.  

 As in \cite{Dvali:2020etd,Dvali:2024dzf}, we are interested in implications of the $D-\bar{D}$ 
 system in the cosmological 
 context  of brane inflation \cite{Dvali:1998pa,Dvali:2001fw}. Such a system produces a collective tension 
 ${\mathcal V}_{10} \sim n\frac{M_s^{10}}{g_s}$, where 
 $M_s$ is the string scale and $g_s$ is the string coupling.
 The corresponding would-be de Sitter radius is
 \begin{equation} \label{Rstring} 
 R^{-2} = {\mathcal V}_{10} G_{10} = n g_s M_s^2\,,
 \end{equation} 
 where $G_{10} = \frac{g_s^2}{M_s^8}$ is the ten-dimensional 
 Newton's coupling. 
   We refer to this as a would-be de Sitter state since the spectrum contains a tachyon. For this reason the system is unstable.  This instability corresponds 
   to a mode of $D$-$\bar{D}$ annihilation \cite{Sen:1999mg}. 
   
   As shown in \cite{Dvali:2020etd,Dvali:2021bsy,Dvali:2024dzf}, extending the earlier argument of Ref.~\cite{Dvali:2010vm},  this setup 
   reinforces the species bound [Eq. (\ref{Mstar})] in string theory. 
  Indeed, note that we must keep 
   \begin{equation} \label{CPbound}  
   n \, g_s < 1 \,,
  \end{equation}   
    in order to make 
   sure that the  curvature radius is larger than the string length, 
   $R > 1/M_s$. This is a necessary condition for 
  the validity of the geometric treatment. In the opposite case, the Gibbons-Hawking temperature of de Sitter space \cite{Gibbons:1977mu} would exceed the string scale, leading to Hagedorn effect \cite{Hagedorn:1965st}; for more discussions of strings at high temperature, see \cite{Alvarez:1986sj,Atick:1988si,Bowick:1992qu,Dienes:2012dc}. 
  
       It was noted in \cite{Dvali:2020etd,Dvali:2021bsy,Dvali:2024dzf} that the condition in Eq. (\ref{CPbound}) has two additional important implications. First, the   number 
 of Chan-Paton species $\sim n^2$  does not lower the 
 species cutoff below the string scale.  Second, 
 the Gibbons-Hawking entropy \cite{Gibbons:1977mu} of the Hubble patch $S_{GH}$ exceeds the species entropy of the Chan-Paton species $S_{sp}$.  The ratio of the two entropies 
 scales as  \cite{Dvali:2021bsy,Dvali:2024dzf} 
    \begin{equation} \label{SPGH} 
   \frac{S_{sp}}{S_{GH}}  =  (ng_s)^6 \,.
    \end{equation}  
   
     Such a system can be made rigid only in the 
     ten-dimensional analogue of the limit in Eq. (\ref{limit}),
    which in terms of the string parameters reads \cite{Dvali:2020etd,Dvali:2021bsy} 
     \begin{equation} \label{limitString} 
   g_s \rightarrow 0\,, ~  n \rightarrow \infty\,,  ~
       \frac{1}{R^2} = {\rm finite}\,.    
   \end{equation} 
  In this limit strings decouple,  indicating 
 that quantum gravity trivializes. 
    
  At critical 't Hooft coupling, $ng_s=1$, 
  the Chan-Paton species entropy matches the 
  Gibbons-Hawking entropy of a would-be de Sitter space \cite{Dvali:2024dzf}, 
      \begin{equation} \label{CPGH}
   S_{GH} = S_{sp} = n^2 = \frac{1}{g_s^2} \,.
  \end{equation}      
   As discussed in \cite{Dvali:2024dzf}, this matching entails a string-theoretic derivation of the 
  Gibbons-Hawking entropy. At the same time, it 
  reveals the reason behind the incompatibility
  of an eternal de Sitter state with the string theory. 
  
    This is due to the previously discussed feature of the open-closed correspondence. 
  As expected from this duality, the gravitational Gibbons-Hawking 
  entropy $S_{GH}$, which in string theory must originate 
  from the closed string sector, is captured by the Chan-Paton species entropy $S_{sp}$ of the open strings.  
  However, this matching happens  
  at the expense of saturating the bound of validity of 
  the geometric description. According to \cite{Dvali:2020etd,Dvali:2024dzf}, this is how string theory informs us about the impossibility of an eternal de Sitter state. 

Owing to the power and generality 
of the argument, we reiterate it now. Within the validity 
of an approximate geometric description, any classically stationary de Sitter background in string theory must have a curvature radius much larger than the string length, $R \gg M_s^{-1}$. However, this is incompatible 
with the open-closed correspondence since, as Eq. (\ref{SPGH}) indicates, in this regime it is impossible to match the Gibbons-Hawking entropy of closed strings  with the Chan-Paton species entropy of the open ones. This eliminates the possibility of a stationary de Sitter state.

 Note that incompatibility of interacting gravitons with the rigidity of the de Sitter vacuum is specific to theories of quantum gravity \cite{Dvali:2020etd}. 
 In contrast, other interactions can maintain 
 nontrivial quantum couplings in the rigid limit of de Sitter space.  
  This is true for gauge theories such as 
  QCD.   This is because the strength of other interactions 
  is independent of the gravitational coupling.

   Another way to see the incompatibility 
   of $S$-matrix quantum gravity with de Sitter space is to note that  
   in the nonrigid case the scattering problem 
   becomes ill defined for center-of-mass energies 
   exceeding the critical value
   \begin{equation} \label{centerEc}
  \sqrt{s}_c \sim R/G\,.   
  \end{equation}     In this regime the center-of-mass energy 
   in a would-be $S$-matrix process 
   starts to dominate over the vacuum 
   energy of the entire de Sitter Hubble patch. 
   In such circumstances the background cannot be treated as a rigid vacuum--- not even approximately.  
   
   Again, to be able to treat the de Sitter state  
   as a valid vacuum for arbitrarily high $\sqrt{s}_c$, one needs to take the same double-scaling limit [Eq.  (\ref{limit})]. 
      However, as we know, in this limit 
      quantum gravity trivializes. 
    
   The exclusion of de Sitter space by the $S$ matrix  may come as a surprise and triggers a set 
 of questions.  
  For example,  in Einstein 
  gravity  essentially any classical 
  solution  of Einstein's equations not violating energy and causality conditions can be treated as a valid 
  gravitational background.  From this perspective de Sitter space 
  is not any worse than Minkowski space.  Therefore,  one may wonder why 
  this ``vacuum tolerance''  of GR is not inherited by quantum gravity.  
 
   The answer to this question is that quantum gravity is a more 
   complete and therefore more powerful theory than classical GR.
   Thus, it is also more restrictive.  
  Therefore, not every vacuum  of the classical theory is a valid quantum vacuum. This selectivity must be taken as good news,
   showing that the  fundamental theory has more predictive power than its classical counterpart.   
     
 Another question, the answer to which sheds more explicit 
 light on the previous one, is as follows:  
 What is the control parameter that quantifies the 
 quantum inconsistency of de Sitter space?   The answer is this: The parameter that quantifies the validity of de Sitter space is a so-called quantum break time $t_Q$ \cite{Dvali:2013eja,Dvali:2014gua,Dvali:2017eba,Dvali:2020etd}. 
  The concept of quantum  break time was introduced in \cite{Dvali:2013vxa} and is defined as the timescale after which the quantum 
  evolution of the system fully departs from its would-be 
  (semi)classical description.  This phenomenon 
  is referred to as quantum breaking. \\

 The concept of quantum break time was originally applied to cosmology in \cite{Dvali:2013eja}.  As concluded in this work and confirmed by subsequent studies \cite{Dvali:2014gua,Dvali:2017eba,Dvali:2020etd}, for any finite value of $G$, the de Sitter Hubble patch undergoes quantum breaking within a finite time $t_Q$.  The
 main engine of quantum breaking identified in the aforementioned papers was the loss of coherence of the graviton coherent  state describing the classical  de Sitter metric. 
 
 The key point is that in  $S$-matrix gravity, a de Sitter 
state must be treated as a coherent state of gravitons 
constructed on top of the $S$-matrix vacuum of Minkowski space.
In this quantum picture, a classical de Sitter metric must be described as 
the expectation value of the graviton operator over a coherent
state. 
Note that this is a necessary condition for realizing 
a de Sitter--like state in quantum gravity.  Whether such a consistent state actually exists requires an additional study
on a case-by-case basis.  A powerful consistency criterion  
is the Becchi-Rouet-Stora-Tyutin invariance of the de Sitter state \cite{Berezhiani:2021zst}.
  All existing constructions show that the de Sitter--like state 
experiences quantum breaking due to a loss of coherence. 
 
 This happens because of backreaction from the Gibbons-Hawking radiation that generates the inner entanglement. The two possible 
 timescales of quantum breaking  derived in \cite{Dvali:2013eja} are, 
\begin{equation} \label{tQ3}
  t_Q \, \sim \,  R^3M_P^2 \,, 
\end{equation} 
 and 
 \begin{equation} \label{tQln}
  t_Q \, \sim \,  R\, \ln((RM_P)^2) \,. 
\end{equation} 
The two are vastly different, and their relevance depends 
on the nature of the degrees of freedom present. 
  Namely,  as shown in \cite{Dvali:2013vxa},
the defining factor is the possible presence of 
a Lyapunov exponent  in the system. If the system contains an 
unstable mode with the Lyapunov exponent $\lambda$, the quantum break time 
can scale logarithmically in the number of degrees of freedom $N$ as 
$t_Q \sim \lambda^{-1} \ln(N)$. For example, this is typically the case for 
 de Sitter like states obtained via the mechanism of D-brane 
uplifting \cite{Dvali:1998pa,Dvali:2001fw}. 
Such a system is classically unstable and contains
a Lyapunov exponent.  In particular, as in the previously discussed construction of Refs.~\cite{Dvali:2021bsy,Dvali:2024dzf},  
  if the state is obtained by  piling up a set of $n$ D-branes and anti-D-branes on top of each other, 
the Lyapunov exponent is given by the tachyon mass. 
The expected quantum break time is therefore Eq. (\ref{tQln}), with 
$R$ given by the tachyon wavelength $\sim M_s^{-1}$.

  Later, Ref.~\cite{MBD} identified an additional important contributor
  to quantum breaking in the form of the so-called memory burden effect \cite{MB}. 
   The effect is generic in the systems of high microstate degeneracy,
and its essence is that after some critical time, the backreaction 
from the quantum information carried by the system tends to stabilize 
it against decay. Owing to the universal nature of the phenomenon, 
it was argued to be operative in black holes 
\cite{Dvali:2020wft} as well as in de Sitter space \cite{MBD}   
since these systems possess the maximal microstate entropies.

 The analytic and numerical studies \cite{MB,MBD,Dvali:2024hsb} of the prototype systems of enhanced capacity of information storage 
 show the robustness of the effect. In the case of a black hole, 
 the effect is likely to result in a dramatic slowdown of 
 the decay, setting in, at the latest, after the black hole has emitted about half
 of its mass. 
 This has some significant consequences 
 for primordial black hole dark matter \cite{Dvali:2020wft,Alexandre:2024nuo,Thoss:2024hsr,Dvali:2024hsb}.     Analogously, the memory burden effect is expected to 
   lead to a complete breakdown of de Sitter's semiclassical 
   evolution \cite{MBD}. 
 
   In summary, after a time $t_Q$, no sensible geometric description is possible, which makes the de Sitter state incompatible with a classical source that lasts longer than $t_Q$. 
 We stress \cite{Dvali:2013eja} that the aforementioned excludes not only the states with constant and positive vacuum energies( ${\mathcal V} > 0$) but also 
 any scalar potential that can lead to a regime of 
 inflation with eternal self-reproduction \cite{eternalV,eternalL}.
 
In other words,  a universe dominated by a potential energy 
of a scalar field, such as an inflaton or scalar dark energy, 
must gracefully exit the inflationary state before the  
quantum break time $t_Q$ elapses.  That is,  the classical clock of a rolling field 
that ends the de Sitter phase must be faster than the quantum clock that counts the quantum break time $t_Q$. \subsection{Implications for the cosmological constant and dark energy} 

 The elimination of non-$S$-matrix vacua has immediate 
 consequences for another naturalness puzzle, 
 the so-called cosmological constant problem.   
   The origin of the puzzle is that in perturbative loop calculations, the vacuum energy density 
  ${\mathcal V}$  is directly  sensitive to the UV cutoff of the theory.  In particular, we have ${\mathcal V} \sim \Lambda^4$.

    This cutoff sensitivity also makes ${\mathcal V}$ uncalculable. Many effects that come from the near-cutoff physics, such as contributions from virtual micro black holes, can at best be estimated up to unknown numerical factors.  This uncertainty is the source of the cosmological constant puzzle. 
 This puzzle is traditionally viewed as a 
  problem of naturalness. 
  
 One  approach that was widely discussed  
 in previous decades is based on the anthropic principle.
 This approach was pioneered by Weinberg \cite{Weinberg:1987dv}, who argued 
 that  our existence is highly sensitive to the value of the 
 cosmological constant ${\mathcal V}$ since this parameter 
 controls the  structure formation in the Universe. 
  Note that  under certain assumptions about the priors,   the 
  estimated value comes out close to the current value of 
  the observed dark energy. 
  
  However, as discussed, 
  putting the anthropic principle on scientific ground 
  requires the fulfillment of at least two necessary conditions. 
   First, the theory must offer a plentitude of ${\mathcal V}$. Second, it must provide an actualization mechanism 
   that allows the scanning of the parameter ${\mathcal V}$. \footnote{The idea of generating vacuum landscape 
  via the 4-form fluxes goes back to \cite{Brown:1988kg}. An application of the string-theoretic framework was attempted in \cite{Bousso:2000xa}. 
  }
   
    Therefore, when advocating for the anthropic approach, one 
    usually assumes that the fundamental theory  (for example, string theory) provides a plentitude of de Sitter--like vacua 
   with different values of the effective cosmological
   term   ${\mathcal V}$. 
   In addition, it is assumed that the same landscape offers an actualization 
   mechanism in the form of 
   eternal inflation \cite{eternalV,eternalL}.

    Under the validity of the aforementioned assumptions, the state of the art would be that, although ${\mathcal V}$ cannot be calculated from the theory owing to its plentitude; nevertheless, its expected observable value can be estimated using an 
  anthropic reasoning \textit{\`a la} Weinberg \cite{Weinberg:1987dv}.

  However, as discussed,  from the $S$-matrix 
  formulation the situation turns out to be exactly the opposite: 
   neither a de Sitter landscape nor the eternal inflation are supported by string theory. 
    The value of ${\mathcal V}$ in our Universe is predicted by the fundamental theory and is strictly zero, 
 \begin{equation} \label{Vzerozero}
    {\mathcal V} \, = \,  0 \,.
 \end{equation}     
Therefore, from the point of view offered in \cite{Dvali:2013eja,Dvali:2014gua,Dvali:2017eba,Dvali:2020etd},
the condition in Eq.~(\ref{Vzerozero}) is a matter of consistency in quantum gravity. 
   Thus, the $S$-matrix formulation of gravity nullifies the cosmological constant puzzle.
 
  Quantum gravity excludes the cosmological constant from the energy budget 
   of our Universe.  This has a number of profound consequences into which we do not enter.      
   We simply mention that the dark energy must fade away with time and 
   the Universe must asymptote toward the Minkowski vacuum. 
  This implies the equation of state $w > -1$ \cite{Dvali:2023llt}.  
  
  The speed by which the exit from de Sitter takes place depends on the quantum break time $t_Q$.  
  The shortest  value given in \cite{Dvali:2013eja} 
 is logarithmic [Eq. (\ref{tQln})]. 
 For the present Universe, this would imply $t_Q \sim t_{today} \ln((t_{today}M_P)^2)$, with $t_{today}$ the current Hubble time.

   To summarize, the prediction of the $S$-matrix formulation of gravity is that the observed dark energy cannot come from a cosmological constant.  Therefore, it has to emerge from some new physics beyond the standard model.     
   The essential message is that a would-be naturalness puzzle 
 turned out to be absent by consistency.    \subsection{Implication for the hierarchy problem}

      Curiously, while nullifying the cosmological constant puzzle,
  the $S$-matrix formulation of quantum gravity sharpens the hierarchy problem \cite{Dvali:2021kxt}.   
 Namely,  as  discussed in Sec.~\ref{Smatrix}, 
 the exclusions of the eternal inflation and of de Sitter vacua also eliminate the possibility 
of an efficient cosmological scanning of other parameters of the theory. This conclusion applies to the scanning of the Higgs mass. That is, the absence of eternal inflation  eliminates the actualization 
 mechanism of vacua with different values of the Higgs mass.

  Thus, both the anthropic selection \cite{Agrawal:1997gf}
  and the cosmological 
 relaxation mechanism \cite{attractor,att1} 
  of the Higgs mass become problematic.  
 At the least, in both approaches one needs to rethink the actualization mechanisms of the vacua with different values of 
 $m_H$.

   In principle, one can design a theory in which the vacua 
that offer the plentitude of the Higgs masses are all
valid $S$-matrix vacua.   That is, we can have a set 
of strictly degenerate vacua with different values of the Higgs 
mass, all in Minkowski space.  
  For example, this can be achieved by refining the Lagrangian of the original model in Eq. (\ref{L1}) \cite{attractor,att1} in such a way that the change of the Higgs VEV in Eq. (\ref{DVEV}) caused by the jump of the 3-form across the wall in Eq. (\ref{jump}) does not cause an energy difference between the two vacua. 
 Note that the required choice of parameters is not 
 a question of additional fine-tuning, since
 only strictly degenerate and stable Minkowski vacua are 
 consistent with the $S$ matrix. 
 
   Thus, a natural  theory of degenerate Minkowski vacua that offer the plentitude of the Higgs masses can be constructed.  The
   challenge is how to actualize these 
 values without an eternal inflation. 
 The inflation that lasts a limited time, for example, about 
 $60$ or so $e$-foldings, is fully sufficient for 
 solving the horizon and flatness problems \cite{Guth:1980zm} but 
 is insufficient for actualizing the 
 plentitude of the Higgs vacua.

 In this respect the attractor mechanism 
 \cite{attractor,att1} may look somewhat more promising.  Owing to an infinite vacuum entropy
 (or degeneracy) around the attractor point of the Higgs VEV, $\Phi_* \sim 100$GeV, one hopes that this vacuum can be actualized without a process of long cosmic diversification. Instead, the Higgs VEV could be driven 
 toward the attractor domain by a single jump from some initial condition.  For example,  such a selection could take place in the process of creation of an inflationary universe  from ``nothing'' \cite{eternalV,Vilenkin:1994ua}.  
  The probability  of the transition is enhanced 
 by the divergent entropy factor owing to the multiplicity of vacua close to the attractor. 
   The aforementioned possibilities are potentially interesting avenues to be explored.  
However, they will require a substantial modification of the scanning mechanism. 
   
   The bottom line is 
  that the $S$-matrix formulation of gravity turns out to be incompatible with the simplest actualization mechanism based on eternal inflation
 on the landscape of de Sitter vacua. This affects our view of the hierarchy problem profoundly.  
 
  To begin,  from the naturalness perspective, the existence of new 
  stabilizing physics not far from tera-electron-volt energies becomes much more strongly justified.     At the same time, another question arises.
 Can the hierarchy be a matter of consistency required for the embedding of the standard model in an $S$-matrix theory of 
 gravity?

   Although we are not aware of such a constraint, 
   it is not unimaginable that there is 
 an independent $S$-matrix reason for the lightness of the 
 Higgs relative to the Planck mass.    
  For example, it is conceivable that a large separation of scales
  follows from the requirement of a consistent vacuum 
landscape.

   To add more substance and an intuitive 
   flavor to this thought, we take the example of the 
   principle of \textit{multiple point criticality} \cite{MPC}. 
    This principle suggests that the vacua must be
    degenerate.  In this framework, under some minimalistic assumptions about the standard model, the Higgs mass has been predicted to be close to the measured value 
\cite{Froggatt:1995rt}.  We note that a similar value of the Higgs mass was obtained in \cite{Shaposhnikov:2009pv} under different assumptions.  
   Our goal is not to discuss this particular prediction, but 
   to remark that the principle of multiple point criticality is
   supported by $S$-matrix reasoning in two ways.

The first point is the previously discussed absence of de Sitter vacua. 
 This excludes the existence of any long-lived metastable state above 
 ``our'' asymptotic  Minkowski vacuum toward which we are driven by cosmological evolution.      The second supporting point is the  impossibility of describing the 
    tunneling process from Minkowski to anti de Sitter (AdS) space 
    within a sensible  $S$-matrix framework \cite{giat}.  
    
    The $S$-matrix view thereby suggests that a consistent 
    landscape must be represented by a landscape of Minkowski vacua  and possibly an additional 
  set of  ``sterile'' AdS vacua. In this discussion, we mean that the AdS vacua must satisfy the consistency requirement \cite{giat}
  that their depth is above the 
  Coleman--De Luccia bound \cite{CD}, thereby guaranteeing the absence of tunneling to these vacua from the Minkowski  states.  
    That is, the energy splitting between the Minkowski and  AdS 
    vacua must be negligible compared to the potential barrier
    separating them. In such a case, no tunneling is possible from Minkowski to AdS space and the stable vacuum represents a good $S$-matrix vacuum.         
     This picture implies that the vacua on the landscape must be nearly degenerate.   This conclusion fully resonates with the principle 
    of multiple point criticality.

 The aforementioned case must be viewed solely as an 
 example of improvised imagination of how $S$-matrix reasoning could result in the hierarchy of scales  via constraint of the structure of the vacua.   
  Whatever the answer, the 
 $S$-matrix nullification of the cosmological constant problem focuses the question of hierarchies in a nontrivial manner.   \subsection{Implications for \texorpdfstring{$\theta$}{ϑ} vacua and strong \texorpdfstring{$CP$}{CP}} 

 The constraint imposed on the vacuum landscape by the 
 $S$-matrix formulation of gravity has profound implications 
 for the strong-$CP$ puzzle of QCD and for the topological structure of the vacuum in general. 
 In particular, the gravitational $S$ matrix demands that the $\theta$ vacuum must be strictly absent in all the gauge sectors of the theory, including gravity  \cite{Dvali:2022fdv,Dvali:2023llt,Dvali:2024zpc,Dvali:2025pcx,Dvali:2024dlb}.  In other words, it is not satisfactory
to simply set the corresponding $\theta$ parameter to zero, 
for example, via a fine-tuning.  Rather, all superselection  
sectors corresponding to other values of $\theta$ must be absent from the Hilbert space of the theory.  

   This requires the presence of an axion or a chiral fermion 
 that gets its mass exclusively from the respective
gauge \cite{Dvali:2018dce,Dvali:2022fdv,Dvali:2023llt} or gravitational anomaly \cite{Dvali:2022fdv,Dvali:2023llt}.   Moreover, depending on the particular origin of the topological structure, the consistency conditions on the spectrum can be highly nontrivial. 
 For example, it was recently shown \cite{Dvali:2024dlb} that, in the case of the gravitational $\theta$ vacuum of GR, the corresponding chiral fermion must carry spin $=3/2$, which hints at supersymmetry. 

  Thus, the $S$-matrix formulation of gravity promotes the 
  strong-$CP$ puzzle into a consistency issue and generalizes 
 it to other sectors of the theory.  The solution 
 requires the presence of an axion in each sector. 
  
 Moreover, each axion must have an exact quality.  For 
 Yang-Mills theories such as QCD, this suggests a pure-gauge formulation of the axion \cite{Dvali:2005an}.  In this formulation an axion is  introduced as an antisymmetric  
 Kalb-Ramond-type field $B_{\mu\nu}$, with the 
 new feature that it shifts under the 
  QCD gauge redundancy.  This gauge redundancy ensures the exact quality of the axion  to all orders in the operator expansion \cite{Dvali:2005an,Dvali:2022fdv}.

  In addition,  the $S$-matrix constraint 
 shows that analogous consistency requirements are imposed 
 on all the topologically nontrivial vacuum sectors of the theory, 
 including the electroweak sector of the standard model 
 \cite{Dvali:2024zpc,Dvali:2025pcx} 
 as well as gravity \cite{Dvali:2024dlb}. Each sector 
 demands the existence of a designated axion or a 
 chiral fermion.

     Following \cite{Dvali:2022fdv},  it is easiest to explain 
 the aforementioned results in the  universal language of the topological susceptibility of the vacuum (TSV).     
Consider a theory with a Chern-Pontryagin density 
$E(x) = \epsilon^{\mu\nu\alpha\beta} \partial_{\mu}C_{\nu\alpha\beta}(x)$,
where  $C_{\nu\alpha\beta}(x)$ is the corresponding 
Chern-Simons 3-form. 

 For example, for $\mathrm{SU}(N)$ gauge theory,  with 
  $N \times N$ matrices 
of gluons  $A_{\mu}$  and of their field strength $F_{\mu\nu}$, 
 we have 
$E \, = \,  F \tilde{F} \, \equiv \, tr \epsilon^{\mu\nu\alpha\beta}F_{\mu\nu}F_{\alpha\beta}$ 
 \begin{equation} \label{CS}
   C_{\mu\nu\alpha}  \equiv {\rm tr} (A_{[\mu}\partial_{\nu}A_{\alpha]} + {2 \over 3}A_{[\mu}A_{\nu}A_{\alpha]}) \,.
   \end{equation}
     
Analogously, in gravity we have
$E =  R\tilde{R} =  \epsilon^{\alpha\beta\mu\nu}
  \partial_{\alpha}C_{\beta\mu\nu}$, where 
  $R$ is the Riemann tensor and $C$ is the gravitational Chern-Simons 3-form, 
   \begin{equation} \label{GCS}
   C_{\mu\nu\alpha} \equiv {\rm tr} (\Gamma_{[\mu}\partial_{\nu}\Gamma_{\alpha]} + {2 \over 3}\Gamma_{[\mu}\Gamma_{\nu}\Gamma_{\alpha]})\,,
   \end{equation}
   with $\Gamma_{\mu}$ the connection. 
  
     Under the gauge transformation, 
   the corresponding 3-form shifts as 
   \begin{equation} \label{Cshift}
C \, \rightarrow \, C \, + \, d\Omega \,,
\end{equation}
  where $\Omega$ is a 2-form.  

 In each case the $\theta$-vacuum structure of the theory 
 is fully determined by the TSV given by the following correlator:   
 \begin{eqnarray}
    \label{EEcorr}
\langle E,E \rangle_{p\to 0} &&\equiv \\
\equiv \lim\limits_{p \to 0}\int d^4 x e^{ipx} \langle T [E(x),E(0) ]\rangle &&=\mathrm{const} \nonumber\,,
\end{eqnarray}
where $T$ stands for time ordering and  $p$ is a four-momentum. 

The nonvanishing value of the correlator in Eq. (111) implies
that the theory splits into an infinite number of 
superselection sectors that can be labeled as the parameter 
$\theta$. The choice of vacuum is accounted for by 
the inclusion of the boundary term
 \begin{equation} \label{TE}
 {\mathcal L}_{\theta} \, = \, \theta \, E \,, 
   \end{equation} 
in the Lagrangian.  It is easy to understand that, 
 despite being a total derivative, the aforementioned term has a 
 locally observable physical effect, provided that the TSV in Eq. (\ref{EEcorr}) is nonzero.

  This physical effect is mediated by the massless 3-form field 
  contained in $C$. Indeed,  Eq. (\ref{EEcorr}) 
  implies the existence of a pole at $p^2=0$ in the  K\"all\'en-Lehmann  representation of the Chern-Simons correlator,  
    \begin{equation}
    \label{CCcorr}
\langle C, C \rangle =  \frac{\rho(0)}{p^2} + \sum_{m\neq 0} 
\frac{\rho(m^2)}{p^2 - m^2} \,, 
  \end{equation} 
   where $\rho(m^2)$ is the spectral function.   
   
 The key point here is that 
  $\rho(0)$  is nonzero.  It is this entry that 
  is fully responsible for the  $\theta$-vacuum structure of the theory \cite{Dvali:2005an}.   Despite the fact that a massless 
   3-form contains no propagating degrees of freedom, 
   it nevertheless has an important physical effect 
 owing to a constant field strength $E$ that it creates. 
  The expectation value of $E$ is in one-to-one 
  correspondence with the $\theta$ label of the vacuum.
  The two can be traded for one another. 
  
   The power of the TSV language is that it reveals the 
   $\theta$-vacuum structure irrespective of the particularities 
   of physics that makes the correlator in Eq.  (\ref{EEcorr}) 
   nonzero.   For example, in QCD the known sources 
   are the gauge instantons. Vacua with different values of $E$ are simply the ordinary $\theta$ vacua described long ago in \cite{Callan:1976je,Jackiw:1976pf}.

    Next, the language of TSV makes it transparent 
    that the elimination of the 
    $\theta$-vacuum structure is possible only with the removal of the $p^2 = 0$ pole from the correlator in Eq. (\ref{CCcorr}). 
     That is, the pole must be shifted to a nonzero value. 
   This implies the presence of a pseudoscalar degree of freedom that gets its mass from the TSV.  Its role is played 
by the axion. 

In fact, this phenomenon can be described as 
the 3-form Higgs effect in which the Chern-Simons
3-form ``eats up'' the axion and becomes massive \cite{Dvali:2005an}.  
 This is explicit  in the dual formulation
  in which the axion is introduced as a 2-form  $B_{\mu\nu}$, which under the gauge symmetry in Eq. (\ref{Cshift}) shifts as 
  \begin{equation} \label{Bshift}
B \, \rightarrow \, B \, + \, \Omega \,.
\end{equation}
    Owing to the gauge symmetry, $B_{\mu\nu}$ enters the Lagrangian exclusively through a gauge-invariant combination
   with the corresponding Chern-Simons 3-form $C$,  
   \begin{eqnarray} \label{invC} 
 (C  - dB)_{\alpha\beta\mu} \,.
\end{eqnarray}
 Therefore,  $B_{\mu\nu}$ acts as a St\"uckelberg field 
 for $C_{\mu\nu\alpha}$ and gives it a mass \cite{Dvali:2005an}. 

 We thus observe that, owing to the power of the gauge redundancy and the analytic properties of the spectral representation in Eq. (\ref{CCcorr}), the nullification of the TSV is correlated   with the emergence of an axion.      In particular, the elimination of the $\theta$ term by the 
anomalous chiral symmetry, as in the case of a
massless quark in QCD,  also results into the appearance of the  axion. 
Its role  is assumed by the $\eta'$ meson of QCD \cite{Dvali:2005an}.   

 The generation of a mass gap for the Chern-Simons 3-form 
(which is equivalent to the emergence of a massive axion)  in the presence of a current with anomalous divergence set by the Chern-Pontryagin density  can also be understood in purely topological terms \cite{Dvali:2005ws}.     We now come to a crucial point.  The vacuum energy depends on $\theta$.  It is therefore impossible to accommodate 
 all $\theta$ vacua in Minkowski. This is
 not achievable  even at the expense of a fine-tuning.  
  Therefore, the only way to make the theory compatible with the $S$ matrix is to abolish  the superselection sectors.  
  Thus,  the  $S$ matrix requires 
 the presence of an axion or a chiral fermion with anomalous 
 symmetry in each sector of the theory.  
 Moreover, the axion quality must be exact in the sense that
 in each sector the $\theta$ angle must relax to a strict zero. 
   This has direct implications for all three known 
  gauge sectors that exhibit a nontrivial topological structure: QCD, electroweak, and gravity. We now review each implication.  \subsubsection{Implications for the \texorpdfstring{$\theta$}{ϑ} vacuum of QCD}
 
To begin, the presence of a QCD axion becomes mandatory. 
 Moreover, this axion must have an exact quality.  
 This motivates the 
 gauge formulation of the  $B_{\mu\nu}$ axion \cite{Dvali:2005an,Dvali:2013cpa,Sakhelashvili:2021eid,Dvali:2022fdv} since this formulation is UV insensitive as well as stable against the arbitrary continuous deformations of the theory to all orders in the operator expansion. 

This formulation does not rely on an anomalous global symmetry. Instead, the axion is introduced as 
  an intrinsic part of the ordinary QCD gauge redundancy as the 2-form field $B_{\mu\nu}$. Under the 
  QCD gauge transformations, which act on the QCD Chern-Simons 
 3-form as Eq. (\ref{Cshift}), the gauge axion  shifts as Eq. 
 (\ref{Bshift}). 
 
   Without additional assumptions this guarantees that the 
   $\bar{\theta}$ parameter vanishes to all orders in the operator expansion  \cite{Dvali:2005an,Dvali:2022fdv}. This is clear from the fact that, by the power of the gauge redundancy, the action depends on the 2-form axion through the unique gauge-invariant superposition given in Eq. (\ref{invC}).   The lowest order gauge-invariant term 
    $\propto (C  - dB)^2$ already  eliminates the massless pole in Eq. 
    (\ref{CCcorr}), rendering $\bar{\theta}$ unphysical. 
    The addition of arbitrary higher-order invariants keeps this effect intact. Thus, the prediction of $S$-matrix gravity is the presence of the QCD axion with the exact-quality relation, $\bar{\theta} =0$.         \subsubsection{Implications for the \texorpdfstring{$\theta$}{ϑ} vacuum of gravity}

 The story with the gravitational $\theta$ vacua in a certain sense 
goes  even further, as their absence hints 
at supersymmetry \cite{Dvali:2024dlb}.  
 Gravity  has a nontrivial $\theta$-vacuum structure owing to the Eguchi-Hanson instantons \cite{Eguchi:1978xp,Eguchi:1978gw}.  These instantons contribute to 
  the gravitational TSV correlator in Eq. (\ref{CCcorr}), where 
   $C$ has to be understood as the gravitational Chern-Simons
   3-form in Eq. (\ref{GCS}) \footnote{ As discussed in \cite{Dvali:2024dlb}, in pure GR the Eguchi-Hanson instanton has zero action. This indicates that  the theory requires a regulator that is achieved by the inclusion of the Gauss-Bonnet term.  With this inclusion the instanton calculations are fully under control and trustable.}.
 As is the case in QCD, this vacuum  
 structure is incompatible with the $S$ matrix and must be eliminated either by a chiral fermion or an axion.   

 However, the point is that the TSV of gravity 
cannot be eliminated by the chiral symmetry of the 
spin-$1/2$ fermions, since, by the index theorem 
\cite{Atiyah:1975jf}, such fermions possess no zero modes 
in Eguchi-Hanson instantons. Instead, the required fermion is 
spin $3/2$, a gravitino. This is a clear signal of supersymmetry. 

The axion in this case can emerge as a composite 
 excitation of the gravitino condensate that was 
 shown to form via the Eguchi-Hanson instantons \cite{Hawking:1978ghb,Konishi:1988mb}.  The axion can in addition come from a spontaneous breaking of anomalous  $R$ symmetry by a Polonyi-type field.  

$~~~$

\subsubsection{Implications for the electroweak \texorpdfstring{$\theta$}{ϑ} vacuum}

 The third sector influenced by the constraint from the $S$-matrix formulation of gravity is the electroweak sector of the standard model.   As argued in \cite{Dvali:2024zpc,Dvali:2025pcx}, this sector must be accompanied by a new pseudoscalar called $\eta_{\rm w}$, which plays the role of the axion for $B+L$ symmetry and gets its mass from the electroweak TSV. 

 Unlike in QCD, the electroweak gauge symmetry 
    $\mathrm{SU}(2)_W\times \mathrm{U}(1)_Y$ is in the Higgs phase.  
    However, in  the absence of fermions,  the Higgs
    effect fully respects the   $\theta$-vacuum structure  \cite{Anselm:1992yz,Anselm:1993uj,Anselm:1990uy}. 
     As in QCD, the choice of the vacuum is 
  accounted for by  the boundary term, 
          \begin{eqnarray} \label{ST} 
  S_{\theta}\, &=&  \frac{\theta_{\rm w}}{16\pi^2}\int_{3+1}\, \,  W_{\mu\nu}\tilde{W}^{\mu\nu}\,, \nonumber  \\
  &&\,  W_{\mu\nu}\tilde{W}^{\mu\nu} \equiv \, \, \epsilon^{\mu\nu\alpha\beta}\, 
 {\rm tr} \, W_{\mu\nu} W_{\alpha\beta} \,,
\end{eqnarray}
where $W_{\mu\nu}$
 is the $\mathrm{SU}(2)_W$ field strength 
of the $2\times 2$ gauge field matrix $A_{\mu} \equiv A_{\mu}^c \tau^c$,  
with $\tau^c,~ c=1$, 2, and 3 the three Pauli matrices. 
 
 As in the case of gluons, the boundary term is a total derivative,  
  \begin{equation} \label{dCS}
  W \tilde{W} \,  = \, 
   \epsilon^{\mu\nu\alpha\beta} \partial_{\mu} C_{\nu\alpha\beta} \,,
   \end{equation}
 where $C_{\mu\nu\alpha} $ is 
the Chern-Simons  3-form of $\mathrm{SU}(2)_W$ given by Eq. 
(\ref{CS}), with $A_{\mu}$ the corresponding gauge fields
[the $\mathrm{U}(1)_Y$ part of the theory is irrelevant for our discussion]. 

The physical effect of the  $\theta_{\rm w}$ term  is directly linked      
   with the TSV correlator analogous to Eq. (\ref{EEcorr}), 
  \begin{eqnarray}
    \label{EEcorrW}
 \langle W\tilde{W},  W\tilde{W}\rangle_{p\to 0} &&\equiv \\
\equiv \lim\limits_{p \to 0}\int d^4 x e^{ipx} \langle T [W\tilde{W}(x), W\tilde{W}(0)]\rangle &&=\mathrm{const} \nonumber\,.
\end{eqnarray}
 The $\theta_{\rm w}$ term is physical if the aforementioned correlator 
is nonzero, and vice versa. 
 
  As in previous discussions, Eq. (\ref{EEcorrW})  implies that the 
  K\"all\'en-Lehmann spectral representation of the Chern-Simons correlator in Eq. (\ref{CCcorr}) includes a physical pole at $p^2=0$ \cite{Dvali:2005an,Dvali:2017mpy,Dvali:2022fdv,Dvali:2023llt}.     
   As discussed, the only gauge-invariant way to make TSV zero is to shift the pole toward a nonzero mass, $p^2 =m^2 \neq 0$.  However, the massive 3-form is equivalent to a pseudoscalar degree of freedom.   
Thus, the same physics that renders the TSV zero will bring a propagating pseudoscalar  particle in the spectrum of the theory
\cite{Dvali:2005an,Dvali:2013cpa,Dvali:2017mpy,Dvali:2022fdv,Dvali:2023llt,Dvali:2024zpc,Dvali:2025pcx}.

  Since the $S$-matrix gravity is incompatible with TSV, 
  we arrive at the existence of an axionlike particle 
  in the electroweak sector of the theory \cite{Dvali:2024zpc,Dvali:2025pcx}. Note that, unlike QCD, the electroweak theory contains a built-in mechanism for the removal of the TSV. 
  This is the chiral $\mathrm{U}(1)_{B+L}$ symmetry of quarks and leptons,
      \begin{eqnarray} \label{B+L}
   && (q_L, u_R, d_R)\, \rightarrow \, e^{i \frac16 \alpha } \,(q_L, u_R, d_R) \,,  \nonumber \\  
    && (\ell_L, e_R, \nu_R)  \,\rightarrow e^{i \frac{1}{2}\alpha} \, 
    (\ell_L, e_R, \nu_R) \,, 
\end{eqnarray}
 where $q_L \equiv (u_L, d_L)$ and $ \ell_L \equiv (\nu_L, e_L)$ denote $\mathrm{SU}(2)_W$ doublets of 
  left-handed quarks and leptons, respectively. 
   This chiral symmetry is anomalous with respect to the $\mathrm{SU}(2)_W$ gauge group and renders the  electroweak $\theta_{\rm w}$ unphysical \cite{Anselm:1992yz,Anselm:1993uj,Anselm:1990uy}. 
  In particular, under the  $B+L$ transformation in Eq. (\ref{B+L}),   the $\theta_{\rm w}$ term shifts, 
      \begin{equation}
      \label{Tshift}      
  \theta_{\rm w} \, \rightarrow \, \theta_{\rm w} \, +N_f\, \alpha \,,
      \end{equation}  
          where $N_f$ is a number of $\mathrm{SU}(2)_W$ flavors in the standard model.

  As argued in \cite{Dvali:2024zpc,Dvali:2025pcx}, according to the  previously discussed general connection \cite{Dvali:2005an,Dvali:2013cpa,Dvali:2017mpy,Dvali:2022fdv,Dvali:2023llt} between the 
   vanishing TSV and the existence of a massive pole, the 
   removal of  $\theta_{\rm w}$ by $\mathrm{U}(1)_{B+L}$ symmetry 
   implies the existence of a corresponding pseudoscalar $\eta_{\rm w}$.  This degree of freedom plays the role 
   of the axion with respect to $\theta_{\rm w}$ and gets its mass 
   from the electroweak instantons.  Various consistency checks of this phenomenon were conducted in \cite{Dvali:2024zpc,Dvali:2025pcx}.
     
  Note that the existence of the  $\eta_{\rm w}$ particle is suggested independently of  the $S$-matrix formulation since 
   the existence of $\mathrm{U}(1)_{B+L}$ symmetry is a fact of nature.  
  Rendering $\theta_{\rm w}$ unphysical via this symmetry implies the removal of the massless pole in the correlator in Eq. (\ref{CCcorr}), which signals the  mass generation of the 3-form \cite{Dvali:2005an}. 
  This massive 3-form represents the pseudoscalar $\eta_{\rm w}$
  \cite{Dvali:2024zpc,Dvali:2025pcx}.

   At the level of the standard model, the $\mathrm{U}(1)_{B+L}$ symmetry is exact 
   up to the anomaly.  The uncertainty is about the strength of potential 
   high-dimensional operators that  break $\mathrm{U}(1)_{B+L}$ explicitly. 
   Phenomenological bounds on such operators are so severe 
   that, even if present,  they cannot jeopardize the existence of the $\eta_{\rm w}$ boson but instead could mildly spoil its quality as an axion of 
 $\theta_{\rm w}$.  While phenomenologically this would not be an issue, it 
 is inconsistent with the $S$-matrix criteria of gravity.

   In this light the role of the $S$-matrix formulation is that it additionally demands that the $\eta_{\rm w}$ boson, which is viewed as an axion
   of $\theta_{\rm w}$,  must have the exact quality. 
   That is, in the full theory, the sole source of explicit breaking of $\mathrm{U}(1)_{B+L}$ symmetry must be the electroweak anomaly.    
  
   The precise origin of $\eta_{\rm w}$ is still under discussion. 
   As shown in \cite{Dvali:2024zpc,Dvali:2025pcx} through an explicit computation, 
   the electroweak instantons lead to the formation of a nonzero vacuum condensate of the 't Hooft determinant, 
 \begin{eqnarray}  \label{tcond}
\langle (qqql)^{N_f} \rangle \sim \left(\frac{2\pi}{\alpha_{\rm w}}\right)^4 e^{-\frac{2\pi}{\alpha_{\rm w}}} v^{6N_f} \,,
\end{eqnarray}  
 where   $\alpha_{\rm w}$ is the weak gauge coupling evaluated 
 at the electroweak scale $v$.  A more detailed analysis was given in \cite{Dvali:2025pcx}.
  This discussion indicates that, at least partially, 
  $\eta_{\rm w}$ may consist of a collective degree of freedom 
  of the fermion condensate.  This is somewhat similar to 
  the case of the $\eta'$ meson in QCD.
   Regardless of its precise origin, in light of the preceding 
   discussion,  one arrives at the existence of a new particle 
    $\eta_{\rm w}$ in the electroweak sector of the standard model.

   We are thus exposed to something noteworthy. Since  the 
 $S$ matrix  is highly sensitive to the vacuum structure of the theory, it reveals a nontrivial information about the spectrum.   
   The would-be naturalness problem of strong-$CP$ in gravity  is elevated to a consistency issue that is equally shared 
   by all topologically nontrivial sectors of the theory. 
   The resolution implies the existence of an axion of exact quality in each sector of the theory: QCD, electroweak, and gravity.

 We also note that, as discussed in \cite{Dvali:2022fdv,Dvali:2023llt}, $S$-matrix gravity also makes the question originally raised in \cite{Dvali:2005zk,Dvali:2007iv} irrelevant, namely,
  whether explaining the smallness of 
 $\theta$ by a symmetry such as $P$ or $CP$ 
 can be considered a valid solution of the strong-$CP$ puzzle. 
 
   According to \cite{Dvali:2005zk,Dvali:2007iv,Dvali:2022fdv,Dvali:2023llt},  restricting $\theta$
via a symmetry is not any better than a fine-tuning. Indeed,  since  $\theta$ is a label of the vacuum, it has no obligation to respect the symmetry of the Hamiltonian. In this sense, as an integration constant, the $\theta$ parameter is free to break the symmetry (in this case $CP$) spontaneously. 
 If one could justify $\theta=0$ via a symmetry, then, by the same logic, one could generically forbid any other stable solution that breaks a  symmetry of the Hamiltonian.      However, as discussed in \cite{Dvali:2022fdv}, the $S$-matrix gravity makes the aforementioned dilemma irrelevant since it demands the presence of an exact quality axion in the theory via consistency rather than the naturalness.  \section{G.~D.'s Conclusions}
\label{gdconcl}

  We have discussed how gravity influences 
   the three outstanding puzzles of the standard model that 
  go under the names of the cosmological constant, 
  hierarchy, and strong-$CP$ problems.  
    Although all three are traditionally viewed as problems of 
 naturalness,  gravity puts them in a much different light.  
 
    The cosmological constant problem is nullified 
  \cite{Dvali:2013eja,Dvali:2014gua,Dvali:2017eba}  by the 
consistency of the gravitational $S$ matrix \cite{Dvali:2020etd}. 
In particular, any de Sitter like state must find a graceful exit 
before the quantum break time elapses. 

For the same reason,  the strong-$CP$ problem is promoted into a generic consistency issue that severely constrains all sectors with the topological vacuum structures.   
Namely, the $S$-matrix consistency demands that the 
$\theta$ vacua in each gauge sector 
must be strictly eradicated by the corresponding axions or, equivalently, the chiral fermions \cite{Dvali:2018dce,Dvali:2022fdv,Dvali:2023llt}.
 Thus, in addition to the existence of an 
 exact-quality QCD axion,  we necessitate the existence of new axion degrees of freedom that take care of $\theta$ vacua in the gravitational \cite{Dvali:2024dlb} and the electroweak sectors \cite{Dvali:2024zpc,Dvali:2025pcx}.   
 
 In contrast, the hierarchy problems are sharpened on two sides.  First, owing to black holes, gravity imposes 
an absolute nonperturbative cutoff $\Lambda$ on the Higgs mass \cite{Gia}.
 In pure  GR, which is viewed as the EFT of a graviton, the cutoff 
is $\Lambda = M_P$. 

Second, the  presence of classical black holes in the spectrum of the theory leads to the existence of 
strongly coupled quantum resonances with masses around 
$M_P$ in form of the micro black holes \cite{Dvali:2010bf}. 
The virtual contributions from these particles 
into the low-energy parameters are unsuppressed and are expected to generate the quadratic 
sensitivity of the Higgs mass term toward $M_P$. 
  
 At the same time \cite{Dvali:2021kxt},  gravity leaves no room for approaches based
 on the cosmological scanning of the parameters via eternal inflation \cite{eternalV,eternalL}.
 Such are the scenarios based on an anthropic selection 
 \cite{Carr:1979sg,Vilenkin:1994ua,Weinberg:1987dv,Agrawal:1997gf}
 and a cosmological relaxation \cite{attractor,att1} of the Higgs mass. 
  The reason is the impossibility of the eternal inflation 
 in the $S$-matrix gravity \cite{Dvali:2020etd}.  This constraint eliminates the actualization mechanism that is vital for the 
 aforementioned approaches.

 Thus,  on the one hand, gravity makes the 
 hierarchy problem real \cite{Gia}. 
 On the other hand, it excludes solutions that 
 could potentially avoid the  $M_P$ sensitivity of the Higgs mass without the need of new physics not far 
 from $m_H$.  Thus, the case for a stabilizing new physics not far from  the current experimental bounds is substantially strengthened. 
 
 One cannot exclude that a new consistency 
 requirement nullifying the hierarchy problem without the need
 of a low-energy physics can be discovered. However,  at the current stage 
 of our understanding no clear contours  of such criterion are visible.   
  
   The noteworthy aspect of this is that the aforementioned far-reaching 
conclusions are deduced by relying on the most conservative knowledge about gravity. Essentially, the fact that gravity is 
a theory of a massless spin 2 turned out to be 
fully sufficient. 

 All the features, including the existence of black holes
 as well as the necessity of the $S$-matrix formulation, are the direct consequences  of this fact. 
  Similarly, the necessity of the  UV growth of the graviton coupling 
  up to the scale $\Lambda$ is uniquely determined 
 by its spin-2 nature combined with the standard analyticity and causality properties of the Källén-Lehmann spectral representation (\ref{spectral}) \cite{Dvali:2006su,Dvali:2010bf}. 
 
   Finally, we provide a simple intuitive reason 
   why black holes and the $S$ matrix are such powerful tools  for constraining the theories. 
   The reason for this is that both of these entities are highly sensitive to 
   deep infrared physics and,  via this physics,  to the vacuum structure of the theory.  Therefore, they directly constrain the vacuum. 
   
   Then, through the power of topology, the constraint on the vacuum structure is translated into the constraint on the particle spectrum. For example, the absence of $\theta$ vacua demands the  presence of axions or chiral fermions
 \cite{Dvali:2005an,Dvali:2022fdv}. 
   Moreover, in the case of  Yang-Mills theory, the requirement of an exact 
   quality motivates the gauge formulation of the axion via a 2-form, which is insensitive to arbitrary deformations  \cite{Dvali:2005an,Dvali:2022fdv}.

     In the case of  the gravitational $\theta$ vacuum of GR, this 
  leads to even more spectacular conclusions, in particular, those  leading to the existence of supersymmetry \cite{Dvali:2024dlb}.   This is because, by the index theorem \cite{Atiyah:1975jf},  the $\theta$ vacuum generated by Eguchi-Hanson instantons \cite{Eguchi:1978xp,Eguchi:1978gw}  can be eliminated only by the chiral anomaly of 
 a spin-$3/2$ fermion. This is a direct hint of supersymmetry. 

The electroweak sector of the theory must be accompanied by a new axionlike particle, $\eta_{\rm w}$ meson, which gets its mass from the TSV of the electroweak vacuum and cancels the $\theta_{\rm w}$ term \cite{Dvali:2024zpc,Dvali:2025pcx}. We 
note that the nontrivial evidence for the existence of this degree of freedom is built in within the electroweak theory, particularly in the form of 
the condensate of the fermionic 't Hooft determinant that breaks the anomalous $\mathrm{U}(1)_{B+L}$ symmetry.  The explicit computation of the
fermionic condensate performed by the aforementioned researchers shows that 
its phase matches the  quantum numbers of  the $\eta_{\rm w}$ meson.  
This is similar to the connection between the $\eta'$ meson  and 
the phase of the chiral quark condensate of QCD.  This indicates that the electroweak theory has a tendency to accommodate  $\eta_{\rm w}$ mesons from its own resources.  However, whether  these resources are sufficient for producing $\eta_{\rm w}$ without any external help  from 
gravity needs to be understood.  One thing is certain: 
the $S$-matrix gravity necessitates its existence.   Finally, the exclusion of the cosmological constant from the
energy budget of our Universe demands that dark energy must be controlled by a new degree of freedom that 
relaxes toward the Minkowski vacuum  \cite{Dvali:2013eja,Dvali:2014gua,Dvali:2017eba,Dvali:2020etd,Dvali:2023llt}.

\section{Conclusions}
\label{concl}
\label{Conclusions}

 We end this review by comparing the points of view expressed by M. S. and G. D. while discussing the most essential common visions and differences.  We start with the common points. \begin{itemize}
\item Both of us agree that gravity is a key point of the hierarchy problem.  This comes about because the Planck scale is the only scale known in nature that enormously exceeds the Fermi scale and because it imposes an upper limit on the mass of elementary particles $\simeq M_P$ coming from black hole physics. No upper limit on the mass of a particle exists if gravity is dropped.
\item Both of us agree that the main question is whether the simultaneous presence of the Fermi and Planck scales implies the existence of new physics around the Fermi scale. 
\item Both of us agree that the key question in the gravity-SM connection is how gravity nonperturbative effects are transmitted into the low-energy domain controlled by the standard model. One of these contributions that is related to black holes was discussed by M. S. and G. D. using different perspectives.
\item Both of us agree that the relation of Planck physics to low-energy physics described using the standard model is still a widely open question coming from our present inability to do reliable computations in the UV domain.  Specifically, this concerns particle processes with
momentum transfer around the scale $M_P$ [or the lower cutoff of the theory,  such as the species scale in Eq. (\ref{Mstar})], where quantum gravity 
is strongly coupled.  We do not question that at all scales gravity is a unitary theory.   However, the precise nature of unitarizing physics can be different in the two pictures. 
 Note that the conclusions drawn about the SM-gravity connection remain speculative and subjective and contain an element of  guesswork.
\end{itemize}We now continue with the main differences. \begin{itemize}
\item M. S. emphasizes that it makes sense to discuss the naturalness, i.e., the sensitivity of the Higgs mass to radiative corrections associated with the Planck mass (or, in other words, the quadratic sensitivity of the Higgs boson mass to $M_P$), only  in theories where the Higgs mass is computable in terms of high-energy parameters. Otherwise, the Higgs boson mass is what it is and is not tuned in any obvious sense. G. D. addresses this problem differently.  While we lack the computational power of evaluating contributions from the virtual processes at the scale $M_P$ in the current state, knowing gravity above and below allows one to draw some powerful conclusions.  Namely, G. D. argues that knowing that in deep UV (at energies $\gg M_P$) gravity is unitarized by black holes, whereas below $M_P$ it is weakly coupled, provides a sufficient measure for quantifying the naturalness of the hierarchy $m_H/M_P$.  G. D. also proposes that a much different measure of naturalness is generated  by theories that provide a plentitude of the 
Higgs mass.  The term \textit{plentitude} refers to a high multiplicity of vacua that finely scan the values of $m_H$.  With proper vacuum actualization and selection mechanisms, 
 such theories potentially offer a natural explanation of the 
hierarchy without  the need of a low-energy physics  that eliminates the  
 UV sensitivity of the Higgs mass. 
The main challenge of  this class of theories is the mechanism that actualizes the plentitude of $m_H$. In particular, the cosmological actualization mechanism of this plentitude from an eternal inflation is in serious tension with the $S$-matrix formulation.     \item To attack the problem of UV-IR connection, G. D. proposes using the requirement of the existence of an $S$-matrix description for quantum gravity.  Furthermore, G. D.'s conclusions rely on the following two points. 
 First, in the deep UV range, the gravitational amplitudes are unitarized by black holes. 
 Second, the uniqueness of Källén-Lehmann spectral representation for $T_{\mu\nu}$ correlators shows that toward the UV domain the strength of gravity can only grow.   G. D. argues that these two facts strongly challenge (if not disqualify) any type of asymptotically weak or safe UV completion of gravity.  Thus, in G. D.'s picture, the  truly difficult processes for quantum  gravity are those around $M_P$, where it is strongly coupled. However, this difficult energy window is squeezed between the two easier  domains equipped with the following well-defined expansion parameters:  1) the low-energy domain ($q \ll M_P$) with the expansion parameter of perturbative graviton coupling  $\alpha_G = q^2/M_P^2 \ll1$ and 2) the high-energy domain  ($q \gg M_P$) with the expansion parameter set by the inverse of the entropy of a black hole that unitarizes the relevant  scattering process, $1/S = M_P^2/q^2 \ll1$.  M.~S. proposes using the exact quantum scale symmetry leading to the common origin of all mass scales in the theory. These are much different starting points: the first can be considered a self-consistency requirement, whereas the second can be considered a symmetry principle. Nevertheless, despite this difference, both approaches may be relevant for the hierarchy, cosmological constant, and strong-$CP$ problems, as discussed by both of us.
\item M. S. argues that the Higgs mass may be computable if the standard model is combined with gravity in a scale-invariant way. In this case the mass of the Higgs boson is proportional to the Planck mass owing to several non-perturbative contributions, with one of them associated with virtual black holes.  Though we agree that the latter contribution is important (but neither of us knows how to compute it reliably), G. D.'s feeling is that the proportionality coefficient is of the order of 1.
  G. D. supports this by matching the strength of virtual black hole 
contributions from above $M_P$ with the EFT contributions from below.  
In contrast, M. S.'s feeling is that it may be exponentially suppressed.
\item The answer to the question as to whether the new physics is needed right above the Fermi scale to ensure the hierarchy between the Fermi and Planck scales is opposite: it is no for M. S. and yes for G. D.
\end{itemize} 

\section*{Acknowledgments}
\addcontentsline{toc}{section}{Acknowledgments}
  The work of G. D. was supported in part by the Humboldt Foundation under the Humboldt Professorship award, by European Research Council Gravities Horizon Grant AO No. 850 173-6, by the Deutsche Forschungsgemeinschaft (DFG, German Research Foundation) under Germany’s Excellence Strategy (Grant No. EXC-2111--390814868), and Germany's Excellence Strategy under Excellence Cluster Origins Grant No. EXC-2094--390783311. The work of M. S. was supported by Generalitat Valenciana Grant No. PROMETEO/2021/083.

The work of G. D. was funded by the European Union. The views and opinions expressed herein, however, are those of G. D. only and do not necessarily reflect those of the European Union or the European Research Council. Neither the European Union nor the granting authority can be held responsible for the views and opinions expressed herein.

\appendix
\renewcommand{\theequation}{\thesection\arabic{equation}}
\refstepcounter{section}\setcounter{equation}{0}
\section*{Appendix A}
\addcontentsline{toc}{section}{Appendix A}
\label{app}
 
 Following the procedure of Ref.~\cite{Dvali:2006su},
 we first write the equation of motion 
 for  $A_{\nu}^{(s)}$ from Eq. (\ref{Leff}), 
 \begin{equation} \label{AeQ}
 \partial^{\mu}F_{\mu\nu}^{(s)} = -\partial^{\mu} (\bar{h}_{\mu\nu}^{(s)}
 - \eta_{\mu\nu} \bar{h}^{(s)}) \,,
 \end{equation}
  where $F_{\mu\nu}^{(s)} \equiv \partial_{\mu}A_{\nu}^{(s)}
  - \partial_{\nu}A_{\mu}^{(s)}$
    and  $\bar{h}_{\mu\nu}^{(s)} \equiv h_{\mu\nu}^{(s)}
    -  (\partial_{\mu}A_{\nu}^{(s)}
  + \partial_{\nu}A_{\mu}^{(s)})$. 
Note that we have absorbed $\chi^{(s)}$ into the redefinition 
of fields and have also rescaled a $\sqrt{s}$ factor into $A_{\mu}^{(s)}$.

   Taking the divergence of Eq.~(\ref{AeQ}), we get 
    \begin{equation}
\partial^{\mu}\partial^{\nu}\bar{h}_{\mu\nu}^{(s)}
 - \Box \bar{h}^{(s)} = 0\,,  
 \end{equation}
 and thus  we can represent $\bar{h}_{\mu\nu}^{(s)}$ as 
  \begin{equation} \label{Barh}
  \bar{h}_{\mu\nu}^{(s)} =  \tilde{h}_{\mu\nu}^{(s)}
    - \frac{1}{3}\eta_{\mu\nu} \Pi^{\alpha\beta} \tilde{h}_{\alpha\beta}^{(s)} \,,
  \end{equation} 
   where  
 $\Pi_{\alpha\beta} \equiv \eta_{\alpha\beta} -
 \frac{\partial_{\alpha}\partial_{\beta}}{\Box}$.  
 
 Next, solving Eq. (\ref{AeQ}), we get 
  \begin{equation} \label{AeQ1}
 A_{\nu}^{(s)} = -\frac{\partial^{\mu}}{\Box} (\bar{h}_{\mu\nu}^{(s)} - \eta_{\mu\nu} \bar{h}^{(s)}) - \partial_{\nu} \Theta \,,
 \end{equation}
 where  under the gauge transformation $\Theta$ shifts 
 as 
 $\Theta \rightarrow \Theta + \frac{1}{\Box}
\partial^{\mu} \xi_{\mu}^{(s)}$.
 
 Substituting Eqs. (\ref{AeQ1}) and (\ref{Barh}) into Eq.
 (\ref{EQH}) and fixing the gauge, we arrive 
 at Eq. (\ref{DSLinS}).   \refstepcounter{section}\setcounter{equation}{0}
\section*{Appendix B}
\addcontentsline{toc}{section}{Appendix B}
\label{appB}

 We now elaborate on the impossibility of curing the ghost poles appearing in a deformed 
  EFT of gravity through the addition of infinite series of high derivatives.   
  For illustration purposes we deform the 
  structure of the second term in the  canonically normalized spin-2 components of Eq. (\ref{Leff}) as   
       \begin{eqnarray}  \label{LeffD}
L =  && \sum_{s}  
 \frac{1}{2 }  h^{\mu\nu (s)} {\mathcal E}_{\mu\nu}^{(s)} -    \\ 
 && \frac{s}{2} \left(h_{\mu\nu}^{(s)}h^{\mu\nu (s)}
-  (h^{(s)})^2 (1+ f(s)/4)\right) - \, h_{\mu\nu}^{(s)} \, T^{\mu\nu} \, \sqrt{\rho_{2}(s)}\,, \nonumber
     \end{eqnarray}     
   where the function $f(s)$ parametrizes the deformation.
   
   When one uses the mode decomposition in Eq. (\ref{Hmodes}), it is clear that 
  for $f(s) \neq 0$ the scalar helicities $\chi^{(s)}$ acquire the high-derivative 
   kinetic terms of the following form: 
        \begin{eqnarray}  \label{highD}
L =  \sum_{s}  
&& \frac{f(s)}{2s} \left(\Box \chi^{(s)} \right)^2 \, + \, ... \,.
   \end{eqnarray} 
   We can attempt to solve this problem through the addition of infinite series of high derivatives. 
    The important point, however, is that any such attempt 
    takes us beyond the validity of the EFT of gravity. 
   The reason for this is that  the series that by assumption
   could solve a problem for a given $s$ mode  must be suppressed by the  powers of the corresponding scales, $\Lambda_{(s)} \equiv  \sqrt{s/f(s)}$. 
   The smallest of these marks the UV cutoff of the theory.

    For illustration we now focus on the high-derivative term of the spin-0 polarization $\chi^{(s)}$ in Eq. (\ref{highD}) for a particular $s=s_*$. 
   As we know, this term emerges from the deformation of the theory via 
   a bilinear term 
   $\frac{1}{2} f(s_*)s_* (h^{(s_*)})^2$. 
   One can envision canceling this term through the addition, to the original theory, of the following high-derivative term: 
            \begin{equation}  \label{highDH}
  - \frac{1}{8\Lambda_{(s_*)}^2}  h^{\mu\nu (s_*)} \Box^2 h_{\mu\nu (s_*)} \,.
   \end{equation} 
    This immediately introduces new higher-order derivatives such as 
    \begin{equation} \label{highDchi}
     - \frac{1}{2\Lambda_{(s_*)}^2s_*^2} (\partial^{\mu}\partial^{\nu} \chi^{(s_*)}) \Box (\partial_{\mu}\partial_{\nu} \chi^{(s_*)})  \,.
    \end{equation}
    These derivatives must be taken care of iteratively, order by order,
    by introducing the subsequent high-derivative operators.  This does not concern us.
    The key point is the following. Regardless of whether such a self-consistent 
   procedure can be established, the scale of deformation $\Lambda_{(s_*)}$ is automatically promoted 
    into the cutoff of the EFT.  It is thus clear that the 
    deformation of the initial structure at any scale $\Lambda_{s_*}$ immediately takes us beyond the validity domain of the EFT at the same scale.  
   
   It is straightforward to realize that the same conclusion applies to high derivatives emerging for other polarizations, as well as to any other deformations of the structure of Eq. (\ref{Leff}) modulo the choices of the positive definite spectral functions.    Thus, a necessary condition for the consistent 
 weakly coupled EFT of gravity is the  
 propagator structure of Eq. (\ref{spectral}) with Eq. 
 (\ref{propagators}).   
\addcontentsline{toc}{section}{References}
\bibliographystyle{apsrev4-2}
\bibliography{RMP_Hierarchy_arXiv}

\end{document}